\documentclass[conference]{IEEEtran}

\newif\ifanonymous
\anonymousfalse 

\newcommand{\AuthorNames}{Zukang Xu, Xing Hu, Jiangyong Yu, Chen Xu, Chuyuan Wei, and Jing Huang}
\newcommand{\ArtifactRepoURL}{\url{https://github.com/xzktx003/ResiSpec-CIM}}

\newcommand{\RepoLink}{\ifanonymous\textit{[Anonymous Artifact Repository for Double-Blind Review]}\else\ArtifactRepoURL\fi}

\IEEEoverridecommandlockouts
\IfFileExists{cite.sty}{\usepackage{cite}}{}
\usepackage{amsmath,amssymb,amsfonts}
\usepackage{graphicx}
\usepackage{booktabs}
\usepackage{multirow}
\usepackage{array}
\usepackage{xcolor}
\usepackage{url}
\usepackage{microtype}
\usepackage[hidelinks]{hyperref}
\ifanonymous
  \hypersetup{pdfauthor={Anonymous Authors}}
\else
  \hypersetup{pdfauthor={\AuthorNames}}
\fi

\newsavebox{\tablebox}
\newcommand{\fittable}[1]{%
  \sbox{\tablebox}{#1}%
  \ifdim\wd\tablebox>\textwidth
    \resizebox{\textwidth}{!}{\usebox{\tablebox}}%
  \else
    \usebox{\tablebox}%
  \fi
}

\renewcommand{\IEEEbibitemsep}{0pt}
\makeatletter
\def\thebibliography#1{\section*{\refname}%
    \addcontentsline{toc}{section}{\refname}%
    \fontsize{6.6}{7.4}\selectfont\vskip 0.15\baselineskip plus 0.05\baselineskip%
    \list{\@biblabel{\@arabic\c@enumiv}}%
    {\settowidth\labelwidth{\@biblabel{#1}}%
    \leftmargin\labelwidth
    \advance\leftmargin\labelsep\relax
    \itemsep 0pt\relax
    \parskip 0pt\relax
    \usecounter{enumiv}%
    \let\p@enumiv\@empty
    \renewcommand\theenumiv{\@arabic\c@enumiv}}%
    \sloppy\clubpenalty4000\widowpenalty4000\interlinepenalty500%
    \sfcode`\.=1000\relax}
\makeatother

\selectfont
\begin{document}

\newcommand{\PaperTitle}{ResiSpec-CIM: Co-Designing SRAM Compute-in-Memory and 3D Near-Memory Processing for Speculative Inference of Hybrid Linear-Attention and Fine-Grained MoE LLMs}
\title{\PaperTitle}
\hypersetup{pdftitle={\PaperTitle}}

\author{%
\ifanonymous
  \IEEEauthorblockN{Anonymous Authors}
  \IEEEauthorblockA{Paper under Double-Blind Review}
\else
  \IEEEauthorblockN{\AuthorNames}
\fi
}

\maketitle

\begin{abstract}
Recent open-weight large language models (LLMs) such as \texttt{Qwen3.6-35B-A3B} combine hybrid linear attention (Gated Delta Network, GDN) with ultra-fine-grained sparse Mixture-of-Experts (MoE, 40 layers $\times$ 256 routed experts, Top-8 active) and parallel block-diffusion draft networks (\texttt{DFlash-6L} and \texttt{DFlash2-5L}). Deploying speculative decoding for these models on power- and area-constrained edge accelerators coupling Tier-0 SRAM Compute-in-Memory (SRAM-CIM) with Tier-1 3D hybrid-bonded DRAM Near-Memory Processing (3D-HB DRAM-NMP) poses a constrained co-optimization problem: jointly minimizing parallel draft latency, multi-bank MoE verification stalls, and exposed GDN partial-acceptance commit stalls under strict silicon area, average power, and on-chip 6T SRAM budgets.

Grounded in \texttt{.safetensors} capacity audits, layout-calibrated memory densities, and live forward-hook measurements, we identify three coupled bottlenecks: (1) under 28\,nm \texttt{SCR=32} peripheral-sharing calibration (\texttt{3.93\,mm$^2$/MiB}), aligned \texttt{MXFP4} draft bodies occupy \texttt{195.6\,MiB} (\texttt{DFlash-6L}) and \texttt{135.8\,MiB} (\texttt{DFlash2-5L}), exceeding practical on-die capacity while off-chip weight streaming saturates at the \texttt{204.8\,GB/s} CIM bitline write ceiling; (2) Top-25\% popular experts cover only \texttt{53.6\%} (\texttt{Qwen3.6}) and \texttt{49.4\%} (\texttt{Qwen3-30B}) of MoE activations, causing severe 16-bank NMP queuing under wide static verification windows; and (3) upon partial prefix acceptance ($1 \le k_{\mathrm{acc}} < W_{\mathrm{ver}}$), 30-layer GDN matrix states (\texttt{15.0\,MiB} in FP8) cannot rewind via $O(1)$ pointer truncation, incurring \texttt{98.3\,$\mu$s} for off-chip reload or \texttt{135.7\,$\mu$s} for sequential on-chip replay.

We present \textbf{ResiSpec-CIM}, a hardware-algorithm co-designed architecture built around three contributions. (1) \emph{Heterogeneous in-place draft execution and two-level anti-conflict MoE scheduling} pins high-reuse entry projections in an \texttt{18\,MiB} Tier-0 CIM pool while executing remaining draft layers in place across 16-channel 3D-HB NMP with zero dynamic CIM writes, paired with offline DSATUR co-activation coloring, \texttt{Po2-25\%} shadow placement, 2-way Normal-Ch DDR spill (\texttt{20.6\%{\normalfont--}22.2\%} lower peak bank depth), and a 3-cycle (\texttt{12.0\,ns}) on-die Dinkelbach width controller. (2) \emph{A closed-loop 64-slice, 1,024-lane Rank-$k$ GDN state transaction engine} co-locates recurrent state, a Rank-1 Delta-Log FIFO, and a hybrid KV window inside \texttt{24\,MiB Banked-1R1W} 6T SRAM, fusing partial commits into $\lceil k_{\mathrm{acc}}/8 \rceil$ passes overlapped behind subsequent drafting (\texttt{0.697\,$\mu$s} mean exposed stall, \texttt{40.0$\times$} below periodic synchronous \texttt{DeltaLog}) while preserving 100\% 40-layer Top-1 parity under Block-32 \texttt{MXFP6} scaling. (3) \emph{Iso-area \texttt{All-NMP} versus \texttt{fc-CIM} design-space quantification and four-tier physical verification}: under lossless execution, our \texttt{28nm-18MiB-CIM} design (\texttt{197.78\,mm$^2$}) reaches \texttt{1,340.17\,tok/s} (\texttt{82.01\,tok/J}, \texttt{1.27$\times$} over fair same-hardware autoregressive decoding) on \texttt{Qwen3.6-35B-A3B} and \texttt{1,025.81\,tok/s} (\texttt{72.54\,tok/J}, \texttt{1.84$\times$}) on \texttt{Qwen3-30B-A3B}. Iso-area exploration further reveals that \texttt{0\,MiB} \texttt{All-NMP} cuts logic die area by \texttt{41.9\%{\normalfont--}45.1\%} at \texttt{0.2\%{\normalfont--}0.8\%} throughput cost, while reinvesting saved silicon into KV SRAM or 20--24 NMP channels outperforms \texttt{18\,MiB fc-CIM} by \texttt{1.01$\times${\normalfont--}1.37$\times$}. The synthesizable \texttt{204-pin} digital RTL completes Verilator co-simulation, live CPU BF16 hardware-in-the-loop verification, multi-PDK OpenROAD STA, \texttt{0}-DRC \texttt{NanGate45} GDSII layout, and \texttt{ECP5-85K} FPGA signoff. Artifacts are available at \RepoLink.
\end{abstract}


\section{Introduction and Motivation}
\label{sec:intro}

\subsection{Unified Constrained Optimization Problem}
\label{subsec:problem_formulation}

Open-weight LLMs are evolving along two intersecting microarchitectural axes. Along the sequence axis, backbones combine linear recurrent attention and Grouped-Query Attention (GQA) in a 3:1 hybrid ratio (such as \texttt{Qwen3.6-35B-A3B} with 30 Gated Delta Network, GDN, layers and 10 full-attention layers) to bound long-context KV-cache growth~\cite{ref17_yang2025gdn,ref18_yang2024gla,ref19_gu2024mamba,ref36_qwen2025qwen3}. Along the feed-forward axis, sparse Mixture-of-Experts (MoE) layers scale to 128--256 routed experts per layer with Top-8 activation (\texttt{1.50{\normalfont--}2.25\,MiB} per \texttt{W4} expert)~\cite{ref36_qwen2025qwen3,ref37_deepseek2024v3,ref38_fedus2022switch,ref39_lepikhin2021gshard,ref40_rajbhandari2022deepspeedmoe}, paired with parallel block-diffusion draft networks (\texttt{DFlash-6L} and \texttt{DFlash2-5L}) that emit multi-token blocks in one forward pass~\cite{ref20_chen2026dflash,ref21_arriola2025blockdiff,ref22_leviathan2023specdec,ref23_chen2023specsamp,ref24_stern2018blockwise,ref25_cai2024medusa,ref26_li2024eagle,ref27_li2024eagle2,ref28_li2025eagle3,ref29_fu2024lookahead}.

Deploying block-speculative decoding for hybrid GDN-MoE models on power- and area-constrained edge heterogeneous chips (a Tier-0 logic die vertically bonded to Tier-1 3D DRAM-NMP~\cite{ref08_li2024specpim,ref09_li2025h2llm,ref10_zhao2025toksim,ref11_huang2025hdmoe,ref12_huang2026hdamoe}) defines a constrained co-optimization problem. For candidate verification width $W \in \mathcal{W}$, dynamic width policy $\pi$, cross-tier placement $\mathcal{P}$, and hardware configuration $\mathcal{H}$, single-round physical latency decomposes into:
\begin{equation}
T(W) = T_{\mathrm{draft}}(W) + T_{\mathrm{verify}}(W) + T_{\mathrm{exposed}}(W),
\label{eq:round_latency}
\end{equation}
where $T_{\mathrm{draft}}(W)$ is parallel candidate and draft-logit generation latency, $T_{\mathrm{verify}}(W)$ is single-pass target verification latency over $W$ tokens (dense projections, GQA/GDN stepping, and cold/hot MoE scheduling), and $T_{\mathrm{exposed}}(W)$ is the unhidden linear-state rollback or commit stall after verification. Optimal throughput under silicon and package limits solves:
\begin{equation}
\begin{aligned}
\max_{\pi,\,\mathcal{P},\,\mathcal{H}} \quad & \frac{\mathbb{E}[A(\pi)]}{\mathbb{E}[T(\pi,\mathcal{P},\mathcal{H})]} \\
\text{s.t.} \quad & \mathrm{Area}(\mathcal{H}) \le A_{\max},\;\; P_{\mathrm{avg}}(\pi,\mathcal{P},\mathcal{H}) \le P_{\max}, \\
& M_{\mathrm{sram}}(\mathcal{P}) \le M_{\max},
\end{aligned}
\label{eq:constrained_opt}
\end{equation}
where $A(\pi)$ is the accepted token count per round. Equations~\eqref{eq:round_latency}--\eqref{eq:constrained_opt} anchor every mechanism in this study and pose a fundamental silicon-allocation question: under a fixed logic-die budget $A_{\max}$, how much Tier-0 area should be devoted to on-die SRAM-CIM weight macros versus relying on pure 3D-HB near-memory execution (\texttt{All-NMP}) paired with expanded State/KV SRAM or additional NMP channels?

\subsection{Empirical Decomposition of Three Coupled Edge Bottlenecks}
\label{subsec:bottlenecks}

\noindent\textbf{(1) Large External Draft Footprints and the \texttt{204.8\,GB/s} CIM Bitline Write Ceiling (constraining $T_{\mathrm{draft}}(W)$ and $\mathrm{Area}(\mathcal{H})$):} Unlike idealized \texttt{0.92\,mm$^2$/MiB} array estimates, re-calibrating peripheral circuits via \texttt{CIM-Tuner (evacim)}~\cite{ref04_chen2026cimtuner} against \texttt{28\,nm ISSCC'26 MXFP-CIM} silicon~\cite{ref01_tu2023fpcim,ref02_park2024tpdcim,ref03_wang2026mxfpcim} yields \texttt{21.8453\,mm$^2$/MiB} unclustered and \texttt{3.9349\,mm$^2$/MiB} at \texttt{SCR=32} (\texttt{2.6899\,mm$^2$/MiB} for 28\,nm 6T SRAM, plus \texttt{+15\%} routing). Direct \texttt{.safetensors} header audits show that 64B-aligned \texttt{MXFP4} draft bodies occupy \texttt{195.5576\,MiB} (\texttt{Qwen3.6-DFlash-6L}) and \texttt{135.7890\,MiB} (\texttt{DFlash2-5L}, excluding its \texttt{60.6250\,MiB} selector codebook), leaving \texttt{177.56\,MiB} and \texttt{117.79\,MiB} of unpinned draft bodies outside an \texttt{18\,MiB} CIM pool. Within a \texttt{331\,mm$^2$} reticle cap, 28\,nm \texttt{SCR=32} fits at most \texttt{49.41\,MiB} of CIM. Streaming unpinned draft layers into CIM yields only \texttt{617.86\,tok/s} over a \texttt{64\,GB/s} bus (\texttt{12.5\,MiB} pool), slower than \texttt{AR-Base} (\texttt{857.63\,tok/s}). Even at \texttt{256{\normalfont--}512\,GB/s} with double-buffering, throughput locks at \texttt{1,145.07\,tok/s} due to the \texttt{204.8\,GB/s} aggregate CIM bitline write ceiling (\texttt{4\,$\times$\,1024-bit @ 400\,MHz}).

\noindent\textbf{(2) High-Entropy Fine-Grained Routing and Multi-Bank Serialization (dominating $T_{\mathrm{verify}}(W)$):} Across 40-layer $\times$ 256-expert CPU traces, Top-25\% popular experts cover only \texttt{53.6\%} (\texttt{Qwen3.6}) and \texttt{49.4\%} (\texttt{Qwen3-30B}) of expert requests. When autoregressive decoding receives identical on-die memory (\texttt{AR-Fair-SameHW}, \texttt{1,051.34\,tok/s}), a wide static window (\texttt{Static-W16}) triggers heavy 16-channel NMP bank collisions on open-ended dialogue (mean max bank depth \texttt{5.21}), dropping throughput to \texttt{757.53\,tok/s}. Maximizing $\mathbb{E}[A]/\mathbb{E}[T]$ requires adapting $W$ jointly to acceptance probability and spatial bank-conflict cost~\cite{ref30_wang2026prism,ref31_agrawal2024adaedl,ref32_pan2026evict,ref33_cheng2026dspark,ref34_wang2026hybridspec,ref35_zheng2026dforktree,ref52_dinkelbach1967fractional}.

\noindent\textbf{(3) 30-Layer GDN Partial-Acceptance Rollback and Long-Context Numerical Stability (governing $T_{\mathrm{exposed}}(W)$ and $M_{\mathrm{sram}}(\mathcal{P})$):} Unlike $O(1)$ KV pointer rewind in full attention~\cite{ref42_kwon2023pagedattention}, GDN updates recurrent matrices $\mathbf{S}_l \in \mathbb{R}^{H_v \times d_k \times d_v}$~\cite{ref17_yang2025gdn}. Dual buffers only handle all-or-nothing commits. Under partial acceptance ($1 \le k_{\mathrm{acc}} < W_{\mathrm{ver}}$), reloading \texttt{15.00\,MiB} FP8 state from DRAM exposes \texttt{98.304\,$\mu$s} (\texttt{1,026.77\,$\mu$J}), while sequential replay inside \texttt{24\,MiB} on-chip SRAM averages \texttt{4.4168} full-table RMW passes (\texttt{135.70\,$\mu$s} exposed stall). Live 30-layer \texttt{Qwen3.6-35B} states also exhibit heavy tails (\texttt{max$|S|=20.33709$}, \texttt{rms = 0.02635}), causing severe clipping drift under unscaled fixed-point formats.

\subsection{Core Insights, Three Technical Contributions, and Artifact}
\label{subsec:contributions}

\noindent\textbf{(1) Spatial Co-Design: Two-Level Anti-Conflict Scheduling and On-Die Width Controller (Sections~\ref{sec:moe}--\ref{sec:raprism}).} Calibration-isolated DSATUR co-activation coloring~\cite{ref50_brelaz1979dsatur} and a zero-LUT \texttt{[16*b +: cap]} bit-slice router ($E \in \{8, 64, 128, 256\}$) operate with \texttt{Po2-25\%} dual-home shadows~\cite{ref49_mitzenmacher2001po2}, 2-way Normal-Ch DDR spill, and an optional \texttt{1.0\,MiB W4A8} 4-layer lookahead probe to cut peak NMP bank depth by \texttt{20.6\%{\normalfont--}22.2\%}. An on-die 3-stage multiplier-free width controller (\texttt{RA-PRISM}, \texttt{12.0\,ns @ 250\,MHz}, \texttt{0.1294\,mm$^2$}) solves Dinkelbach width selection losslessly; its \texttt{24-bit uQ8.16} dual-price accumulator (Section~\ref{subsec:raprism_pipeline}) is scoped as a microarchitectural implementation detail that eliminates sub-LSB right-shift truncation deadzones.

\noindent\textbf{(2) Temporal Co-Design: Closed-Loop \texttt{1,024-Lane} Rank-$k$ GDN Transaction Engine (Section~\ref{sec:gdn}).} Co-locating \texttt{15.00\,MiB} state, \texttt{2.8711\,MiB} Delta-Log FIFO, and \texttt{6.1289\,MiB} hybrid KV inside \texttt{24\,MiB Banked-1R1W} (\texttt{1,024\,GB/s}) SRAM, 64 slices (\texttt{1,024} lanes, \texttt{9,216} \texttt{8$\times$8} multipliers) fuse partial commits into $\lceil k_{\mathrm{acc}}/8 \rceil$ passes hidden asynchronously behind the next NMP draft round. Mean exposed stall drops \texttt{40.0$\times$} versus periodic synchronous \texttt{DeltaLog}~\cite{ref59_lin2026deltalog} to \texttt{0.697\,$\mu$s} (\texttt{P50 = P95 = 0.0\,$\mu$s}), while live 30-layer \texttt{Qwen3.6-35B} injection confirms \texttt{100.0\%} 40-layer Top-1 match and \texttt{1.8$\times${\normalfont--}4.3$\times$} lower \texttt{1K..32K} drift under Block-32 \texttt{E8M0} scaling.

\noindent\textbf{(3) Cross-Tier Placement, Iso-Area \texttt{fc-CIM} vs.\ \texttt{All-NMP} Crossover, and Four-Tier Physical Signoff (Sections~\ref{sec:arch} and \ref{sec:eval}).} Pinning entry projections in \texttt{18\,MiB fc-CIM} while executing draft bodies across 16-channel 3D-HB NMP eliminates dynamic CIM weight writes, achieving \texttt{1,340.17\,tok/s} (\texttt{82.01\,tok/J}) on \texttt{Qwen3.6} and \texttt{1,025.81\,tok/s} (\texttt{72.54\,tok/J}) on \texttt{Qwen3-30B}. Crucially, systematic iso-area exploration against \texttt{0\,MiB All-NMP}, expanded KV SRAM, and 20--24 NMP channels establishes when Tier-0 CIM should be eliminated in favor of KV capacity or vertical bandwidth, backed by \texttt{204-pin} single-clock RTL co-simulation, live CPU BF16 HIL (\texttt{96/96 = 100.0\%}), multi-PDK OpenROAD STA, \texttt{0}-DRC \texttt{NanGate45} GDSII, and \texttt{ECP5-85K} FPGA bitstream signoff. Full RTL and simulation artifacts are released at \RepoLink.

\section{Background, Safetensors Capacity Audit, and Physical Modeling Contract}
\label{sec:background}

\subsection{Target MoE Backbones and Verified \texttt{.safetensors} Audit}
\label{subsec:safetensors_audit}

\begin{table*}[!t]
\centering
\caption{Target MoE Model Microarchitectural Specifications, Verified \texttt{.safetensors} Draft Weight Footprints, and Physical Memory Allocations}
\label{tab:models_safetensors}
\scriptsize
\setlength{\tabcolsep}{4pt}
\renewcommand{\arraystretch}{0.88}
\fittable{%
\begin{tabular}{lccc}
\toprule
\textbf{Architectural Dimension / Physical Metric} & \textbf{\texttt{Qwen3.6-35B-A3B} (\texttt{DFlash-6L})} & \textbf{\texttt{Qwen3-30B-A3B} (\texttt{DFlash2-5L})} & \textbf{\texttt{Mixtral-8x7B} / \texttt{Fine-64E} (Granularity Controls)} \\
\midrule
Decoder Layers / Attention Hybridization & \texttt{40L} (\texttt{30} GDN + \texttt{10} Full-Attn) & \texttt{48L} (\texttt{0} GDN + \texttt{48} Full-Attn) & \texttt{32L} / \texttt{28L} (Pure Full-Attn Controls) \\
Routed Experts / Single \texttt{W4} Expert Size & \texttt{256E Top-8} (\texttt{1.50\,MiB/E}) & \texttt{128E Top-8} (\texttt{2.25\,MiB/E}) & \texttt{8E Top-2} (\texttt{84.0\,MiB}) / \texttt{64E} (\texttt{2.25\,MiB}) \\
Aligned \texttt{MXFP4} Draft Body (64B-aligned) & \texttt{195.5576\,MiB} (\texttt{17.01 + 6$\times$29.76}) & \texttt{135.7890\,MiB} (\texttt{10.63 + 5$\times$25.03}) & Zero-LUT bit-slice router compatible ($E \le 256$) \\
\texttt{Raw-W4} / \texttt{INT4-g128} / Extra Selector Codebook & \texttt{184.06} / \texttt{189.81\,MiB} / \texttt{0} & \texttt{127.80} / \texttt{131.80} / \texttt{+60.63\,MiB} & Cross-granularity crossover (Sec.~\ref{subsec:moe_crossover}) \\
\texttt{28nm-18MiB-CIM} Pool Allocation & \texttt{17.01\,MiB fc} + \texttt{0.99\,MiB} L0 slice & \texttt{10.63\,MiB fc} + \texttt{7.37\,MiB} L0 slice & Analytical NMP vs.\ reload crossover ($W=1..16$) \\
\texttt{24\,MiB} On-Chip State / KV Partitioning & FP8 \texttt{15.0} + Log \texttt{2.87} + KV \texttt{6.13} (\texttt{627\,tok}) & Full \texttt{24.00\,MiB} to KV (\textbf{\texttt{512\,tok}} exact) & \texttt{0} GDN state (\texttt{100\%} Hybrid KV pool) \\
\texttt{28\,nm SCR=32} Reference Logic Die Area & \textbf{\texttt{197.78\,mm$^2$}} (\texttt{193.25\,mm$^2$} w/o probe) & \textbf{\texttt{183.63\,mm$^2$}} (no \texttt{4.55\,mm$^2$} GDN engine) & \texttt{N/A} (iso-area scaling in Table~\ref{tab:iso_area}) \\
\bottomrule
\end{tabular}%
}
\end{table*}

Table~\ref{tab:models_safetensors} summarizes our evaluated backbones and physical memory partitions. \textbf{\texttt{Qwen3.6-35B-A3B} (\texttt{40L$\times$256E Top-8})} interleaves 30 GDN layers (\texttt{32} V-heads $\times$ \texttt{128$\times$128} matrix state) with 10 GQA full-attention layers (\texttt{2} KV-heads, $d=256$) in a 3:1 ratio, totaling \texttt{10,240} routed experts at \texttt{1.50\,MiB} per \texttt{W4A8} expert~\cite{ref17_yang2025gdn,ref36_qwen2025qwen3}. \textbf{\texttt{Qwen3-30B-A3B} (\texttt{48L$\times$128E Top-8})} uses 48 pure GQA full-attention layers (\texttt{4} KV-heads, $d=128$, \texttt{0} GDN layers) with \texttt{6,144} experts (\texttt{2.25\,MiB} each)~\cite{ref36_qwen2025qwen3}. With zero GDN state, its entire \texttt{24.00\,MiB} SRAM buffers FP8 KV cache, holding exactly \textbf{\texttt{512} tokens} ($48 \times 2 \times 4 \times 128 \times 1\,\mathrm{B} = 49,152\,\mathrm{B/tok} = 0.046875\,\mathrm{MiB/tok}$). Section~\ref{subsec:moe_crossover} also analyzes \texttt{Fine-64E} and \texttt{Mixtral-8x7B} (\texttt{8E Top-2}, \texttt{84.0\,MiB/E})~\cite{ref41_jiang2024mixtral}.

Parsing \texttt{.safetensors} headers with 64-byte row alignment, \texttt{MXFP4} block formatting (1-byte \texttt{E8M0} shared exponent per 32 weights), and BF16 \texttt{RMSNorm} vectors establishes exact physical footprints. \textbf{\texttt{Qwen3.6-DFlash (6L)}} (\texttt{385,906,176} parameters) occupies \texttt{184.0576\,MiB} in \texttt{Raw-W4}, \texttt{189.8076\,MiB} in \texttt{INT4-g128}, and \textbf{\texttt{195.5576\,MiB}} in aligned \texttt{MXFP4} (\textbf{\texttt{17.0078\,MiB}} for \texttt{fc + norm} plus \textbf{\texttt{29.7583\,MiB}} per each of 6 decoder layers), while the shared \texttt{lm\_head} (\texttt{[248320, 2048]}) adds \textbf{\texttt{257.6562\,MiB}} striped across Tier-1 NMP. \textbf{\texttt{DFlash2 (5L)}} (\texttt{395,158,784} parameters) contains a \texttt{60.6250\,MiB} \texttt{W4} \texttt{candidate\_selector} lookup codebook (\texttt{127.14M} parameters) plus a \textbf{\texttt{135.7890\,MiB}} \texttt{MXFP4} 5-layer compute body (\texttt{fc = 10.6250\,MiB} and \textbf{\texttt{25.0328\,MiB}} per layer). Both \texttt{135.8{\normalfont--}195.6\,MiB} draft bodies exceed feasible 28\,nm on-die CIM capacity.

\subsection{Memory Density Calibration, Three-Clock Contract, and Static Power}
\label{subsec:physical_contract}

\begin{table*}[!t]
\centering
\caption{CMOS Memory Density Calibration Profiles and Comparison of Five Decoding Schemes on the Unified \texttt{28nm-18MiB-CIM} Substrate}
\label{tab:density_paradigms}
\scriptsize
\setlength{\tabcolsep}{3.8pt}
\renewcommand{\arraystretch}{0.88}
\fittable{%
\begin{tabular}{lccccccc}
\toprule
\textbf{Density Profile / Draft Decoding Scheme} & \textbf{CIM / 6T Density (\texttt{mm$^2$/MiB})} & \textbf{\texttt{320 / 18\,MiB} Area (\texttt{mm$^2$})} & \textbf{\texttt{331\,mm$^2$} Pool Cap (\texttt{MiB})} & \textbf{Q36 Throughput (\texttt{tok/s})} & \textbf{Energy (\texttt{mJ/tok})} & \textbf{Efficiency (\texttt{tok/J})} & \textbf{Avg.\ Power (\texttt{W})} \\
\midrule
\texttt{ISSCC26\_RawTile\_28nm} (Unclustered) & \texttt{21.8453} / \texttt{1.5200} & \texttt{8,138.58} / \texttt{551.71} & \texttt{9.42\,MiB} & \texttt{1,335.49} (\texttt{8M}) & \texttt{12.239} (\texttt{8M}) & \texttt{81.71} (\texttt{8M}) & \texttt{16.35\,W} (\texttt{8M}) \\
\textbf{\texttt{EvaCIM\_SCR32\_28nm} (Reference Base)} & \textbf{\texttt{3.9349} / \texttt{2.6899}} & \texttt{1,564.37} / \textbf{\texttt{197.78}} & \textbf{\texttt{49.41\,MiB}} & \textbf{\texttt{1,340.17}} & \textbf{\texttt{12.193}} & \textbf{\texttt{82.01}} & \textbf{\texttt{16.34\,W}} \\
\texttt{EvaCIM\_SCR64\_28nm} (\texttt{SCR=64} Sharing) & \texttt{3.3124} / \texttt{1.5200} & \texttt{1,297.16} / \texttt{146.76} & \texttt{67.69\,MiB} & \texttt{1,357.06} (\texttt{64M}) & \texttt{12.034} (\texttt{64M}) & \texttt{83.10} (\texttt{64M}) & \texttt{16.33\,W} (\texttt{64M}) \\
\texttt{CoPackaged\_7nm\_Tier0} (\texttt{7\,nm} Scale-Up) & \texttt{1.4200} / \texttt{0.4200} & \textbf{\texttt{548.64}} / \texttt{55.48} & \texttt{187.59\,MiB} & \textbf{\texttt{1,468.03}} & \textbf{\texttt{11.159}} & \textbf{\texttt{89.61}} & \textbf{\texttt{16.38\,W}} \\
\midrule
Scheme Control: \texttt{AR (Base)} / \texttt{AR-Fair-SameHW} & \texttt{0.00} / \texttt{18.00} Hot Pool & \texttt{23.41} / \texttt{179.11} & Same-substrate AR baseline & \texttt{857.63} / \texttt{1,051.34} & \texttt{23.022} / \texttt{22.677} & \texttt{43.44} / \texttt{44.10} & \texttt{19.74} / \texttt{23.84\,W} \\
Scheme Control: \texttt{MTP-3-W4} / \texttt{MTP-7-W8} & \texttt{fc+1L} (\texttt{26.58 / 53.16}) & \texttt{193.25} (\texttt{18M} pool) & Serial multi-step draft & \texttt{957.70} / \texttt{624.71} & \texttt{21.311} / \texttt{35.013} & \texttt{46.93} / \texttt{28.56} & \texttt{20.41} / \texttt{21.87\,W} \\
Scheme Control: \textbf{\texttt{DFlash-6L} / \texttt{DFlash2-5L}} & \texttt{195.56} / \texttt{135.79\,MiB} & \textbf{\texttt{197.78}} / \textbf{\texttt{183.63}} & Same \texttt{18\,MiB} CIM pool & \textbf{\texttt{1,340.17}} / \textbf{\texttt{1,025.81}} & \textbf{\texttt{12.193}} / \textbf{\texttt{13.786}} & \textbf{\texttt{82.01}} / \textbf{\texttt{72.54}} & \texttt{16.34} / \texttt{14.14\,W} \\
\bottomrule
\end{tabular}%
}
\end{table*}

Our physical hierarchy model enforces three CMOS contracts (Table~\ref{tab:density_paradigms}). \textbf{Memory Density:} Scaling a standalone \texttt{28\,nm ISSCC'26} macro (\texttt{54\,Kibit / 0.144\,mm$^2$})~\cite{ref03_wang2026mxfpcim} gives \textbf{\texttt{21.8453\,mm$^2$/MiB}}, whereas \texttt{CIM-Tuner (evacim)}~\cite{ref04_chen2026cimtuner} sub-array clustering at \textbf{\texttt{SCR=32}} (shared decoders, ADCs, write drivers) calibrates to \textbf{\texttt{3.9349\,mm$^2$/MiB}} (\texttt{3.3124\,mm$^2$/MiB} at \texttt{SCR=64}). Standard 28\,nm 6T SRAM is \textbf{\texttt{2.6899\,mm$^2$/MiB}} (\texttt{1.12$\times$} for \texttt{Banked-1R1W} = \texttt{3.0127\,mm$^2$/MiB}, dense 1RW IP reference \texttt{1.52\,mm$^2$/MiB}), with \textbf{\texttt{+15\%}} global routing overhead added atop total component area~\cite{ref04_chen2026cimtuner}. A \texttt{331\,mm$^2$} reticle fits \texttt{9.42\,MiB} (\texttt{ISSCC26} raw), \texttt{49.41\,MiB} (\texttt{EvaCIM\_SCR32\_28nm}), or \texttt{187.59\,MiB} (\texttt{7\,nm FinFET}, \texttt{1.42}/\texttt{0.42\,mm$^2$/MiB}). \textbf{Three Clock Domains:} Per OpenROAD STA (Section~\ref{subsec:signoff}), the \texttt{RA-PRISM} width controller runs at \textbf{$f_{\mathrm{ctrl}} = 250\,\mathrm{MHz}$} in 28\,nm (3 cycles = \textbf{\texttt{12.0\,ns}}, \texttt{500\,MHz}/\texttt{6.0\,ns} in 7\,nm), on-die CIM runs at \textbf{$f_{\mathrm{cim}} = 400\,\mathrm{MHz}$} capped by the \textbf{\texttt{204.8\,GB/s}} write ceiling (\texttt{4\,$\times$\,1024-bit}, \texttt{0.27\,pJ/bit}), and 64-slice Rank-$k$ GDN plus 16-channel 3D-HB NMP run at \textbf{$f_{\mathrm{nmp\_gdn}} = 500\,\mathrm{MHz}$} (\texttt{256\,GB/s} NMP read). \textbf{Static Power:} Logic leakage (\texttt{0.22\,mW/MiB} CIM + \texttt{0.35\,mW/MiB} 6T + \texttt{15\,mW} base logic) and \textbf{\texttt{300\,mW} 3D-HB DRAM standby power} integrate over every round's duration, preserving $P_{\mathrm{avg}} = T_{\mathrm{tok/s}} \cdot E_{\mathrm{tot}} / 1000$. In Table~\ref{tab:density_paradigms} (bottom), serial multi-step \texttt{MTP-7-W8} drops to \texttt{624.71\,tok/s} (\texttt{40.6\%} below \texttt{AR-Fair-SameHW}) due to 7 sequential steps and repeated \texttt{257.66\,MiB lm\_head} reads~\cite{ref25_cai2024medusa}, whereas single-pass \texttt{DFlash-6L}/\texttt{DFlash2-5L}~\cite{ref20_chen2026dflash} reach \texttt{1,340.17} and \texttt{1,025.81\,tok/s}.

\section{ResiSpec-CIM System Architecture and Iso-Area Design-Space Positioning}
\label{sec:arch}

\begin{figure*}[!t]
\centering
\includegraphics[width=0.90\textwidth]{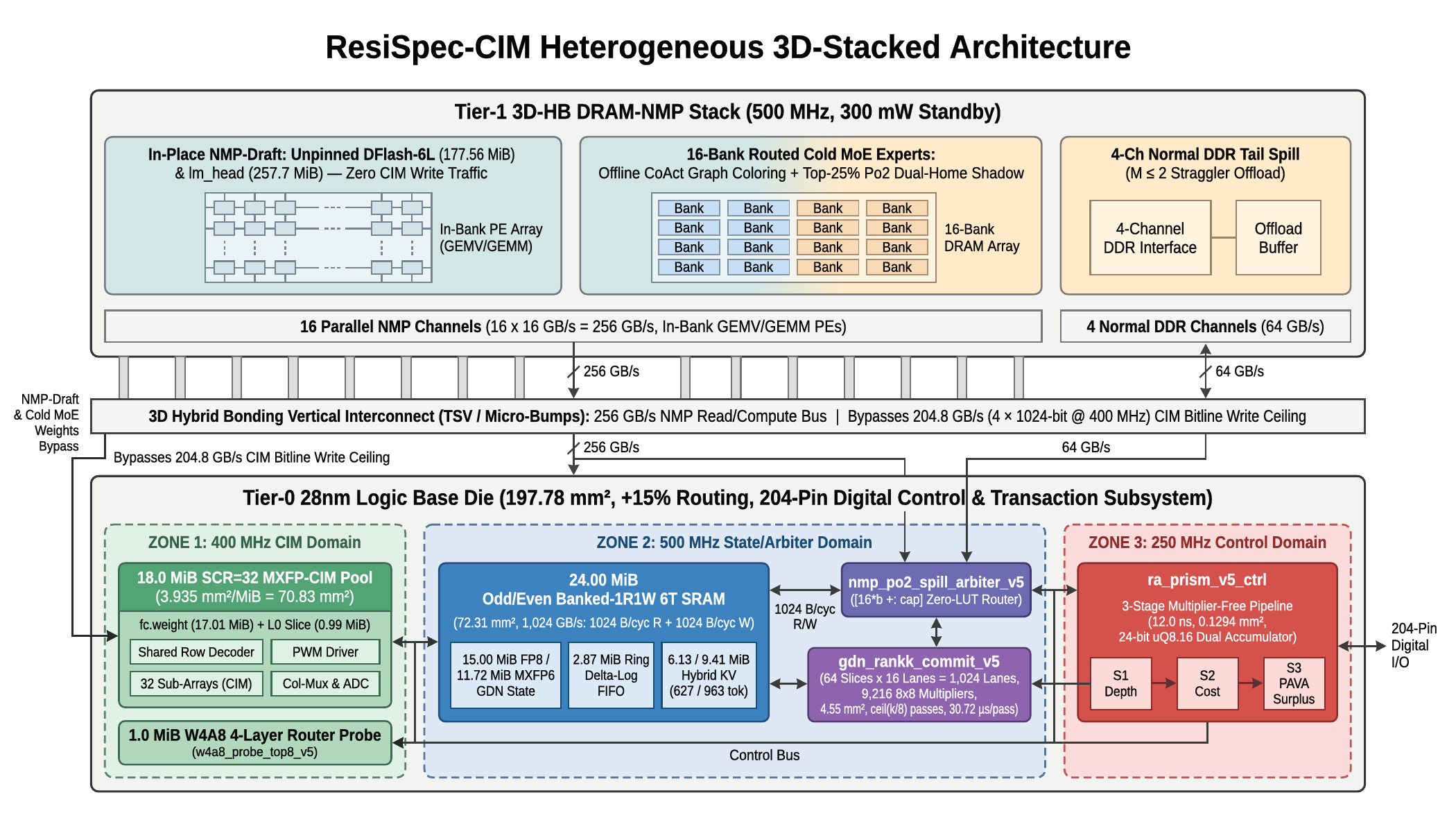}
\caption{ResiSpec-CIM 28\,nm heterogeneous Tier-0 SRAM-CIM and Tier-1 3D-HB DRAM-NMP system architecture, three-clock-domain partitioning (\texttt{250/400/500\,MHz}), and \texttt{24\,MiB Banked-1R1W} state/KV memory organization.}
\label{fig:arch_overview}
\end{figure*}

Fig.~\ref{fig:arch_overview} shows ResiSpec-CIM vertically coupling a Tier-0 logic/CIM die to a Tier-1 3D-stacked DRAM-NMP die via hybrid bonding (\texttt{16} NMP channels at \texttt{256\,GB/s} + \texttt{4} standard DDR channels at \texttt{64\,GB/s})~\cite{ref08_li2024specpim,ref09_li2025h2llm,ref10_zhao2025toksim,ref46_heo2024neupims,ref47_park2024attacc}.

\subsection{\texorpdfstring{\texttt{18\,MiB fc-CIM + 16-ch NMP-Draft} Execution}{18 MiB fc-CIM + 16-ch NMP-Draft Execution}}
\label{subsec:fc_cim_nmp_draft}

Streaming \texttt{135.79{\normalfont--}195.56\,MiB} draft weights into a \texttt{32\,MiB} double-buffered CIM pool (\texttt{28nm-32MiB-DB256}) incurs \texttt{2,665.71\,ms} of cumulative write stalls. In \texttt{28nm-18MiB-CIM}, ResiSpec-CIM matches weight placement to reuse and write asymmetry. \textbf{On-Die Entry Pinning (\texttt{fc-CIM}):} Tier-0's \texttt{18.0\,MiB SCR=32} CIM pins the multi-layer hidden-state fusion matrix \texttt{fc.weight} (\texttt{17.0078\,MiB} + \texttt{0.99\,MiB} L0 slice on \texttt{Qwen3.6}, or \texttt{10.6250\,MiB} + \texttt{7.375\,MiB} L0 slice on \texttt{Qwen3-30B}), while an adjacent \texttt{1.0\,MiB} CIM macro holds the 4-layer \texttt{W4A8} routing probe, eliminating multi-layer feature-fusion I/O round-trips every round. \textbf{In-Place Near-Memory Draft (\texttt{NMP-Draft}):} The remaining \texttt{177.56\,MiB} (\texttt{DFlash-6L}) or \texttt{117.79\,MiB} (\texttt{DFlash2-5L}) decoder layers remain permanently striped across Tier-1's 16 3D-HB DRAM-NMP channels (\texttt{7.4{\normalfont--}11.1\,MiB/ch}) for in-place GEMV/GEMM and parallel \texttt{lm\_head} projection. Dynamic off-chip-to-CIM weight writes drop to zero, bypassing the \texttt{204.8\,GB/s} write ceiling. Because Tier-1 NMP already sustains \texttt{256\,GB/s} parallel in-place execution, Section~\ref{subsec:dse_iso_area} also tests whether eliminating this \texttt{18\,MiB} Tier-0 \texttt{fc-CIM} macro altogether (\texttt{0\,MiB All-NMP}) yields higher silicon efficiency under iso-area constraints.

\begin{figure*}[!t]
\centering
\includegraphics[trim=0 13 0 13,clip,width=0.90\textwidth]{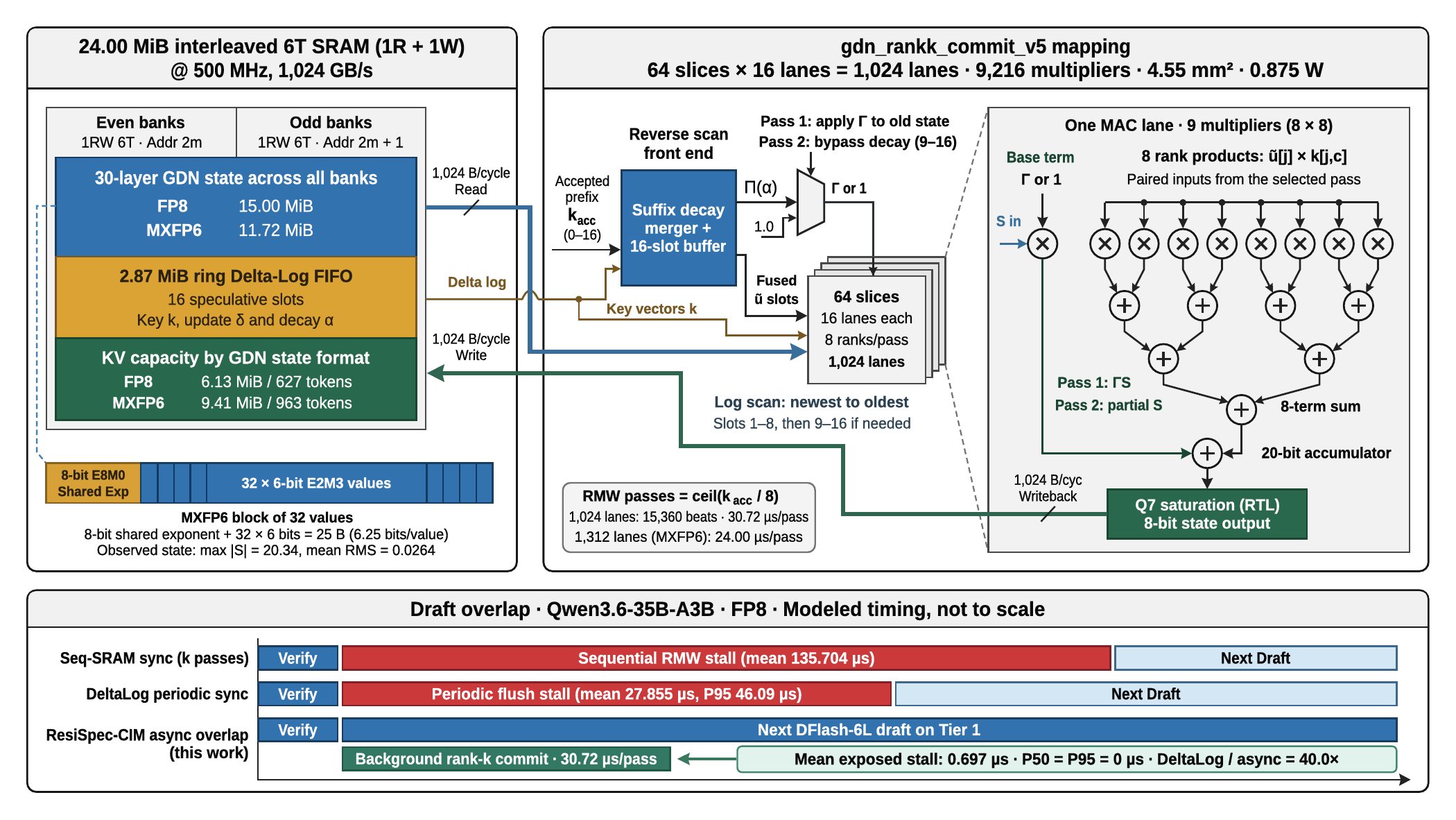}
\caption{Rank-$k$ GDN commit engine with 64 slices, 1,024 lanes and 24\,MiB of interleaved SRAM. Each lane sums eight rank products and then adds the base term. The FP8 timeline compares asynchronous commit with sequential SRAM updates and periodic \texttt{DeltaLog} flushes~\cite{ref59_lin2026deltalog}.}
\label{fig:hw_gdn_datapath}
\end{figure*}

\subsection{Four Reference Engineering Configurations}
\label{subsec:four_configs}

We evaluate four baseline configurations plus the iso-area \texttt{All-NMP} family (\texttt{Arch\_A}--\texttt{Arch\_F24\_Iso}):
(1) \textbf{\texttt{28nm-12.5MiB-Stress} (\texttt{172.89\,mm$^2$})}, streaming unpinned draft layers serially over \texttt{64\,GB/s} into a \texttt{12.5\,MiB} CIM pool.
(2) \textbf{\texttt{28nm-32MiB-DB256} (\texttt{261.13\,mm$^2$})}, pairing \texttt{4.0\,MiB} ping-pong buffers with a \texttt{256\,GB/s} external bus to test the \texttt{204.8\,GB/s} bitline write ceiling.
(3) \textbf{\texttt{28nm-18MiB-CIM} (\texttt{197.78\,mm$^2$} on \texttt{Qwen3.6} / \texttt{183.63\,mm$^2$} on \texttt{Qwen3-30B})}, comprising \texttt{70.828\,mm$^2$} (\texttt{18\,MiB} CIM) + \texttt{3.935\,mm$^2$} (\texttt{1\,MiB} probe) + \texttt{72.305\,mm$^2$} (\texttt{24\,MiB Banked-1R1W} 6T SRAM) + \texttt{20.230\,mm$^2$} base SoC + \texttt{4.5536\,mm$^2$} projected 64-slice GDN array + \texttt{0.1294\,mm$^2$} \texttt{RA-PRISM} controller + \texttt{25.797\,mm$^2$} (\texttt{15\%} global routing) = \texttt{197.778\,mm$^2$}.
(4) \textbf{\texttt{7nm-320MiB-Scale} (\texttt{546.29\,mm$^2$})}, a \texttt{500\,MHz} 7\,nm FinFET upper bound pinning all of \texttt{DFlash-6L} plus \texttt{123\,MiB} of hot experts.

\subsection{\texorpdfstring{Tile-Accurate Double-Buffering and \texttt{204.8\,GB/s} Write-Ceiling Model}{Tile-Accurate Double-Buffering and 204.8 GB/s Write-Ceiling Model}}
\label{subsec:write_ceiling_model}

In our tile-accurate streaming draft model, unpinned draft tiles $B_t$ (with prefetched bytes $B_{\mathrm{pref},t}$ and bus efficiency $\eta_{\mathrm{bus}} = 0.85$) alternate across \texttt{2.0{\normalfont--}4.0\,MiB} ping-pong banks, bounded by external bus rate and the \texttt{204.8\,GB/s} (\texttt{4\,$\times$\,1024-bit @ 400\,MHz}) aggregate CIM bitline write limit:
\begin{equation}
L_{\mathrm{load},t} = \max\!\left(\frac{B_t - B_{\mathrm{pref},t}}{\mathrm{BW}_{\mathrm{ext}} \cdot \eta_{\mathrm{bus}}},\; \frac{B_t}{204.8\,\mathrm{GB/s}}\right).
\label{eq:tile_write_ceiling}
\end{equation}
With bank-exclusive scheduling ($t_{\mathrm{load\_start},t} = \max(t_{\mathrm{bus\_free}}, t_{\mathrm{bank\_busy}}[t \mathbin{\&} 1])$, $t_{\mathrm{comp\_start},t} = \max(t_{\mathrm{comp\_free}}, t_{\mathrm{load\_done},t})$), once $\mathrm{BW}_{\mathrm{ext}} > 240.9\,\mathrm{GB/s}$ ($240.9 \times 0.85 \approx 204.8$), streaming runtime locks at \texttt{2,911.34\,ms} (\texttt{1,145.07\,tok/s} at both \texttt{256} and \texttt{512\,GB/s}). Physically, this ceiling arises from internal \texttt{6T/8T MXFP-CIM} write drivers, wordline pulse widths, and column muxes: driving \texttt{4\,$\times$\,1024-bit} bitlines within one \texttt{2.5\,ns} (\texttt{400\,MHz}) cycle requires full bitline precharge, differential write swing (\texttt{0.27\,pJ/bit}), and read-port isolation, whereas widening internal write ports to \texttt{4\,$\times$\,4096-bit} balloons transient write current, column capacitance, and read-disturb risk while serializing unhidden writes onto $T_{\mathrm{draft}}(W)$.

\section{\texorpdfstring{Closed-Loop Rank-$k$ GDN State Transaction Engine and Numerical Fidelity}{Closed-Loop Rank-k GDN State Transaction Engine and Numerical Fidelity}}
\label{sec:gdn}

\begin{figure*}[!t]
\centering
\includegraphics[width=0.78\textwidth]{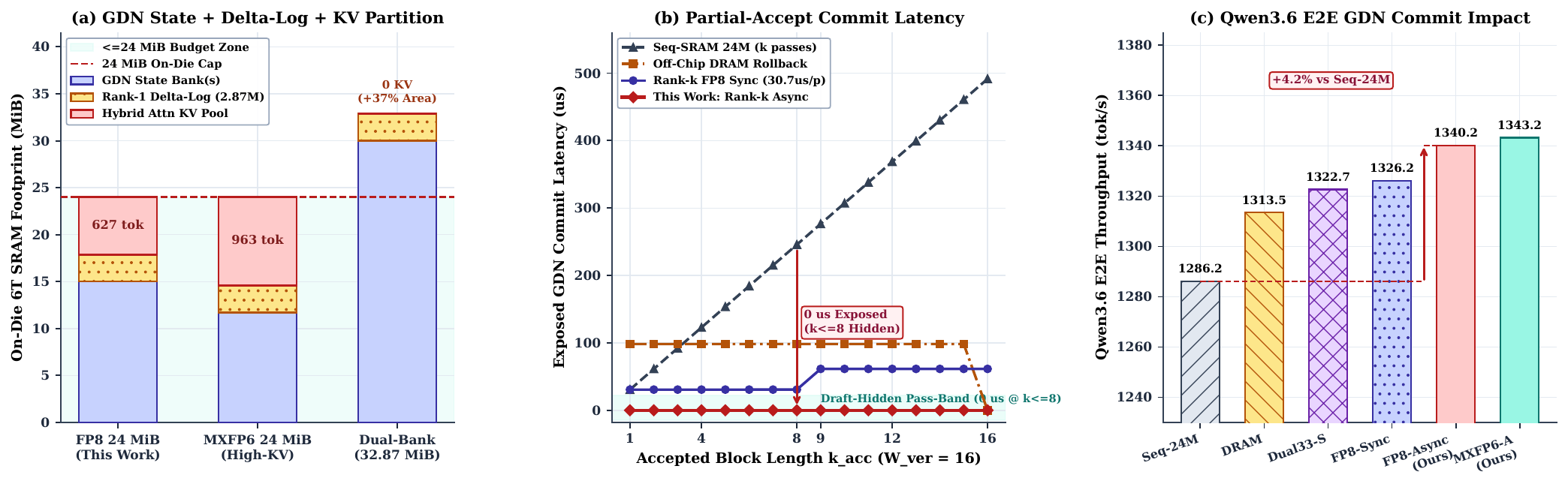}
\caption{(a) \texttt{24\,MiB} on-chip 6T SRAM partitioning across GDN state, Rank-1 Delta-Log FIFO, and hybrid KV window, (b) partial-acceptance commit latency scaling across $k_{\mathrm{acc}} \in [1, 16]$, and (c) \texttt{Qwen3.6-35B-A3B} throughput across GDN commit regimes.}
\label{fig:gdn_physics}
\end{figure*}

\subsection{\texorpdfstring{64-Slice \texttt{1,024-Lane} Datapath, SRAM Ports, and \texttt{MXFP6}}{64-Slice 1,024-Lane Datapath, SRAM Ports, and MXFP6}}
\label{subsec:gdn_datapath}

In \texttt{Qwen3.6-35B-A3B}'s 30 GDN layers~\cite{ref17_yang2025gdn}, \texttt{32} heads $\times$ $128 \times 128$ matrices occupy $30 \times 32 \times 128 \times 128 \times 1\,\mathrm{B} = 15,728,640\,\mathrm{B} = \mathbf{15.0000\,\mathrm{MiB}}$ in \texttt{FP8}. A 16-slot ring \texttt{Delta-Log FIFO} buffering Rank-1 tuples ($\mathbf{k}_t, \boldsymbol{\delta}_t \in \mathbb{R}^{32 \times 128}$ in BF16 plus $\alpha_t$, totaling $3,010,560\,\mathrm{B} = \mathbf{2.8711\,\mathrm{MiB}}$) shares the \texttt{24.00\,MiB} 6T SRAM (Fig.~\ref{fig:hw_gdn_datapath}, left, and Fig.~\ref{fig:gdn_physics}(a)), leaving \texttt{6.1289\,MiB} for the 10 full-attention layers (\textbf{\texttt{627} tokens} at $10,240\,\mathrm{B/tok}$).

Exploiting bilinearity of $\mathbf{S}_t = \alpha_t \mathbf{S}_{t-1} + \mathbf{k}_t \boldsymbol{\delta}_t^\top$, the reverse-scan front end in Fig.~\ref{fig:hw_gdn_datapath} folds suffix decay factors into the updates during commit setup. Each RMW pass processes up to eight updates:
\begin{equation}
\mathbf{S}_{t_0 + k} = \Bigl(\prod_{j=1}^{k}\alpha_{t_0+j}\Bigr)\mathbf{S}_{t_0} + \sum_{j=1}^{k}\underbrace{\Bigl(\prod_{m=j+1}^{k}\alpha_{t_0+m}\Bigr)}_{\text{fused suffix decay}}\mathbf{k}_{t_0+j}\boldsymbol{\delta}_{t_0+j}^\top,
\label{eq:gdn_rankk}
\end{equation}
compressing any $1 \le k_{\mathrm{acc}} \le 16$ commit into $\lceil k_{\mathrm{acc}}/8 \rceil \in \{1, 2\}$ passes via a first-pass decay gate (Pass~1 scales $\mathbf{S}_{t_0}$ by $\Gamma$; Pass~2 accumulates ranks 9--16 with unity base factor). The RTL module \texttt{gdn\_rankk\_commit\_v5} implements one 16-lane slice (Fig.~\ref{fig:gdsii_fpga}(b)). The system model uses 64 slices for \textbf{1,024 parallel lanes}. Each lane houses \texttt{1} decay + \texttt{8} rank-1 \texttt{8$\times$8} multipliers (\texttt{9} multipliers feeding a 9-to-1 adder tree into a 20-bit accumulator, \texttt{LTP = 54}), totaling $1,024 \times 9 = \mathbf{9,216}$ \textbf{\texttt{8$\times$8} multipliers}. From single-slice OpenSTA results and VCD activity ($\alpha=0.0561$), we estimate \textbf{4.5536\,mm$^2$} and \textbf{0.875\,W} for the 64-slice array at 28\,nm. We use these projections in place of raw \texttt{Yosys} gate-equivalent estimates (\texttt{7.70M\,GE}, \texttt{3.4667\,mm$^2$}, \texttt{2.70\,W} 100\%-toggle ceiling).

Table~\ref{tab:gdn_deltalog} summarizes the SRAM port and \texttt{MXFP6} hardware trade-offs at \texttt{500\,MHz} ($15,728,640 / 1,024 = 15,360$ RMW beats = \textbf{\texttt{30.720\,$\mu$s/pass}} at \texttt{1,024\,GB/s}):
(1) \textbf{\texttt{Banked-1R1W} (\texttt{1.12$\times$} area, primary)} interleaves odd/even 6T banks (\texttt{Addr $2m$}/\texttt{$2m{+}1$}) for single-cycle conflict-free \texttt{1R+1W} (\texttt{72.305\,mm$^2$} SRAM, \textbf{\texttt{197.778\,mm$^2$}} die, \texttt{30.720\,$\mu$s/pass}, \texttt{1,340.17\,tok/s}).
(2) \textbf{\texttt{DP-8T 1R1W} (\texttt{1.45$\times$} area)} adds \textbf{\texttt{+17.075\,mm$^2$}} (\texttt{214.853\,mm$^2$} die) for identical \texttt{1,340.17\,tok/s} (\texttt{6.238\,tok/s/mm$^2$}).
(3) \textbf{\texttt{Single-Port 1RW-6T} (\texttt{1.00$\times$} area)} halves bandwidth to \texttt{512\,GB/s}, doubling pass time to \textbf{\texttt{61.440\,$\mu$s}} (\texttt{1.393\,$\mu$s} mean exposed, \texttt{P99 = 61.452\,$\mu$s}), yet async draft hiding limits throughput loss to \texttt{0.02\%} (\textbf{\texttt{1,339.89\,tok/s}}) while saving \texttt{8.909\,mm$^2$} (\texttt{188.869\,mm$^2$}, \texttt{7.094\,tok/s/mm$^2$}).
(4) \textbf{\texttt{MXFP6} compute-capacity decoupling:} Block-32 \texttt{E8M0 + E2M3} (\texttt{25\,B/32 elems} = \texttt{6.25\,bit/elem}) shrinks state to \textbf{\texttt{11.7188\,MiB}}, expanding hybrid KV by \texttt{53.6\%} to \textbf{\texttt{9.4102\,MiB} (\texttt{963\,tok})}. At fixed \textbf{64 slices / \texttt{1,024} lanes} (\texttt{15,360} block-aligned beats), pass latency stays \textbf{\texttt{30.720\,$\mu$s}} (\textbf{\texttt{1,343.22\,tok/s}} from higher KV hit rate), whereas scaling compute to \textbf{82 slices / \texttt{1,312} lanes (\texttt{11,808} muls, \texttt{199.458\,mm$^2$})} cuts beats to \texttt{12,000} and pass time to \textbf{\texttt{24.000\,$\mu$s}} (\texttt{1,343.27\,tok/s}).

\subsection{\texorpdfstring{Async Draft Hiding and Comparison Against \texttt{DeltaLog}}{Async Draft Hiding and Comparison Against DeltaLog}}
\label{subsec:gdn_async_deltalog}

\begin{table*}[!t]
\centering
\caption{Rank-$k$ GDN Engine SRAM Port Topologies, \texttt{MXFP6} Compute-Capacity Decoupling, and Tail-Stall Quantile Comparison Against \texttt{DeltaLog}~\cite{ref59_lin2026deltalog} on \texttt{Qwen3.6-35B-A3B}}
\label{tab:gdn_deltalog}
\scriptsize
\setlength{\tabcolsep}{3.3pt}
\renewcommand{\arraystretch}{0.88}
\fittable{%
\begin{tabular}{lcccccccc}
\toprule
\textbf{GDN Transaction \& SRAM Regime} & \textbf{Slices / Lanes (\texttt{8$\times$8} Muls)} & \textbf{State / KV (\texttt{MiB} / \texttt{tok})} & \textbf{Die Area (\texttt{mm$^2$})} & \textbf{Throughput (\texttt{tok/s})} & \textbf{Raw Commit ($\mu$s)} & \textbf{Exposed Mean ($\mu$s)} & \textbf{\texttt{P50 / P95 / P99 / Max} ($\mu$s)} & \textbf{Exposed Ratio} \\
\midrule
\texttt{Off-Chip DRAM Sync} & \texttt{N/A} (Off-chip \texttt{H2-NMP} reload) & \texttt{0} on-chip (\texttt{0\,tok}) & \texttt{109.391} & \texttt{1,313.50} & \texttt{30.267} & \texttt{30.267} & \texttt{0.002 / 98.30 / 98.30 / 98.30} & \texttt{100.0\%} \\
\texttt{Seq-SRAM-24MB Sync} & Sequential unrolled ($k$ RMW passes) & \texttt{15.00} / \texttt{6.13} (\texttt{627t}) & \texttt{183.632} & \texttt{1,286.19} & \texttt{135.704} & \texttt{135.704} & \texttt{92.17 / 307.24 / 307.24 / 491.59} & \texttt{100.0\%} \\
\texttt{DeltaLog Periodic Sync}~\cite{ref59_lin2026deltalog} & Deferred log periodic sync flush & \texttt{15.00}+Log / \texttt{627t} & \texttt{197.778} & \texttt{1,330.57} & \texttt{27.855} & \texttt{27.855} & \texttt{30.72 / 46.09 / 46.10 / 76.82} & \texttt{100.0\%} \\
\texttt{Rank-k FP8 Sync} & \texttt{64}-Slice \texttt{1,024L} (\texttt{9,216}) & \texttt{15.00} / \texttt{6.13} (\texttt{627t}) & \texttt{197.778} & \texttt{1,326.18} & \texttt{32.971} & \texttt{32.971} & \texttt{30.73 / 61.47 / 61.47 / 61.48} & \texttt{100.0\%} \\
\texttt{Rank-k Dual-33MB Sync} & \texttt{64}-Slice \texttt{1,024L} (Dual Bank) & \texttt{30.00} / \texttt{0} (\texttt{0\,tok}) & \texttt{228.512} & \texttt{1,322.67} & \texttt{9.252} & \texttt{9.252} & \texttt{0.002 / 30.73 / 30.74 / 61.46} & \texttt{100.0\%} \\
\texttt{Rank-k Async (1RW-6T)} & \texttt{64}-Slice \texttt{1,024L} (\texttt{512\,GB/s}) & \texttt{15.00} / \texttt{6.13} (\texttt{627t}) & \texttt{188.869} & \texttt{1,339.89} & \texttt{65.374} & \texttt{1.393} & \texttt{0.0 / 0.0 / 61.45 / 122.92} & \texttt{1.95\%} \\
\textbf{\texttt{Rank-k Async (Banked-1R1W)}} & \textbf{\texttt{64}-Slice \texttt{1,024L} (\texttt{1024\,GB/s})} & \textbf{\texttt{15.00} / \texttt{6.13} (\texttt{627t})} & \textbf{\texttt{197.778}} & \textbf{\texttt{1,340.17}} & \textbf{\texttt{32.694}} & \textbf{\texttt{0.697}} & \textbf{\texttt{0.0 / 0.0 / 30.73 / 61.48}} & \textbf{\texttt{1.95\%}} \\
\texttt{DP-8T 1R1W (Full Dual-Port)} & \texttt{64}-Slice \texttt{1,024L} (\texttt{1024\,GB/s}) & \texttt{15.00} / \texttt{6.13} (\texttt{627t}) & \texttt{214.853} & \texttt{1,340.17} & \texttt{32.694} & \texttt{0.697} & \texttt{0.0 / 0.0 / 30.73 / 61.48} & \texttt{1.95\%} \\
\texttt{MXFP6 Async (1024L Fixed)} & \texttt{64}-Slice \texttt{1,024L} (\texttt{9,216}) & \texttt{11.72} / \texttt{9.41} (\texttt{963t}) & \texttt{197.985} & \texttt{1,343.22} & \texttt{32.873} & \texttt{0.655} & \texttt{0.0 / 0.0 / 30.73 / 61.47} & \texttt{1.92\%} \\
\texttt{MXFP6 Async (1312L Scaled)} & \texttt{82}-Slice \texttt{1,312L} (\texttt{11,808}) & \texttt{11.72} / \texttt{9.41} (\texttt{963t}) & \texttt{199.458} & \texttt{1,343.27} & \texttt{25.685} & \texttt{0.512} & \texttt{0.0 / 0.0 / 24.01 / 48.03} & \texttt{1.92\%} \\
\bottomrule
\end{tabular}%
}
\end{table*}

During target verification, speculative $(\mathbf{k}_t, \boldsymbol{\delta}_t, \alpha_t)$ tuples append to the ring \texttt{Delta-Log FIFO} without altering committed state. Once $k_{\mathrm{acc}}$ resolves, Tier-0 commits $\mathbf{S}_{t_0 + k_{\mathrm{acc}}}$ \emph{concurrently} while Tier-1 NMP executes \texttt{DFlash-6L} draft round $t+1$ (Fig.~\ref{fig:hw_gdn_datapath}, bottom). Because NMP drafting (\texttt{68{\normalfont--}145\,$\mu$s}) exceeds single-pass Rank-$k$ commit (\texttt{30.72\,$\mu$s}, covering \texttt{71.03\%} of rounds with $k_{\mathrm{acc}} \le 8$), commits hide completely on \texttt{98.05\%} of rounds. In Table~\ref{tab:gdn_deltalog}, periodic synchronous \textbf{\texttt{DeltaLog}}~\cite{ref59_lin2026deltalog} cuts mean exposed stall from \texttt{135.704\,$\mu$s} (\texttt{Seq-SRAM-24MB}, \texttt{P95 = 307.24\,$\mu$s}, \texttt{1,286.19\,tok/s}) to \textbf{\texttt{27.855\,$\mu$s}} (\texttt{1,330.57\,tok/s}), yet exposes stalls on \texttt{100.0\%} of flushes (\texttt{P95 = 46.09\,$\mu$s}, \texttt{Max = 76.82\,$\mu$s}). ResiSpec-CIM's async \texttt{Banked-1R1W} engine reaches \textbf{\texttt{P50 = P95 = 0.0\,$\mu$s}} and \textbf{\texttt{0.697\,$\mu$s}} mean exposed stall (\textbf{\texttt{40.0$\times$} lower} than \texttt{DeltaLog}, \texttt{+14.00\,tok/s} over \texttt{Rank-k FP8 Sync}), while \texttt{Dual-33MB Sync} (\texttt{228.51\,mm$^2$}) loses on-chip KV and trails at \texttt{1,322.67\,tok/s}.

\subsection{\texorpdfstring{Four-Level Lossless Taxonomy and Live 30-Layer \texttt{Qwen3.6-35B} Audit}{Four-Level Lossless Taxonomy and Live 30-Layer Qwen3.6-35B Audit}}
\label{subsec:gdn_numerical_fidelity}

\begin{table*}[!t]
\centering
\caption{Live 30-Layer \texttt{Qwen3.6-35B-A3B} GDN State and 40-Layer Next-Token Logits Audit (\texttt{3$\times$8 = 24} Chained Steps) Plus \texttt{1K..32K} Long-Context Relative-$L_2$ State Drift}
\label{tab:gdn_fidelity}
\scriptsize
\setlength{\tabcolsep}{3.8pt}
\renewcommand{\arraystretch}{0.88}
\fittable{%
\begin{tabular}{llcccccccc}
\toprule
\textbf{State Format} & \textbf{Commit Mode} & \textbf{\texttt{k=16} 1-Win Rel-$L_2$} & \textbf{\texttt{3$\times$8=24} State Rel-$L_2$ (Max)} & \textbf{40L Next-Tok Mean KL} & \textbf{Top-1 / Top-5 (\%)} & \textbf{\texttt{1K} Rel-$L_2$} & \textbf{\texttt{4K} Rel-$L_2$} & \textbf{\texttt{16K} Rel-$L_2$} & \textbf{\texttt{32K} Rel-$L_2$} \\
\midrule
\texttt{FP32} (Ref.) & \texttt{Seq} / \texttt{Rank-k} & \texttt{0.000000} & \texttt{0.000000} (\texttt{0.0000}) & \texttt{0.000000} & \texttt{100.0 / 100.0} & \texttt{0.000000} & \texttt{0.000000} & \texttt{0.000000} & \texttt{0.000000} \\
\texttt{BF16} & \texttt{Seq} & \texttt{0.005315} & \texttt{0.006390} (\texttt{0.0118}) & \texttt{0.001717} & \texttt{100.0 / 100.0} & \texttt{0.035074} & \texttt{0.135396} & \texttt{0.199826} & \texttt{0.224387} \\
\texttt{BF16} & \texttt{Rank-k} & \texttt{0.002487} & \texttt{0.002711} (\texttt{0.0043}) & \texttt{0.000015} & \texttt{100.0 / 100.0} & \texttt{0.006381} & \texttt{0.023826} & \texttt{0.042580} & \texttt{0.052540} \\
\texttt{Q7\_Block32} & \texttt{Seq} & \texttt{0.026837} & \texttt{0.029681} (\texttt{0.0391}) & \texttt{0.002268} & \texttt{100.0 / 100.0} & \texttt{0.136821} & \texttt{0.259165} & \texttt{0.323183} & \texttt{0.325186} \\
\textbf{\texttt{Q7\_Block32}} & \textbf{\texttt{Rank-k}} & \textbf{\texttt{0.020247}} & \textbf{\texttt{0.021186}} (\texttt{0.0254}) & \textbf{\texttt{0.000546}} & \textbf{\texttt{100.0 / 95.0}} & \textbf{\texttt{0.032615}} & \textbf{\texttt{0.094922}} & \textbf{\texttt{0.167304}} & \textbf{\texttt{0.159957}} \\
\texttt{FP8\_E4M3} & \texttt{Seq} & \texttt{0.068135} & \texttt{0.079068} (\texttt{0.1277}) & \texttt{0.001717} & \texttt{100.0 / 100.0} & \texttt{0.428793} & \texttt{0.577100} & \texttt{0.591946} & \texttt{0.618226} \\
\textbf{\texttt{FP8\_E4M3}} & \textbf{\texttt{Rank-k}} & \textbf{\texttt{0.038942}} & \textbf{\texttt{0.042158}} (\texttt{0.0559}) & \textbf{\texttt{0.000438}} & \textbf{\texttt{100.0 / 100.0}} & \textbf{\texttt{0.216288}} & \textbf{\texttt{0.305512}} & \textbf{\texttt{0.344607}} & \textbf{\texttt{0.327719}} \\
\texttt{MXFP6\_bs32} & \texttt{Seq} & \texttt{0.079467} & \texttt{0.090388} (\texttt{0.1282}) & \texttt{0.023133} & \textbf{\texttt{75.0 / 100.0}} & \texttt{0.444511} & \texttt{0.595898} & \texttt{0.610640} & \texttt{0.635014} \\
\textbf{\texttt{MXFP6\_bs32}} & \textbf{\texttt{Rank-k}} & \textbf{\texttt{0.052065}} & \textbf{\texttt{0.055151}} (\texttt{0.0720}) & \textbf{\texttt{0.005981}} & \textbf{\texttt{100.0 / 100.0}} & \textbf{\texttt{0.230597}} & \textbf{\texttt{0.320455}} & \textbf{\texttt{0.355521}} & \textbf{\texttt{0.344491}} \\
\texttt{Q7\_Unscaled} & \texttt{Seq} & \texttt{0.409779} & \texttt{0.420686} (\texttt{0.8587}) & \texttt{0.100381} & \texttt{100.0 / 95.0} & \texttt{0.543201} & \texttt{0.589500} & \texttt{0.582025} & \texttt{0.593468} \\
\texttt{Q7\_Unscaled} & \texttt{Rank-k} & \texttt{0.440005} & \texttt{0.449203} (\texttt{0.8328}) & \texttt{0.089570} & \texttt{100.0 / 90.0} & \texttt{0.454001} & \texttt{0.480919} & \texttt{0.486432} & \texttt{0.496615} \\
\bottomrule
\end{tabular}%
}
\end{table*}

We separate four fidelity levels: \emph{Level 1} (exact speculative rejection/greedy verification, verified at \texttt{96/96 = 100.0\%} in live HIL), \emph{Level 2} (\texttt{FP32} algebraic equivalence between \texttt{Seq} and Eq.~\eqref{eq:gdn_rankk}, verified across 4 held-out prompts $\times$ 24 steps on all 30 live \texttt{Qwen3.6-35B} GDN layers with \textbf{zero relative-$L_2$ error}, \texttt{0.00e+00} mean and max, against native PyTorch recurrent states), \emph{Level 3} (state storage numerical format fidelity across \texttt{BF16/FP8/MXFP6/Q7}, where live 30-layer states show \texttt{rms = 0.02635}, \texttt{p99 = 0.02364}, and heavy-tailed \textbf{\texttt{max$|S|$ = 20.33709}} with \texttt{0.0139\%} mean and \texttt{0.2174\%} peak-layer elements $>1.0$), and \emph{Level 4} (optional approximate \texttt{BankTieBreak} evaluated separately in Section~\ref{subsec:quarantined}).

Injecting quantized 30-layer states into the 40-layer \texttt{Qwen3.6-35B} backbone over \texttt{3$\times$8 = 24} steps and extrapolating to \texttt{1K..32K} (Table~\ref{tab:gdn_fidelity}, Fig.~\ref{fig:fidelity_iso_area}(a)--(b)) reveals three properties. (1) \textbf{Rank-$k$ cuts re-rounding error:} \texttt{FP8\_E4M3\_RankK} halves 24-step state error vs.\ \texttt{Seq} (\texttt{0.042158} vs.\ \texttt{0.079068}, KL \texttt{0.000438} vs.\ \texttt{0.001717}), and \textbf{\texttt{MXFP6\_RankK} restores \texttt{100.0\%} Top-1 match} (KL \texttt{0.005981}) whereas 24-step \texttt{MXFP6\_Seq} drops to \texttt{75.0\%} Top-1 (KL \texttt{0.023133}). (2) \textbf{Block-32 \texttt{E8M0} scaling is essential:} \texttt{Q7\_Unscaled} clips outliers (\texttt{0.4207{\normalfont--}0.4492} Rel-$L_2$, \texttt{0.8587} max, drifting to \texttt{0.9464{\normalfont--}0.9915} in early layers), whereas \texttt{Q7\_Block32\_RankK} (\texttt{8.25\,bit/elem}) achieves \texttt{0.021186} Rel-$L_2$. (3) \textbf{\texttt{1K..32K} drift disclosure:} Across \texttt{L0/L14/L28}, Rank-$k$ lowers \texttt{32K} drift by \textbf{\texttt{1.8$\times${\normalfont--}4.3$\times$}} (\texttt{0.0525} vs.\ \texttt{0.2244} in \texttt{BF16}, \texttt{0.1600} vs.\ \texttt{0.3252} in \texttt{Q7\_Block32}). Because unrefreshed \texttt{32K} \texttt{FP8}/\texttt{MXFP6\_RankK} reaches \texttt{0.3277}/\texttt{0.3445} Rel-$L_2$ (\texttt{0.6182}/\texttt{0.6350} in \texttt{Seq}), periodic BF16 anchor refresh or \texttt{Q7\_Block32} is recommended past \texttt{16K{\normalfont--}32K} tokens.

\section{High-Entropy MoE Locality, Offline Co-Activation Coloring, and Two-Level Conflict Mitigation}
\label{sec:moe}

\begin{figure*}[!t]
\centering
\includegraphics[width=0.78\textwidth]{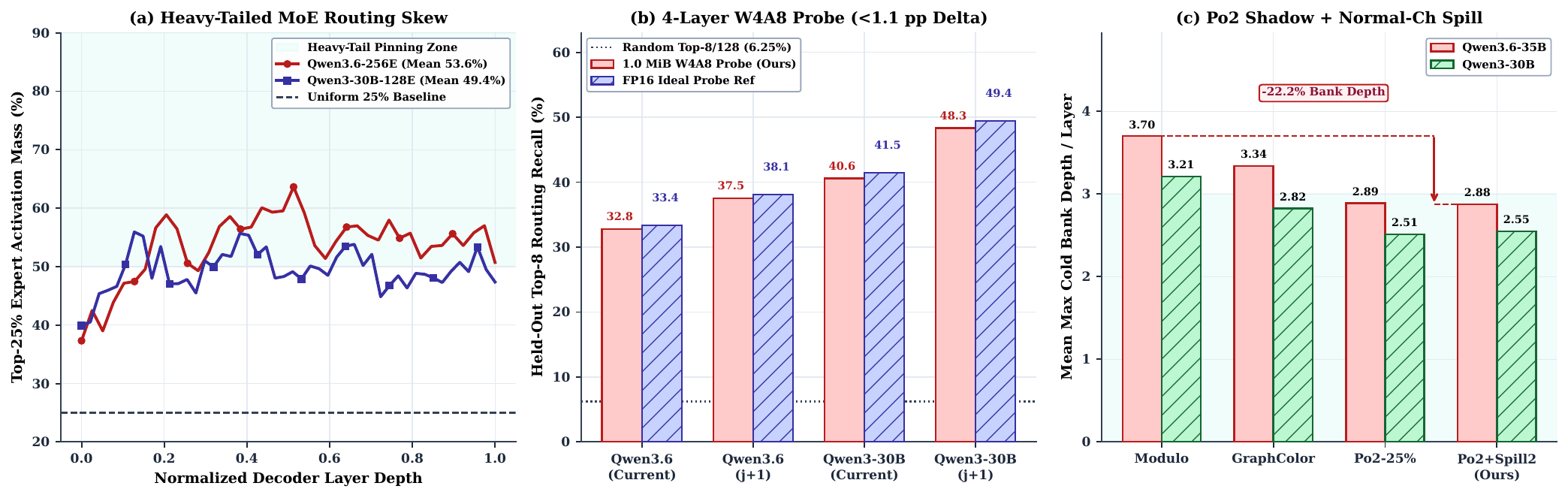}
\caption{(a) Leakage-free 50/50 held-out MoE expert skew on \texttt{Qwen3.6-35B-A3B} (256E) and \texttt{Qwen3-30B-A3B} (128E), (b) 4-layer \texttt{1.0\,MiB W4A8} probe Top-8 recall vs.\ FP16 and uniform random, and (c) cumulative bank-conflict reduction under DSATUR coloring, \texttt{Po2-25\%}, and \texttt{Normal-Ch Spill2}.}
\label{fig:moe_conflicts}
\end{figure*}

\subsection{\texorpdfstring{Leakage-Free 50/50 Split and \texttt{1.0\,MiB W4A8} 4-Layer Probe}{Leakage-Free 50/50 Split and 1.0 MiB W4A8 4-Layer Probe}}
\label{subsec:moe_probe}

Under a non-overlapping \texttt{50\%/50\%} calibration/evaluation split (Fig.~\ref{fig:moe_conflicts}(a)), Top-25\% popular experts cover only \textbf{\texttt{53.61\%}} of held-out requests on \texttt{Qwen3.6} (\texttt{37.32\%} in the flattest layer) and \textbf{\texttt{49.41\%}} on \texttt{Qwen3-30B}, precluding small static hot-expert caches. To estimate per-bank load prior to target verification, a lightweight \textbf{\texttt{1.0\,MiB W4A8} 4-layer linear probe} predicts draft-token expert masks from intermediate features (Fig.~\ref{fig:moe_conflicts}(b)), achieving \texttt{32.80\%} (current) and \texttt{37.49\%} (step $j{+}1$) Top-8 recall on \texttt{Qwen3.6} (\textbf{\texttt{0.55{\normalfont--}0.60\,pp}} below FP16 \texttt{33.35\%/38.09\%}) and \texttt{40.56\%/48.32\%} on \texttt{Qwen3-30B} (\textbf{\texttt{0.90{\normalfont--}1.11\,pp}} below FP16, vs.\ \texttt{6.25\%} random). Notably, once offline \texttt{DSATUR} coloring and \texttt{Po2-25\% + Spill2} smooth spatial bank variance and PAVA-calibrated dual pricing adapts $W$ to sequence acceptance regimes, removing multi-step probe lookahead leaves end-to-end throughput statistically unchanged (Section~\ref{subsec:waterfall_ablation}, Table~\ref{tab:ablation_16} \texttt{L13}: \texttt{1.0001$\times$}, matching the \texttt{<0.62\%} gap of bank-blind on-die \texttt{Fine-PRISM} in Table~\ref{tab:yosys_ctrl_comp}); the \texttt{1.0\,MiB} (\texttt{3.93\,mm$^2$}) macro thus acts as an optional pre-dispatch lookahead sensor rather than a mandatory performance bottleneck.

\subsection{\texorpdfstring{DSATUR Coloring, Zero-LUT Slicing, and \texttt{Po2-25\% + Spill2}}{DSATUR Coloring, Zero-LUT Slicing, and Po2-25\% + Spill2}}
\label{subsec:moe_coloring_po2}

With 100\% of MoE experts resident in Tier-1 16-channel 3D-HB NMP, the two-level hardware arbiter combines three runtime-LUT-free mechanisms:
(1) \textbf{Offline \texttt{CoAct Graph Coloring}:} Built solely from the \texttt{50\%} calibration split, \texttt{DSATUR} coloring~\cite{ref50_brelaz1979dsatur} places frequently co-activated experts into distinct physical banks $b \in \{0,\dots,15\}$ at load time.
(2) \textbf{Zero-LUT \texttt{[16*b +: cap]} Bit-Slice Protocol:} Permuting expert IDs into 16-slot bank segments lets hardware index \texttt{req\_mask[16*b +: cap]} via static wire slicing ($\mathrm{cap} \in \{4, 8, 16\}$ via CSR mask), natively supporting $E \in \{8, 64, 128, 256\}$ with zero crossbar MUXes or RTL changes.
(3) \textbf{\texttt{Po2-25\%} Dual-Homing + 2-Way Normal-Ch Spill:} Applying \texttt{Power-of-Two Choices (Po2)}~\cite{ref49_mitzenmacher2001po2}, Top-25\% popular experts keep one shadow copy in their least-correlated secondary Tier-1 DRAM bank (zero Tier-0 area) and dispatch to $\arg\min(\mathrm{Load}[b_1], \mathrm{Load}[b_2])$, while up to $M \le 2$ straggler cold experts peel onto 4-channel \texttt{Normal-Ch} DDR (\texttt{64\,GB/s})~\cite{ref44_hwang2024pregated,ref45_kim2024monde,ref48_yun2024duplex}.

\subsection{Cross-Granularity Crossover and Dynamic Widening Feedback}
\label{subsec:moe_crossover}

\begin{table*}[!t]
\centering
\caption{Held-Out MoE Routing Locality, 4-Layer \texttt{W4A8} Probe Recall, and Stepwise Gains of \texttt{CoactGraph + Po2 + Normal-Ch Spill}}
\label{tab:moe_ablation}
\scriptsize
\setlength{\tabcolsep}{3.5pt}
\renewcommand{\arraystretch}{0.88}
\fittable{%
\begin{tabular}{llccccc}
\toprule
\textbf{Model \& Routing / Placement Policy} & \textbf{Eval Top-25\% Mass | Probe Recall (\texttt{W4A8} / \texttt{FP16})} & \textbf{Throughput (\texttt{tok/s})} & \textbf{Energy (\texttt{mJ/tok})} & \textbf{Mean Acc.\ / Mean $W$} & \textbf{Pre-Spill Max Bank Depth} & \textbf{Spilled / Po2 Re-routed} \\
\midrule
\textbf{\texttt{Qwen3.6} (\texttt{Modulo}, \texttt{Spill=0})} & Mass \texttt{53.61\%} | Probe \texttt{32.80\%}/\texttt{33.35\%} ($j{+}1$: \texttt{37.49\%}) & \texttt{1,126.94} & \texttt{12.274} & \texttt{4.2349} / \texttt{4.6058} & \texttt{3.7009} & \texttt{0.000} / \texttt{0.0} \\
\texttt{Qwen3.6} (\texttt{CoactGraph}, \texttt{Spill=0}) & Strict 50/50 calibration-evaluation split & \texttt{1,189.62} & \texttt{12.234} & \texttt{4.2828} / \texttt{4.6971} & \texttt{3.3388} & \texttt{0.000} / \texttt{0.0} \\
\texttt{Qwen3.6} (\texttt{Po2-25\%}, \texttt{Spill=0}) & Zero extra off-chip CIM weight writes & \texttt{1,300.37} & \texttt{12.156} & \texttt{4.3329} / \texttt{4.7660} & \texttt{2.8889} & \texttt{0.000} / \texttt{456.9} \\
\textbf{\texttt{Qwen3.6} (\texttt{Po2-25\%+Spill2}, Primary)} & \textbf{Total conflict cut \texttt{22.25\%} (\texttt{3.70 $\to$ 2.88})} & \textbf{\texttt{1,340.17}} & \textbf{\texttt{12.193}} & \texttt{4.4137} / \texttt{4.9163} & \textbf{\texttt{2.8776}} & \textbf{\texttt{0.385}} / \texttt{466.3} \\
\texttt{Qwen3.6} (\texttt{Po2-50\%+Spill2}, Capacity Control) & Tier-1 DRAM \texttt{50\%} shadow redundancy bound & \texttt{1,378.72} & \texttt{12.158} & \texttt{4.4252} / \texttt{4.9379} & \texttt{2.8049} & \texttt{0.325} / \texttt{738.1} \\
\midrule
\textbf{\texttt{Qwen3-30B} (\texttt{Modulo}, \texttt{Spill=0})} & Mass \texttt{49.41\%} | Probe \texttt{40.56\%}/\texttt{41.46\%} ($j{+}1$: \texttt{48.32\%}) & \texttt{804.57} & \texttt{14.081} & \texttt{3.9966} / \texttt{4.3490} & \texttt{3.2121} & \texttt{0.000} / \texttt{0.0} \\
\texttt{Qwen3-30B} (\texttt{CoactGraph}, \texttt{Spill=0}) & Zero-LUT bit-slice protocol ($E=128$) & \texttt{881.16} & \texttt{13.913} & \texttt{4.0927} / \texttt{4.4706} & \texttt{2.8244} & \texttt{0.000} / \texttt{0.0} \\
\texttt{Qwen3-30B} (\texttt{Po2-25\%}, \texttt{Spill=0}) & Pre-spill bank-conflict baseline & \texttt{970.66} & \texttt{13.866} & \texttt{4.1162} / \texttt{4.5162} & \texttt{2.5141} & \texttt{0.000} / \texttt{450.7} \\
\textbf{\texttt{Qwen3-30B} (\texttt{Po2-25\%+Spill2}, Primary)} & \textbf{Spill lowers $C(W)$, inducing dynamic widening} & \textbf{\texttt{1,025.81}} & \textbf{\texttt{13.786}} & \textbf{\texttt{4.3264} / \texttt{4.8103}} & \texttt{2.5498} (widened $W$) & \textbf{\texttt{0.362}} / \texttt{467.8} \\
\texttt{Qwen3-30B} (\texttt{Po2-50\%+Spill2}, Capacity Control) & Tier-1 DRAM \texttt{50\%} shadow redundancy bound & \texttt{1,063.83} & \texttt{13.709} & \texttt{4.3298} / \texttt{4.8020} & \texttt{2.5207} & \texttt{0.303} / \texttt{767.8} \\
\bottomrule
\end{tabular}%
}
\end{table*}

Analytical 3D-HB NMP vs.\ on-die reload modeling across $W \in [1, 16]$ shows that fine-grained experts (\texttt{1.50{\normalfont--}2.25\,MiB} in \texttt{Qwen3.6}, \texttt{Qwen3-30B}, and \texttt{Fine-64E}) favor point-to-point NMP execution across $W \le 4$ before unmitigated $W \ge 8$ bank queuing dominates, whereas coarse \texttt{Mixtral-8x7B} (\texttt{84.0\,MiB}) favors in-place NMP across $W \le 8$. In Table~\ref{tab:moe_ablation}, \textbf{\texttt{Qwen3.6}} peak bank depth drops by \textbf{\texttt{22.25\%}} (\texttt{3.7009 $\to$ 3.3388 $\to$ 2.8889 $\to$ 2.8776}), boosting throughput \textbf{\texttt{+18.92\%}} from \texttt{1,126.94} to \textbf{\texttt{1,340.17\,tok/s}}. On \textbf{\texttt{Qwen3-30B}}, adding \texttt{Spill=2} atop \texttt{Po2-25\%} lifts throughput by \texttt{+55.15\,tok/s} (\texttt{970.66 $\to$ 1,025.81\,tok/s}) while \emph{pre-spill} raw bank depth moves from \textbf{\texttt{2.5141} to \texttt{2.5498}}. This reflects closed-loop controller feedback: 2-way \texttt{Normal-Ch} spill lowers verification cost $C(W)$ at wider windows, prompting the \texttt{RA-PRISM} controller to widen mean selected $\bar{W}$ from \textbf{\texttt{4.5162} to \texttt{4.8103}} (accepted tokens \textbf{\texttt{4.1162 $\to$ 4.3264}}). Wider windows wake slightly more pre-spill experts (\texttt{2.5498}), yet peeling \texttt{0.3624} tail experts/layer lowers post-spill NMP stall depth. While \texttt{Po2-50\%+Spill2} reaches \texttt{1,378.72}/\texttt{1,063.83\,tok/s}, we adopt \texttt{Po2-25\%} to bound DRAM redundancy.

\section{Hardware Router-Aware Width Controller and Dual-Core RTL Microarchitecture}
\label{sec:raprism}

\begin{figure*}[!t]
\centering
\includegraphics[width=0.86\textwidth]{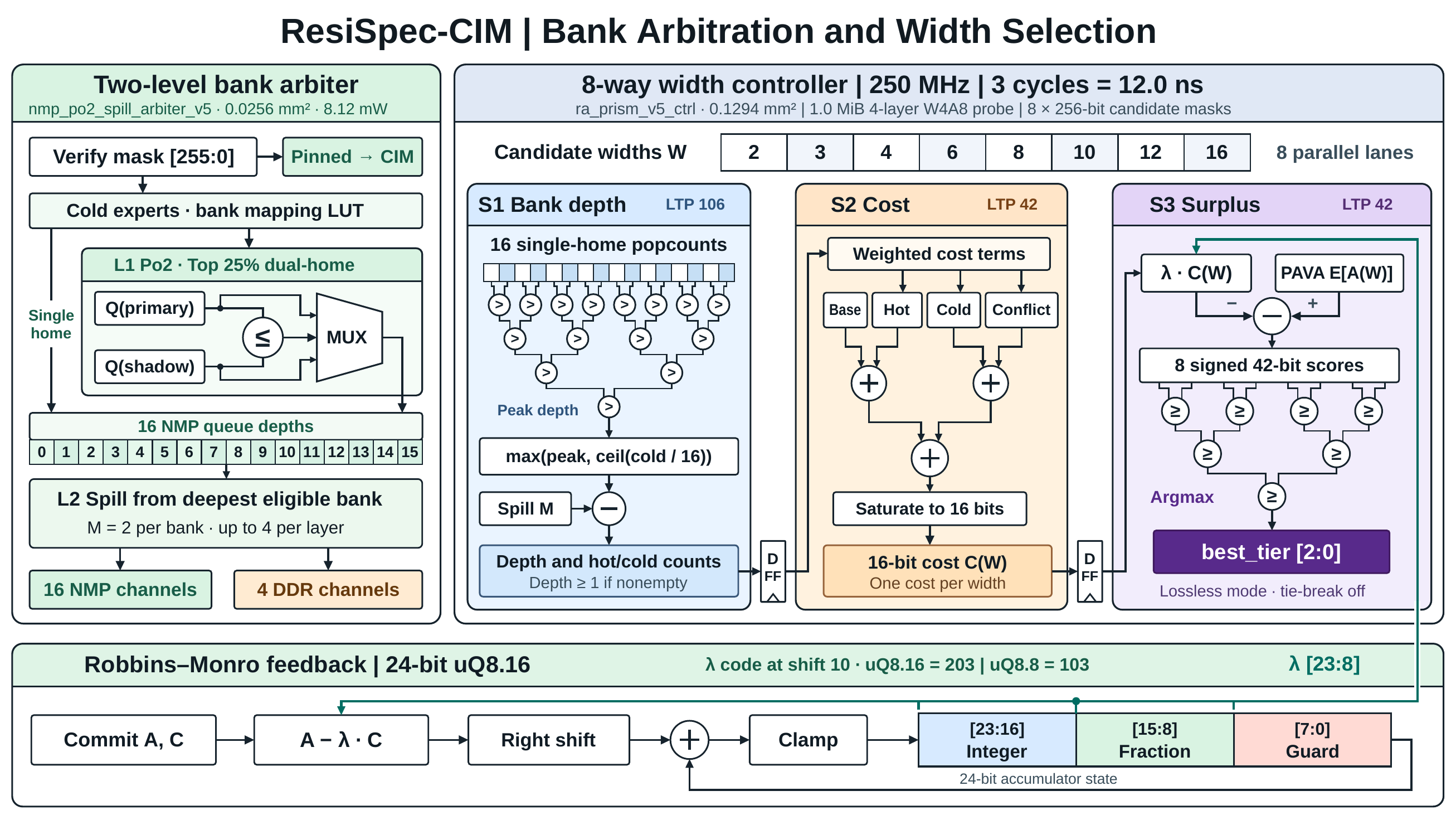}
\caption{RTL pipeline and feedback circuit schematic of the two-level anti-conflict arbiter (\texttt{0.0256\,mm$^2$}, \texttt{8.12\,mW}) and 8-way parallel 3-stage multiplier-free \texttt{RA-PRISM} width controller (\texttt{250\,MHz}, \texttt{3\,cyc = 12.0\,ns}, \texttt{LTP = 106}, \texttt{0.1294\,mm$^2$}) with the Robbins-Monro \texttt{24-bit uQ8.16} dual-price feedback loop.}
\label{fig:hw_raprism_circuit}
\end{figure*}

\begin{figure*}[!t]
\centering
\includegraphics[width=0.78\textwidth]{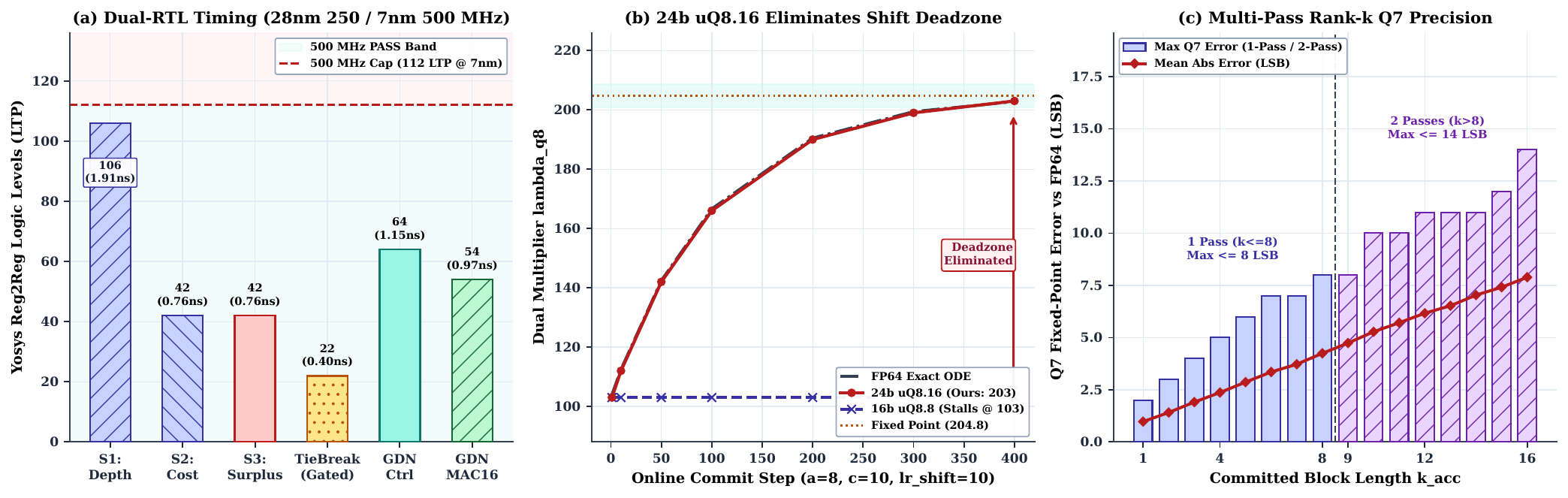}
\caption{(a) \texttt{Yosys 0.71} logic-level depth (\texttt{LTP}) across dual RTL cores, (b) online dual-price convergence showing \texttt{24-bit uQ8.16} eliminating the \texttt{16-bit uQ8.8} truncation deadzone at \texttt{lr\_shift=10} (\texttt{203} vs.\ stalled \texttt{103}), and (c) single-slice Rank-$k$ GDN closed-loop \texttt{Q7} fixed-point error bounds across $k_{\mathrm{acc}} \in [1, 16]$.}
\label{fig:rtl_uq816}
\end{figure*}

\subsection{\texorpdfstring{3-Stage Multiplier-Free Pipeline and \texttt{24-bit uQ8.16} Loop}{3-Stage Multiplier-Free Pipeline and 24-bit uQ8.16 Loop}}
\label{subsec:raprism_pipeline}

To select the Dinkelbach optimal width $W_{\mathrm{opt}} \in \mathcal{W} = \{2, 3, 4, 6, 8, 10, 12, 16\}$~\cite{ref52_dinkelbach1967fractional} in \textbf{\texttt{12.0\,ns}} (\texttt{3} cycles @ \texttt{250\,MHz}), the \texttt{RA-PRISM} controller uses an 8-way parallel 3-stage pipeline (Fig.~\ref{fig:hw_raprism_circuit}, right). \textbf{Stage S1 (\texttt{LTP = 106})} computes 16-bank \texttt{popcount16} slices, a 4-level max-depth tree, and spill subtraction to output $(N_{\mathrm{hot}}, N_{\mathrm{cold}}, D_{\mathrm{eff}})$. \textbf{Stage S2 (\texttt{LTP = 42})} adds base LUT $C_{\mathrm{base}}(W)$ and shift-add terms ($c_{\mathrm{hot}} N_{\mathrm{hot}} + c_{\mathrm{cold}} N_{\mathrm{cold}} + c_{\mathrm{conf}} D_{\mathrm{eff}}$) into a 16-bit cost $C(W)$ with zero DSP multipliers. \textbf{Stage S3 (\texttt{LTP = 42})} subtracts shift-add penalty $\lambda_t C(W)$ (\texttt{Q16.16}) from Pool Adjacent Violators Algorithm (PAVA)-calibrated isotonic returns $\mathbb{E}[A(W)]$ (\texttt{uQ8.8})~\cite{ref51_barlow1972isotonic} to form 42-bit surpluses $S(W)$, driving a 3-level binary \texttt{argmax} tree (with optional tie-break gating disabled in the lossless default, $\epsilon=0$). Three distinct \texttt{Qwen3.6} means must be distinguished: fixed full-window acceptance $\mathbb{E}[A \mid W=16] = \mathbf{8.0838}$, dynamic-width acceptance $\mathbb{E}[A \mid W=W_{\mathrm{dyn}}] = \mathbf{4.4137}$ at effective verified width $\bar{W} = \mathbf{4.9163}$ after end-of-sequence truncation (corresponding to a pre-truncation selected tier mean $\bar{W}_{\mathrm{sel}} = \mathbf{5.00}$ in Fig.~\ref{fig:waterfall}(b)), and baseline \texttt{Seq-SRAM-24MB} mean RMW pass count \textbf{\texttt{4.4168}}.

In the Robbins-Monro dual update $\lambda_{t+1} = \lambda_t + 2^{-\mathrm{lr\_shift}}(A_t - \lambda_t C_t)$~\cite{ref53_robbins1951stochastic}, a \texttt{16-bit uQ8.8} register at $\mathrm{lr\_shift} \ge 10$ truncates sub-LSB increments in $[-0.5, 0.5)$ to zero, stalling at $\lambda_{q8} = \texttt{103}$ vs.\ ideal \texttt{204.8} (Fig.~\ref{fig:rtl_uq816}(b)). Extending an 8-bit sub-LSB guard forms our \textbf{\texttt{24-bit uQ8.16} accumulator}, converging to \textbf{\texttt{203}} (within \texttt{0.016\%} of FP64 host Dinkelbach \texttt{1,340.39\,tok/s}, Table~\ref{tab:ablation_16} \texttt{L8}).

\subsection{\texorpdfstring{\texttt{Yosys 0.71} Synthesis and On-Die HW vs.\ SW vs.\ Host Sync}{Yosys 0.71 Synthesis and On-Die HW vs. SW vs. Host Sync}}
\label{subsec:yosys_ctrl_comparison}

\begin{table*}[!t]
\centering
\caption{Dual-Core \texttt{Yosys 0.71} Synthesis Metrics and Lateral Comparison of On-Die Hardware Control vs.\ On-Die Embedded RISC-V Software vs.\ Host-PCIe Synchronization}
\label{tab:yosys_ctrl_comp}
\scriptsize
\setlength{\tabcolsep}{3.6pt}
\renewcommand{\arraystretch}{0.88}
\fittable{%
\begin{tabular}{lccccc}
\toprule
\textbf{Synthesized Core / Controller Realization} & \textbf{Logic Levels / Flip-Flops / \texttt{28\,nm} Delay} & \textbf{Gate Equiv.\ (\texttt{GE}) / Area (\texttt{mm$^2$})} & \textbf{\texttt{Qwen3.6} (\texttt{tok/s}) / Loss} & \textbf{\texttt{Qwen3-30B} (\texttt{tok/s}) / Loss} & \textbf{Engineering Role \& Quantitative Finding} \\
\midrule
\textbf{\texttt{ra\_prism\_v5\_ctrl} (Yosys 0.71)} & \texttt{106} LTP / \texttt{2,351} DFF / \texttt{1.908\,ns} & \texttt{190.4k\,GE} / \texttt{0.1294\,mm$^2$} (OpenSTA) & \textbf{\texttt{1,340.17}} (\texttt{0.00\%}) & \textbf{\texttt{1,025.81}} (\texttt{0.00\%}) & 3 cyc = \texttt{12.0\,ns @ 250\,MHz} deterministic HW core \\
\textbf{\texttt{gdn\_rankk\_commit\_v5} (1-Slice)} & \texttt{64} LTP (\texttt{MAC16: 54}) / \texttt{247} DFF & \texttt{126.8k\,GE} / \texttt{0.0743\,mm$^2$} per slice & Coupled state engine & \texttt{0.000} (Pure Attn) & 64-slice estimate (7.70M\,GE, 4.5536\,mm$^2$, 0.875\,W) \\
\midrule
On-Die Embedded Microcode \texttt{RA-PRISM} (\texttt{0.5\,$\mu$s}) & \texttt{0.50\,$\mu$s} on-die SW latency & Needs scalar core (\texttt{$\sim$0.5{\normalfont--}1\,mm$^2$}) & \texttt{1,339.97} (\texttt{-0.015\%}) & \texttt{1,025.69} (\texttt{-0.012\%}) & Sub-0.02\% gap under identical algorithm \\
On-Die Embedded Microcode \texttt{RA-PRISM} (\texttt{2.0 / 15.0\,$\mu$s}) & \texttt{2.00} / \texttt{15.00\,$\mu$s} on-die latency & Same on-die placement & \texttt{1,339.36} / \texttt{1,334.10} (\texttt{-0.06\%/-0.45\%}) & \texttt{1,025.32} / \texttt{1,022.17} (\texttt{-0.05\%/-0.35\%}) & Confirms primary gain is \textbf{on-die placement} \\
On-Die RISC-V \texttt{Fine-PRISM} (\texttt{0.5 / 15.0\,$\mu$s}) & \texttt{0.50} / \texttt{15.00\,$\mu$s} (no bank depth) & Lacks live Po2 queue feedback & \texttt{1,331.83} / \texttt{1,325.84} (\texttt{-0.62\%/-1.07\%}) & \texttt{1,024.35} / \texttt{1,020.80} (\texttt{-0.14\%/-0.49\%}) & Bank-blind cost model adds \texttt{$\sim$0.6\%{\normalfont--}1.1\%} loss \\
Host-PCIe Synchronization (\texttt{8\% / 15\%}) & Round-trip sync tax \texttt{8\% / 15\%} & Off-chip Host DMA handshake & \texttt{1,233.37} / \texttt{1,158.29} (\textbf{\texttt{-7.97\%/-13.57\%}}) & \texttt{948.59} / \texttt{890.85} (\textbf{\texttt{-7.53\%/-13.16\%}}) & PCIe host round-trip severely degrades throughput \\
Heavy Host-PCIe Synchronization (\texttt{25\% / 40\%}) & Round-trip sync tax \texttt{25\% / 40\%} & Multi-device SW barrier tax & \texttt{1,065.63} / \texttt{951.46} (\textbf{\texttt{-20.49\%/-29.01\%}}) & \texttt{819.58} / \texttt{731.77} (\textbf{\texttt{-20.10\%/-28.66\%}}) & Primary motivation for on-die control integration \\
\bottomrule
\end{tabular}%
}
\end{table*}

\begin{table*}[!t]
\centering
\caption{\texttt{uQ8.8} vs.\ \texttt{uQ8.16} Truncation Deadzone Trajectories (\texttt{lr\_shift=10}) and Single-Slice \texttt{gdn\_rankk\_commit\_v5} Closed-Loop \texttt{Q7} Fixed-Point Error Bounds ($N=100$ Random Trials)}
\label{tab:uq816_q7_bounds}
\scriptsize
\setlength{\tabcolsep}{4.2pt}
\renewcommand{\arraystretch}{0.88}
\fittable{%
\begin{tabular}{lccc|cccc}
\toprule
\textbf{Online Dual Iteration (\texttt{lr\_shift=10})} & \textbf{\texttt{uQ8.8} $\lambda_{q8}$} & \textbf{\texttt{uQ8.16} $\lambda_{q8}$} & \textbf{FP64 Exact $\lambda_{q8}$} & \textbf{Accepted Prefix $k_{\mathrm{acc}}$} & \textbf{Physical Passes} & \textbf{Single-Slice \texttt{Q7} Max Error (LSB)} & \textbf{Mean \texttt{Q7} Error (LSB)} \\
\midrule
\texttt{Step 1} (Initial seed) & \texttt{103} & \texttt{103} & \texttt{103.99} & $k = 1$ / $k = 4$ & \texttt{1} / \texttt{1} Pass & \texttt{2} / \texttt{5} LSB & \texttt{0.9756} / \texttt{2.3694} \\
\texttt{Step 10} / \texttt{Step 50} & \texttt{103} / \texttt{103} (\textbf{stalled}) & \texttt{112} / \texttt{142} & \texttt{112.52} / \texttt{142.48} & $k = 8$ (Full 1-pass window) & \texttt{1} Pass & \textbf{\texttt{8} LSB} & \texttt{4.2475} \\
\texttt{Step 100} / \texttt{Step 200} & \texttt{103} / \texttt{103} (\textbf{stalled}) & \texttt{166} / \texttt{190} & \texttt{166.65} / \texttt{190.50} & $k = 9$ / $k = 12$ & \texttt{2} / \texttt{2} Passes & \texttt{8} / \texttt{11} LSB & \texttt{4.7394} / \texttt{6.1675} \\
\texttt{Step 300} / \textbf{\texttt{Step 400}} & \texttt{103} / \textbf{\texttt{103}} (deadzone) & \texttt{199} / \textbf{\texttt{203}} (converged) & \texttt{199.44} / \textbf{\texttt{202.79}} (\texttt{204.8} asymp.) & $k = 16$ (Max 2-pass window) & \texttt{2} Passes & \textbf{\texttt{14} LSB} & \texttt{7.8925} \\
\bottomrule
\end{tabular}%
}
\end{table*}

In Yosys synthesis and OpenSTA-based 28\,nm estimates (Tables~\ref{tab:yosys_ctrl_comp}--\ref{tab:uq816_q7_bounds}), \texttt{ra\_prism\_v5\_ctrl} spans \textbf{\texttt{106} logic levels} (\texttt{1.908\,ns}, \texttt{2,351} DFFs, \texttt{190.4k\,GE}, \textbf{\texttt{0.1294\,mm$^2$}} = \texttt{0.065\%} of die), while 1-slice \texttt{gdn\_rankk\_commit\_v5} spans \texttt{64} levels (\texttt{247} DFFs, \texttt{126.8k\,GE}, \texttt{0.0743\,mm$^2$} per slice) with single-slice closed-loop \texttt{Q7} error bounded to \texttt{$\le 14$\,LSB} ($N=100$, complementing the 30-layer \texttt{Block-32 E8M0} audit in Table~\ref{tab:gdn_fidelity}). Crucially, Table~\ref{tab:yosys_ctrl_comp} shows that \textbf{eliminating Host-PCIe round-trip synchronization avoids \texttt{7.5\%{\normalfont--}29.0\%} throughput loss} (\texttt{1,158.29\,tok/s} at \texttt{15\%} sync tax). Once placed on die, an embedded RISC-V core executing \texttt{RA-PRISM} (\texttt{0.5{\normalfont--}15.0\,$\mu$s}) trails \texttt{12.0\,ns} dedicated RTL by \textbf{\texttt{<0.5\%}} (\texttt{0.015\%{\normalfont--}0.453\%} on \texttt{Qwen3.6}, \texttt{0.012\%{\normalfont--}0.354\%} on \texttt{Qwen3-30B}, or \texttt{0.62\%{\normalfont--}1.07\%} for bank-blind \texttt{Fine-PRISM}). Dedicated RTL is thus motivated by encapsulating bit-slice bank arbitration and GDN sequencing in \texttt{0.1294\,mm$^2$ / 12.3\,mW} without an instruction-cached scalar processor.

\subsection{Evaluation Methodology, Baseline Spectrum, and Verification Scope}
\label{subsec:methodology}

Our cycle-accurate simulator replays native BF16 greedy forward traces across \texttt{GSM8K}, \texttt{HumanEval}, \texttt{MATH500}, and \texttt{Spec-Bench}~\cite{ref54_xia2024specbench,ref55_chen2021humaneval,ref56_cobbe2021gsm8k,ref57_lightman2023math500}: \texttt{17,037} accepted tokens (\texttt{3,860} rounds) on \texttt{Qwen3.6-35B-A3B + DFlash-6L} and \textbf{\texttt{16,514}} tokens (\texttt{3,817} rounds) on \texttt{Qwen3-30B-A3B + DFlash2-5L}. Every trace is split \texttt{50\%/50\%} into calibration (used for DSATUR, \texttt{Po2}, and PAVA) and unseen evaluation (used for all reported metrics and 51-seed paired bootstrap \texttt{95\%} CIs). All baselines share identical physical contracts: \texttt{B1: AR (Static-W1)}, \texttt{B1+: AR-Fair-SameHW} (granted the full \texttt{18\,MiB} hot pool + \texttt{24\,MiB} state/KV SRAM), \texttt{28nm-12.5MiB-Stress}, \texttt{B3: AccelCIM-LRU}~\cite{ref07_xue2026accelcim}, upgraded \texttt{B4a/B4a++: Static-W8-Strong}, exhaustive oracle \texttt{B4*: Static-W*} ($W^*=3$ on \texttt{Qwen3.6}, $W^*=4$ on \texttt{Qwen3-30B}), \texttt{B4b: Static-W16-Strong}, \texttt{B5: AdaEDL-Strong}~\cite{ref31_agrawal2024adaedl}, \texttt{B6: EVICT-Thresh}~\cite{ref32_pan2026evict}, \texttt{B7: Fine-PRISM-8T}~\cite{ref30_wang2026prism}, \texttt{DSpark}~\cite{ref33_cheng2026dspark}, and \texttt{28nm-32MiB-DB256}.

Four explicit physical verification boundaries govern our results: (1) Sections~\ref{sec:arch}--\ref{subsec:sensitivity} and \ref{subsec:signoff} evaluate strictly 100\% routing- and token-lossless execution ($\epsilon = 0$), whereas Section~\ref{subsec:quarantined} evaluates the optional approximate \texttt{BankTieBreak} relaxation separately under live BF16 forward hooks; and (2) Section~\ref{subsec:signoff} separates digital RTL verification of the synthesizable \texttt{204-pin} single-clock top-level SoC (\texttt{resispec\_soc\_top\_v5.v}, integrating \texttt{w4a8\_probe\_top8\_v5}, \texttt{nmp\_po2\_spill\_arbiter\_v5}, \texttt{ra\_prism\_v5\_ctrl}, and \texttt{gdn\_rankk\_commit\_v5} across Verilator/Icarus co-simulation, CPU BF16 HIL, multi-PDK OpenROAD STA, \texttt{NanGate45} GDSII, and \texttt{ECP5-85K} FPGA signoff) from parameter-calibrated 28\,nm/7\,nm CIM macro and 3D-HB DRAM-NMP system projections (no fabricated ASIC silicon is claimed).

\section{End-to-End Evaluation, Iso-Area Trade-Offs, and Physical Signoff}
\label{sec:eval}

\begin{figure*}[!t]
\centering
\begin{minipage}[t]{0.46\textwidth}
\centering
\includegraphics[width=\textwidth]{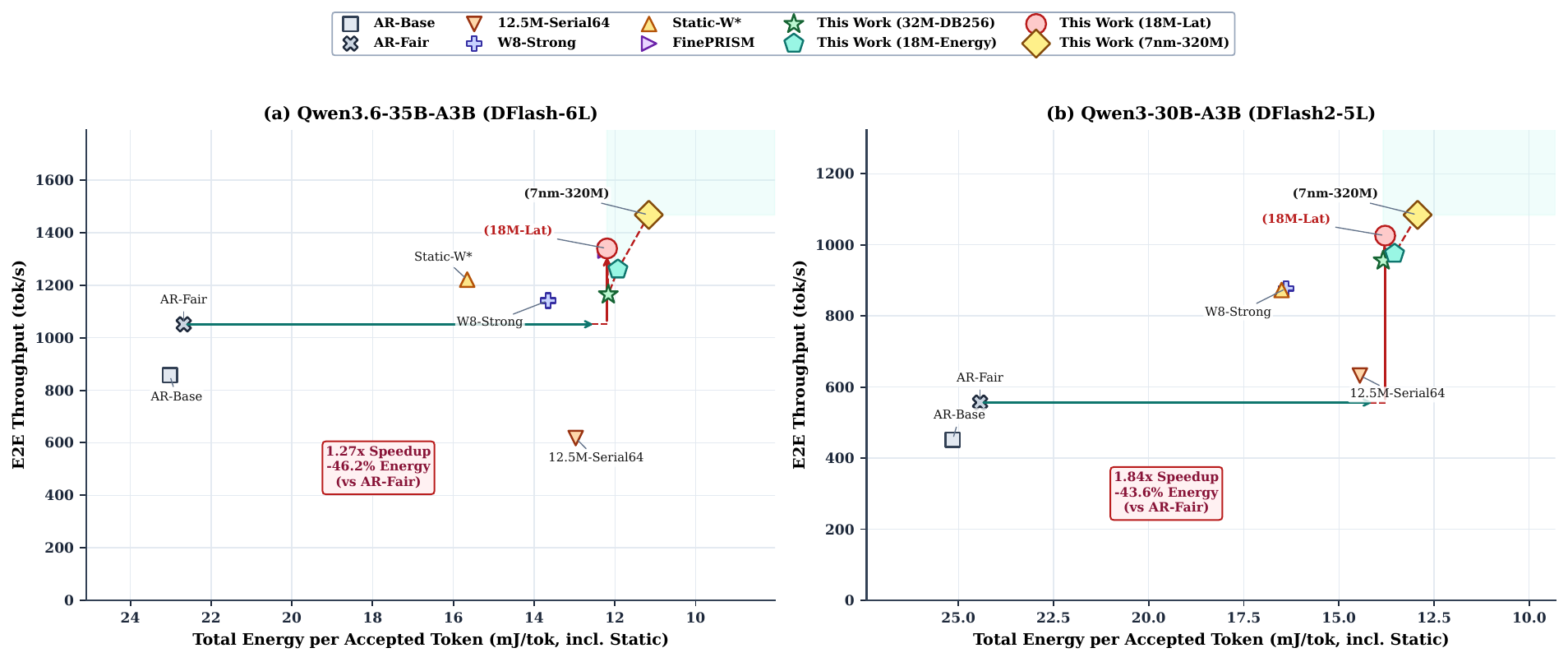}
\caption{End-to-end throughput (tok/s) vs.\ total energy per accepted token (mJ/tok, including static energy) on \texttt{Qwen3.6-35B} and \texttt{Qwen3-30B} under lossless execution.}
\label{fig:main_pareto}
\end{minipage}\hfill
\begin{minipage}[t]{0.52\textwidth}
\centering
\includegraphics[width=\textwidth]{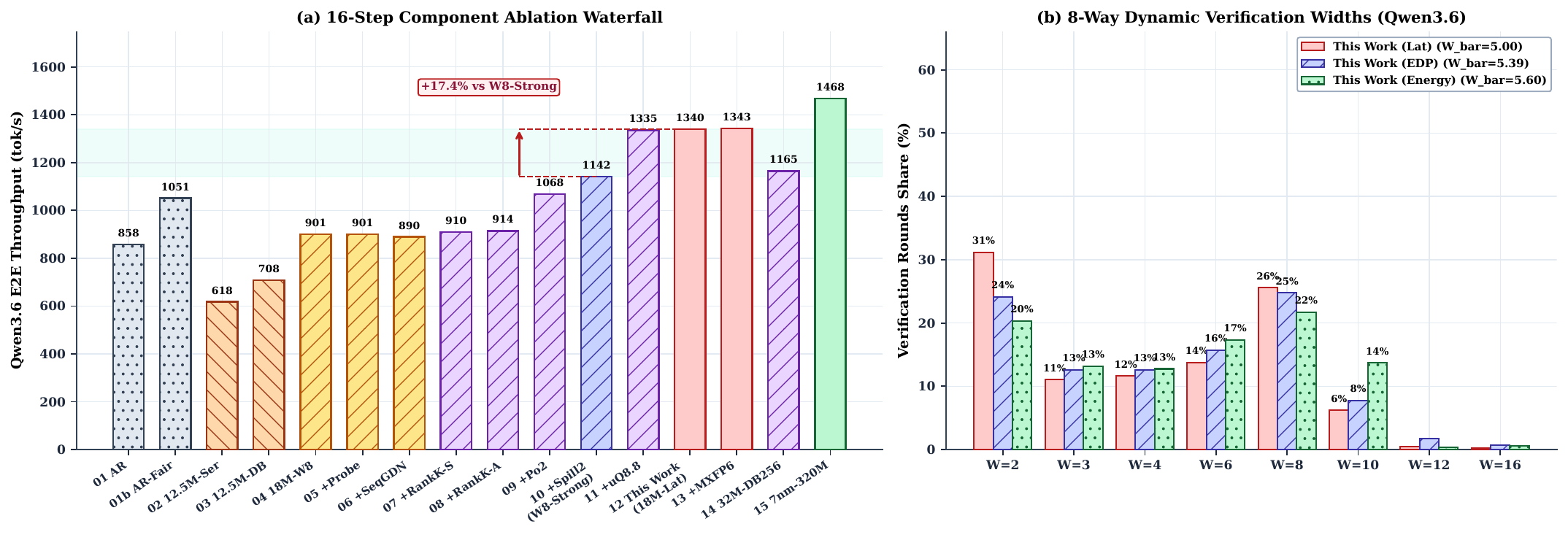}
\caption{16-step evolution waterfall on \texttt{Qwen3.6-35B} and dynamic selected width distributions ($\bar{W}_{\mathrm{sel}} = 5.00$ in \texttt{Latency} mode; $\bar{W} = 4.9163$ post-EOS).}
\label{fig:waterfall}
\end{minipage}
\end{figure*}

\begin{table*}[!t]
\centering
\caption{Main End-to-End Evaluation: Throughput, Energy per Token, Energy Efficiency, Average Power, and Die Area Under Calibrated 28\,nm/7\,nm System Modeling (100\% Routing- and Token-Lossless)}
\label{tab:main_e2e}
\scriptsize
\setlength{\tabcolsep}{3.5pt}
\renewcommand{\arraystretch}{0.88}
\fittable{%
\begin{tabular}{lccccccc}
\toprule
\textbf{Evaluated System / Baseline} & \textbf{\texttt{Qwen3.6} (\texttt{tok/s})} & \textbf{\texttt{Q36} (\texttt{mJ/tok} / \texttt{tok/J})} & \textbf{\texttt{Q36} Power / Area (\texttt{W} / \texttt{mm$^2$})} & \textbf{\texttt{Q36} vs.\ \texttt{AR-Fair}} & \textbf{\texttt{Qwen3-30B} (\texttt{tok/s})} & \textbf{\texttt{Q30} (\texttt{mJ/tok} / \texttt{tok/J})} & \textbf{\texttt{Q30} Area (\texttt{mm$^2$})} \\
\midrule
\texttt{B1: AR (Static-W1)} & \texttt{857.63} & \texttt{23.022} / \texttt{43.44} & \texttt{19.74} / \texttt{23.41} & \texttt{0.816$\times$} & \texttt{451.68} & \texttt{25.149} / \texttt{39.76} & \texttt{23.41} \\
\texttt{B1+: AR-Fair-SameHW} & \texttt{1,051.34} & \texttt{22.677} / \texttt{44.10} & \texttt{23.84} / \texttt{179.11} & \texttt{1.000$\times$} & \texttt{556.31} & \texttt{24.431} / \texttt{40.93} & \texttt{179.11} \\
\texttt{28nm-12.5MiB-Stress} & \texttt{617.86} & \texttt{12.970} / \texttt{77.10} & \texttt{8.01} / \texttt{172.89} & \texttt{0.588$\times$} & \texttt{632.29} & \texttt{14.450} / \texttt{69.21} & \texttt{158.74} \\
\texttt{B3: AccelCIM-LRU}~\cite{ref07_xue2026accelcim} & \texttt{28.47} & \texttt{52.830} / \texttt{18.93} & \texttt{1.50} / \texttt{109.39} & \texttt{0.027$\times$} & \texttt{23.12} & \texttt{66.983} / \texttt{14.93} & \texttt{109.39} \\
\texttt{B4a: Static-W8-Mod-Seq} & \texttt{889.62} & \texttt{13.586} / \texttt{73.60} & \texttt{12.09} / \texttt{183.63} & \texttt{0.846$\times$} & \texttt{653.79} & \texttt{16.203} / \texttt{61.72} & \texttt{183.63} \\
\texttt{B4b: Static-W16-Strong} & \texttt{757.53} & \texttt{16.526} / \texttt{60.51} & \texttt{12.52} / \texttt{197.78} & \texttt{0.721$\times$} & \texttt{630.87} & \texttt{19.592} / \texttt{51.04} & \texttt{183.63} \\
\texttt{B5: AdaEDL-Strong}~\cite{ref31_agrawal2024adaedl} & \texttt{794.78} & \texttt{16.180} / \texttt{61.80} & \texttt{12.86} / \texttt{197.78} & \texttt{0.756$\times$} & \texttt{697.08} & \texttt{18.281} / \texttt{54.70} & \texttt{183.63} \\
\texttt{B6: EVICT-Thresh}~\cite{ref32_pan2026evict} & \texttt{960.00} & \texttt{13.819} / \texttt{72.36} & \texttt{13.27} / \texttt{197.78} & \texttt{0.913$\times$} & \texttt{812.62} & \texttt{16.063} / \texttt{62.25} & \texttt{183.63} \\
\texttt{B4a++: Static-W8-Strong} & \texttt{1,141.61} & \texttt{13.651} / \texttt{73.26} & \texttt{15.58} / \texttt{197.78} & \texttt{1.086$\times$} & \texttt{877.25} & \texttt{16.386} / \texttt{61.03} & \texttt{183.63} \\
\texttt{B4*: Static-W*} ($W=3/4$) & \texttt{1,221.46} & \texttt{15.657} / \texttt{63.87} & \texttt{19.12} / \texttt{197.78} & \texttt{1.162$\times$} & \texttt{872.91} & \texttt{16.506} / \texttt{60.58} & \texttt{183.63} \\
\texttt{B7: Fine-PRISM-8T}~\cite{ref30_wang2026prism} & \texttt{1,332.03} & \texttt{12.233} / \texttt{81.75} & \texttt{16.29} / \texttt{197.78} & \texttt{1.267$\times$} & \texttt{1,024.47} & \texttt{13.723} / \texttt{72.87} & \texttt{183.63} \\
\texttt{28nm-32MiB-DB256} & \texttt{1,164.91} & \texttt{12.162} / \texttt{82.22} & \texttt{14.17} / \texttt{261.13} & \texttt{1.108$\times$} & \texttt{955.64} & \texttt{13.837} / \texttt{72.27} & \texttt{246.98} \\
\textbf{\texttt{ResiSpec-Lat (FP8-Async)}} & \textbf{\texttt{1,340.17}} & \textbf{\texttt{12.193} / \texttt{82.01}} & \textbf{\texttt{16.34} / \texttt{197.78}} & \textbf{\texttt{1.275$\times$}} & \textbf{\texttt{1,025.81}} & \textbf{\texttt{13.786} / \texttt{72.54}} & \textbf{\texttt{183.63}} \\
\texttt{ResiSpec-EDP (FP8-Async)} & \texttt{1,321.07} & \texttt{12.039} / \texttt{83.06} & \texttt{15.90} / \texttt{197.78} & \texttt{1.257$\times$} & \texttt{1,020.11} & \texttt{13.780} / \texttt{72.57} & \texttt{183.63} \\
\texttt{ResiSpec-Eng (FP8-Async)} & \texttt{1,260.27} & \textbf{\texttt{11.925} / \texttt{83.86}} & \texttt{15.03} / \texttt{197.78} & \texttt{1.199$\times$} & \texttt{975.01} & \textbf{\texttt{13.539} / \texttt{73.86}} & \texttt{183.63} \\
\texttt{ResiSpec-MXFP6 (1024L)} & \texttt{1,343.22} & \texttt{12.193} / \texttt{82.02} & \texttt{16.38} / \texttt{197.99} & \texttt{1.278$\times$} & \texttt{N/A} (No GDN) & \texttt{N/A} & \texttt{N/A} \\
\texttt{7nm-320MiB-Scale} & \textbf{\texttt{1,468.03}} & \textbf{\texttt{11.159} / \texttt{89.61}} & \texttt{16.38} / \texttt{546.29} & \textbf{\texttt{1.396$\times$}} & \textbf{\texttt{1,084.20}} & \textbf{\texttt{12.933} / \texttt{77.32}} & \texttt{543.53} \\
\bottomrule
\end{tabular}%
}
\end{table*}

\subsection{100\%-Lossless Main Results Across Both MoE Backbones}
\label{subsec:main_results}

Fig.~\ref{fig:main_pareto} and Table~\ref{tab:main_e2e} compare lossless end-to-end performance across both MoE backbones. On \textbf{\texttt{Qwen3.6-35B-A3B + DFlash-6L}}, \texttt{ResiSpec-Lat (FP8-Async)} achieves \textbf{\texttt{1,340.17\,tok/s}} at \textbf{\texttt{12.193\,mJ/tok}} (\textbf{\texttt{82.01\,tok/J}}, \texttt{1.148\,TOPS/W}, \textbf{\texttt{16.34\,W}}) on \textbf{\texttt{197.78\,mm$^2$}}, outperforming \texttt{AR-Base} by \textbf{\texttt{1.5627$\times$}} (\texttt{95\% CI [1.4963, 1.6281]}, \texttt{-47.04\%} energy), fair same-hardware \texttt{AR-Fair-SameHW} by \textbf{\texttt{1.2747$\times$}} (\texttt{[1.2254, 1.3248]}, \texttt{-46.23\%} energy, \texttt{-7.50\,W} power), \texttt{Static-W8-Strong} by \textbf{\texttt{1.1739$\times$}} (\texttt{[1.1247, 1.2279]}), and exhaustive static oracle \texttt{Static-W*3} by \textbf{\texttt{1.0972$\times$}} (\texttt{[1.0788, 1.1177]}). Across workloads, predictable code generation (\texttt{HumanEval}) widens $W$ to \texttt{8..16} (\texttt{1,706.51\,tok/s}, vs.\ \texttt{1,382.42} on \texttt{GSM8K} and \texttt{1,344.51\,tok/s} on \texttt{MATH500}), whereas high-entropy dialogue (\texttt{Spec-Bench}) contracts $W$ to \texttt{2..3} to sustain \texttt{1,058.79\,tok/s} while avoiding the 16-bank congestion collapse of \texttt{Static-W16} (\texttt{757.53\,tok/s}). \texttt{ResiSpec-EDP} (\texttt{83.06\,tok/J}), \texttt{ResiSpec-Eng} (\texttt{83.86\,tok/J}), and \texttt{MXFP6} (\texttt{1,343.22{\normalfont--}1,343.27\,tok/s}) trace out the upper Pareto frontier. On pure-attention \textbf{\texttt{Qwen3-30B-A3B + DFlash2-5L}} (\texttt{183.63\,mm$^2$}), ResiSpec-CIM reaches \textbf{\texttt{1,025.81\,tok/s}} (\texttt{HumanEval}: \texttt{1,298.86}, \texttt{MATH500}: \texttt{1,084.12}, \texttt{GSM8K}: \texttt{1,026.24}, \texttt{Spec-Bench}: \texttt{784.70\,tok/s}) at \textbf{\texttt{13.786\,mJ/tok}} (\textbf{\texttt{72.54\,tok/J}}, \texttt{14.14\,W}), surpassing \texttt{AR-Base}, \texttt{AR-Fair}, \texttt{Static-W8}, and \texttt{Static-W*4} by \textbf{\texttt{2.2711$\times$}}, \textbf{\texttt{1.8440$\times$}}, \textbf{\texttt{1.1693$\times$}}, and \textbf{\texttt{1.1752$\times$}}.

\subsection{16-Step Waterfall, 16-Item Ablation, and 51-Seed Bootstrap}
\label{subsec:waterfall_ablation}

\begin{table*}[!t]
\centering
\caption{16-Step Cumulative Architectural Evolution Waterfall on \texttt{Qwen3.6-35B-A3B} and \texttt{Iso-Pool} Same-Substrate Comparisons}
\label{tab:waterfall}
\scriptsize
\setlength{\tabcolsep}{3.8pt}
\renewcommand{\arraystretch}{0.88}
\fittable{%
\begin{tabular}{llcccc}
\toprule
\textbf{Evolution Step / Iso-Pool Comparison} & \textbf{Incremental Architectural Mechanism} & \textbf{Throughput (\texttt{tok/s})} & \textbf{Energy (\texttt{mJ/tok})} & \textbf{Die Area (\texttt{mm$^2$})} & \textbf{Stepwise Attribution / Finding} \\
\midrule
\texttt{01} / \texttt{01b}: \texttt{AR-Base} $\to$ \texttt{AR-Fair-SameHW} & Grant equal \texttt{18M} hot pool + \texttt{24M} state/KV SRAM & \texttt{857.63} $\to$ \texttt{1,051.34} & \texttt{23.022} $\to$ \texttt{22.677} & \texttt{23.41} $\to$ \texttt{179.11} & Unstarved same-hardware AR reference \\
\texttt{02} / \texttt{03}: \texttt{12.5M@64GB/s} Serial / DB & Stream \texttt{183M} draft over \texttt{64\,GB/s} bus & \texttt{617.86} / \texttt{708.09} & \texttt{12.970} / \texttt{12.909} & \texttt{172.89} & Slower than AR due to off-chip streaming wall \\
\texttt{04} / \texttt{05}: \texttt{18M fc-CIM} + \texttt{NMP-Draft} + Probe & Pin \texttt{fc.weight}, execute draft in Tier-1 NMP & \texttt{900.52} / \texttt{900.52} & \texttt{13.683} & \texttt{109.39} & Eliminates dynamic CIM write traffic \\
\texttt{06} / \texttt{07} / \texttt{08}: \texttt{+SeqGDN} $\to$ \texttt{RankK-S} $\to$ \texttt{RankK-A} & \texttt{24\,MiB Banked-1R1W} + \texttt{1,024L} async Rank-$k$ & \texttt{889.62} $\to$ \texttt{909.51} $\to$ \texttt{914.48} & \texttt{13.586} $\to$ \texttt{13.548} & \texttt{183.63} $\to$ \texttt{197.78} & Hides \texttt{135.7\,$\mu$s} sequential commit stall \\
\texttt{09} / \texttt{10}: \texttt{+Po2-25\%} $\to$ \texttt{+NormalCh-Spill2} & DSATUR coloring + Po2 shadow + 2-way DDR spill & \texttt{1,068.48} $\to$ \texttt{1,141.61} & \texttt{13.496} $\to$ \texttt{13.651} & \texttt{197.78} & Cuts peak NMP bank queue depth by \texttt{22.25\%} \\
\texttt{11} / \textbf{\texttt{12}: \texttt{+uQ8.8} $\to$ \texttt{+uQ8.16} (Primary)} & \texttt{24-bit} zero-deadzone Dinkelbach HW width ctrl & \texttt{1,335.40} $\to$ \textbf{\texttt{1,340.17}} & \texttt{12.157} $\to$ \textbf{\texttt{12.193}} & \textbf{\texttt{197.78}} & \texttt{+17.39\%} over \texttt{B4a++} with lower energy \\
\texttt{13} / \texttt{14} / \texttt{15}: \texttt{+MXFP6} / \texttt{32M-DB} / \texttt{7nm-320M} & \texttt{963t} KV / \texttt{256\,GB/s} DB / \texttt{7\,nm} full on-die pin & \texttt{1,343.22} / \texttt{1,164.91} / \texttt{1,468.03} & \texttt{12.193} / \texttt{12.162} / \texttt{11.159} & \texttt{198.0} / \texttt{261.1} / \texttt{546.3} & \texttt{204.8\,GB/s} write ceiling caps \texttt{DB256} \\
\midrule
\texttt{Iso-Pool} (\texttt{18M-CIM} / \texttt{32M-DB256} / \texttt{7nm-320M}) & \texttt{ResiSpec} vs.\ same-substrate \texttt{Static-W8} & \textbf{\texttt{1,340.17} vs.\ \texttt{1,141.61}} & \textbf{\texttt{1,164.91} vs.\ \texttt{1,026.70}} & \textbf{\texttt{1,468.03} vs.\ \texttt{1,237.00}} & Net speedups: \textbf{\texttt{+17.39\%} / \texttt{+13.46\%} / \texttt{+18.68\%}} \\
\bottomrule
\end{tabular}%
}
\end{table*}

\begin{figure*}[!t]
\centering
\includegraphics[width=0.72\textwidth]{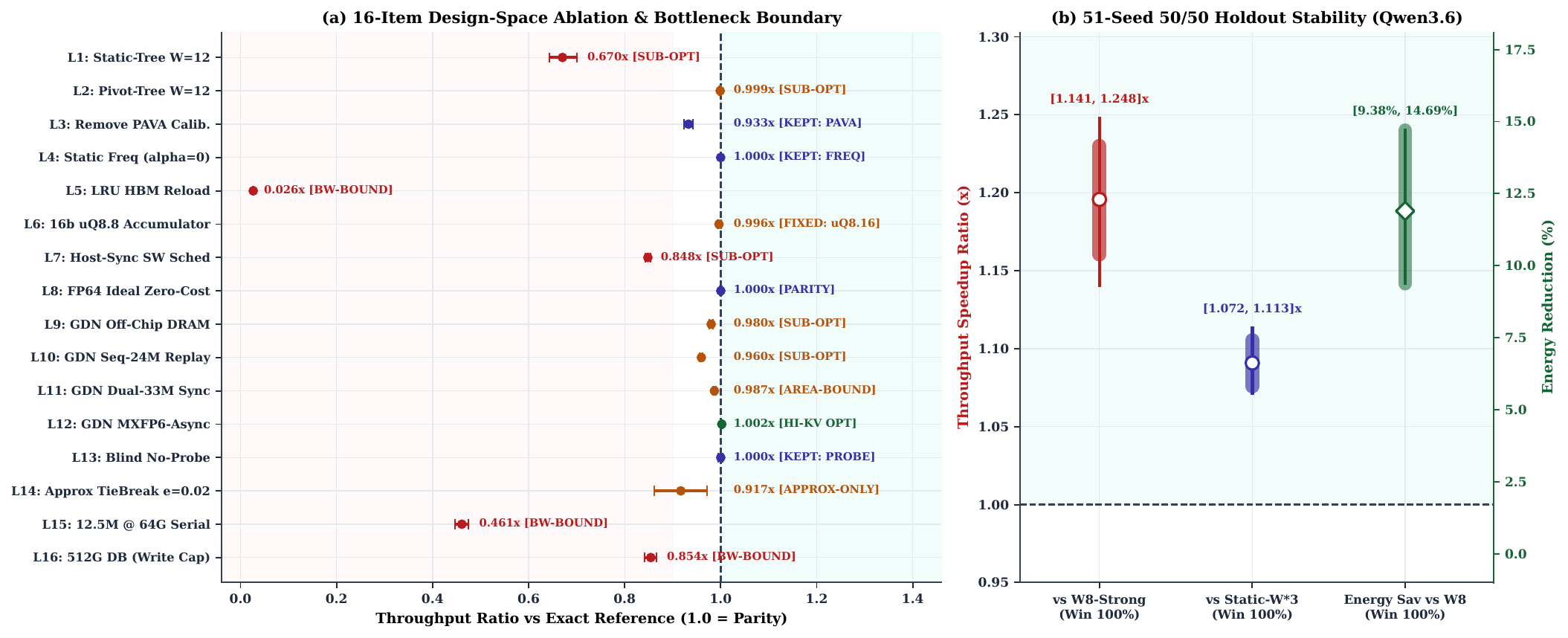}
\caption{16-item single-variable ablation analysis (\texttt{L1}--\texttt{L16}) and 51-seed \texttt{50/50} holdout split stability (\texttt{100\%} win rate).}
\label{fig:ablation_seed51}
\end{figure*}

\begin{figure*}[!t]
\centering
\includegraphics[width=0.69\textwidth]{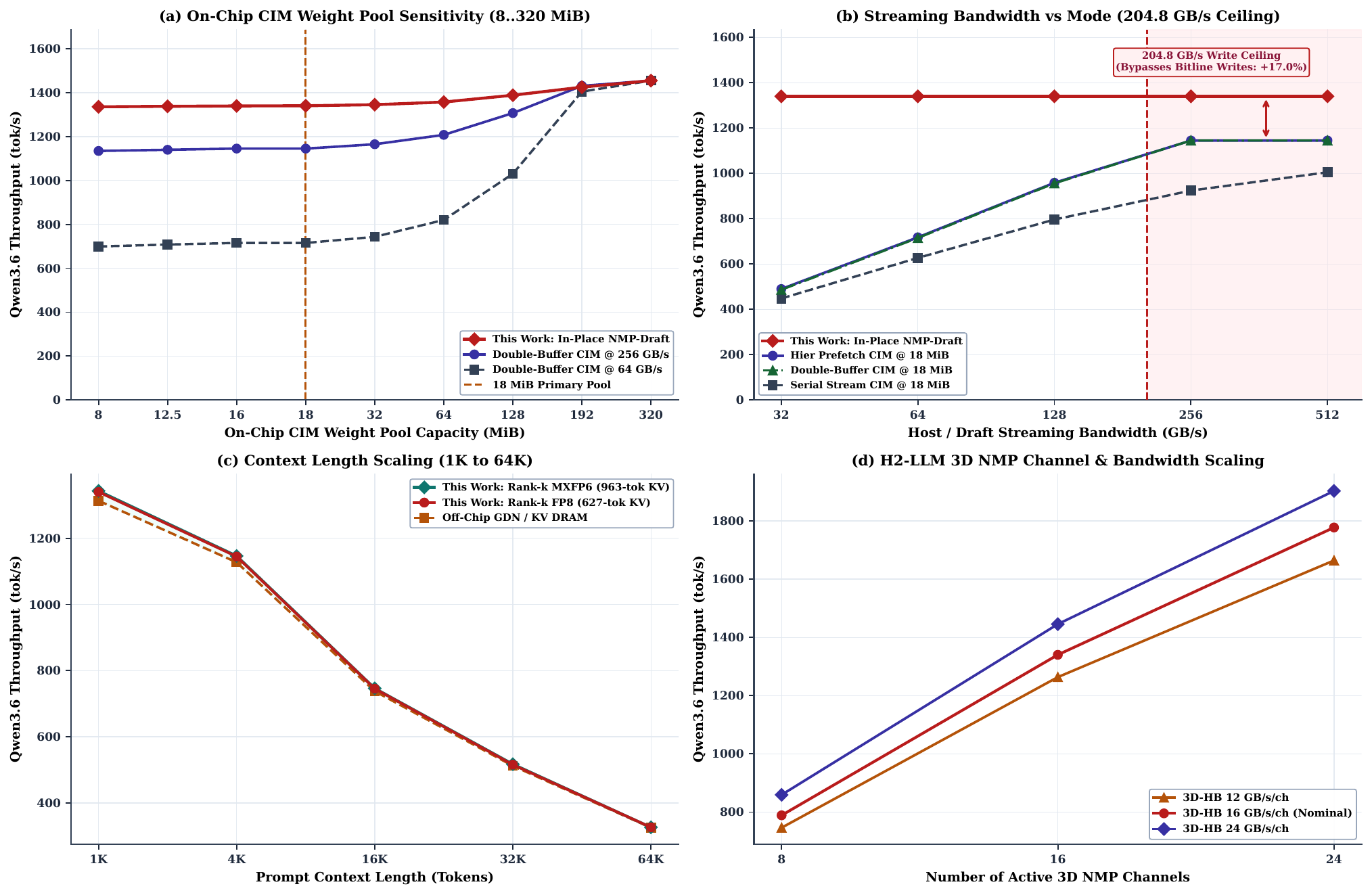}
\caption{Hardware DSE: \texttt{8..320\,MiB} pool sweep, \texttt{32..512\,GB/s} streaming plateau at \texttt{204.8\,GB/s}, \texttt{1K..64K} context, and \texttt{8..24} NMP channels.}
\label{fig:dse_sweeps}
\end{figure*}

\begin{table*}[!t]
\centering
\caption{16-Item Single-Variable Microarchitectural and Scheduling Ablation Summary on \texttt{Qwen3.6-35B-A3B}}
\label{tab:ablation_16}
\scriptsize
\setlength{\tabcolsep}{3.6pt}
\renewcommand{\arraystretch}{0.88}
\fittable{%
\begin{tabular}{lccccc}
\toprule
\textbf{Ablation ID \& Single-Variable Perturbation} & \textbf{Throughput (\texttt{tok/s})} & \textbf{Ratio vs.\ Ref.\ (\texttt{95\% CI})} & \textbf{Energy (\texttt{mJ/tok})} & \textbf{Bank Depth / GDN Passes} & \textbf{Physical Cause \& Boundary Finding} \\
\midrule
\texttt{L1}: Static Draft Tree (\texttt{Static-Tree W=12}) & \texttt{898.62} & \texttt{0.6705$\times$ [0.6436, 0.7003]} & \texttt{19.064} & \texttt{2.785} / \texttt{1.000} & Tree branches wake excessive cold experts in 256E MoE \\
\texttt{L2}: Confidence-Gated Pivot Tree (\texttt{Pivot-Tree W=12}) & \texttt{1,338.71} & \texttt{0.9989$\times$ [0.9971, 1.0008]} & \texttt{12.216} & \texttt{2.877} / \texttt{1.062} & Gated branches still add slight cold-expert energy tax \\
\texttt{L3}: Remove PAVA Isotonic Probability Calibration & \texttt{1,250.41} & \texttt{0.9330$\times$ [0.9235, 0.9427]} & \texttt{12.992} & \texttt{3.191} / \texttt{1.058} & Non-monotonic acceptance estimates mis-select wide $W$ \\
\texttt{L4}: Disable Hot-Expert Entropy Weight (\texttt{alpha=0.0}) & \texttt{1,340.17} & \texttt{1.0000$\times$ [1.0000, 1.0000]} & \texttt{12.193} & \texttt{2.878} / \texttt{1.064} & \texttt{18\,MiB} pins \texttt{fc+L0} with zero hot-expert contention \\
\texttt{L5}: \texttt{AccelCIM-LRU} Dynamic Expert Replacement & \texttt{35.45} & \texttt{0.0265$\times$ [0.0259, 0.0270]} & \texttt{43.853} & \texttt{1.000} / \texttt{1.064} & Per-round HBM-to-CIM cold-expert writes stall bus \\
\texttt{L6}: Replace \texttt{uQ8.16} with \texttt{16-bit uQ8.8} Accumulator & \texttt{1,335.40} & \texttt{0.9964$\times$ [0.9926, 1.0003]} & \texttt{12.157} & \texttt{2.921} / \texttt{1.068} & Truncation deadzone stalls \texttt{lam\_q8=103} (ideal \texttt{204.8}) \\
\texttt{L7}: Revert to Host-PCIe Sync (\texttt{+15\%} round-trip) & \texttt{1,136.87} & \texttt{0.8483$\times$ [0.8434, 0.8532]} & \texttt{12.500} & \texttt{2.761} / \texttt{1.037} & PCIe synchronization erases adaptive width gains \\
\texttt{L8}: Host-Side FP64 Ideal Oracle Precision Upper Bound & \texttt{1,340.39} & \texttt{1.0002$\times$ [0.9984, 1.0022]} & \texttt{12.192} & \texttt{2.880} / \texttt{1.063} & \texttt{24-bit uQ8.16} matches FP64 within \texttt{0.016\%} \\
\texttt{L9}: Revert GDN Rollback to Off-Chip DRAM & \texttt{1,313.50} & \texttt{0.9801$\times$ [0.9763, 0.9837]} & \texttt{12.270} & \texttt{2.906} / \texttt{0.000} & Exposes \texttt{98.3\,$\mu$s / 1,026.8\,$\mu$J} DRAM reload stall \\
\texttt{L10}: On-Chip \texttt{24M} Sequential Replay (\texttt{No Rank-k}) & \texttt{1,286.19} & \texttt{0.9597$\times$ [0.9565, 0.9627]} & \texttt{12.228} & \texttt{2.867} / \texttt{4.417} & \texttt{4.4168} mean RMW passes expose \texttt{135.7\,$\mu$s} stall \\
\texttt{L11}: Dual-Bank \texttt{32.87\,MiB} Sync Commit (No Overlap) & \texttt{1,322.67} & \texttt{0.9869$\times$ [0.9838, 0.9898]} & \texttt{12.220} & \texttt{2.892} / \texttt{0.301} & Costs \texttt{+30.7\,mm$^2$} and loses hybrid KV + draft overlap \\
\texttt{L12}: Enable \texttt{MXFP6} State Compression (\texttt{963\,tok} KV) & \texttt{1,343.22} & \texttt{1.0023$\times$ [0.9998, 1.0044]} & \texttt{12.193} & \texttt{2.873} / \texttt{1.070} & Expands KV (\texttt{627$\to$963}), \texttt{1024L} keeps \texttt{30.72\,$\mu$s} pass \\
\texttt{L13}: Remove \texttt{1.0\,MiB} 4-Layer \texttt{W4A8} Routing Probe & \texttt{1,340.25} & \texttt{1.0001$\times$ [0.9953, 1.0044]} & \texttt{12.180} & \texttt{2.881} / \texttt{1.071} & \texttt{Po2+Spill2+PAVA} absorb variance; probe (\texttt{3.93\,mm$^2$}) optional \\
\texttt{L14}: Penalized Approx.\ \texttt{TieBreak (e=0.02)} Lower Bound & \texttt{1,015.63} & \texttt{0.9169$\times$ [0.8616, 0.9716]} (\texttt{Top-12}) & \texttt{16.753} & \texttt{2.673} / \texttt{1.014} & Prefix-truncation risk motivates lossless primary design \\
\texttt{L15}: \texttt{12.5\,MiB @ 64\,GB/s} Serial Streaming Draft & \texttt{617.86} & \texttt{0.4610$\times$ [0.4466, 0.4751]} & \texttt{12.970} & \texttt{3.275} / \texttt{1.157} & External streaming bottleneck drops below \texttt{AR-Base} \\
\texttt{L16}: \texttt{512\,GB/s} Double-Buffered Streaming (\texttt{18\,MiB}) & \texttt{1,145.07} & \texttt{0.8544$\times$ [0.8415, 0.8662]} & \texttt{12.224} & \texttt{3.009} / \texttt{1.087} & Capped by \texttt{204.8\,GB/s} bitline write ceiling \\
\bottomrule
\end{tabular}%
}
\end{table*}

Fig.~\ref{fig:waterfall} and Table~\ref{tab:waterfall} detail the 16-step progression to \texttt{1,340.17\,tok/s} (\texttt{1,468.03\,tok/s} at 7\,nm) and consistent \texttt{+13.46\%} to \texttt{+18.68\%} \texttt{Iso-Pool} speedups over \texttt{Static-W8}. Fig.~\ref{fig:ablation_seed51} and Table~\ref{tab:ablation_16} present 16 single-variable ablations (\texttt{L1}--\texttt{L16}) and 51 random \texttt{50/50} holdout resamplings, achieving a \texttt{100\%} win rate with speedups of \texttt{[1.1406$\times$, 1.2478$\times$]} over \texttt{Static-W8} and \texttt{[1.0717$\times$, 1.1131$\times$]} over \texttt{Static-W*3} (\texttt{[9.38\%, 14.69\%]} energy savings). Draft trees (\texttt{L1: 0.6705$\times$}, gated \texttt{L2: 0.9989$\times$}) wake excess cold experts across 16 NMP banks, dynamic reload/streaming (\texttt{L5: 0.0265$\times$}, \texttt{L15: 0.4610$\times$}, \texttt{L16: 0.8544$\times$}) hits bus and \texttt{204.8\,GB/s} bitline write walls, and removing PAVA (\texttt{L3: 0.9330$\times$}), on-die control (\texttt{L7: 0.8483$\times$}), or Rank-$k$ GDN (\texttt{L9: 0.9801$\times$}, \texttt{L10: 0.9597$\times$}) degrades throughput. Conversely, once \texttt{DSATUR + Po2-25\% + Spill2} and PAVA-calibrated dual pricing are active, removing multi-step \texttt{W4A8} probe lookahead (\texttt{L13: 1.0001$\times$}, mirroring Step~\texttt{05} under static $W=8$) leaves throughput unchanged while saving \texttt{3.93\,mm$^2$}, confirming that conflict mitigation and on-die Dinkelbach control—rather than probe lookahead alone—drive the spatial speedup.

\subsection{\texorpdfstring{Closed-Loop Energy Breakdown and Iso-Area \texttt{All-NMP} vs.\ \texttt{18\,MiB fc-CIM}}{Closed-Loop Energy Breakdown and Iso-Area All-NMP vs. 18 MiB fc-CIM}}
\label{subsec:dse_iso_area}

\begin{figure*}[!t]
\centering
\includegraphics[width=0.78\textwidth]{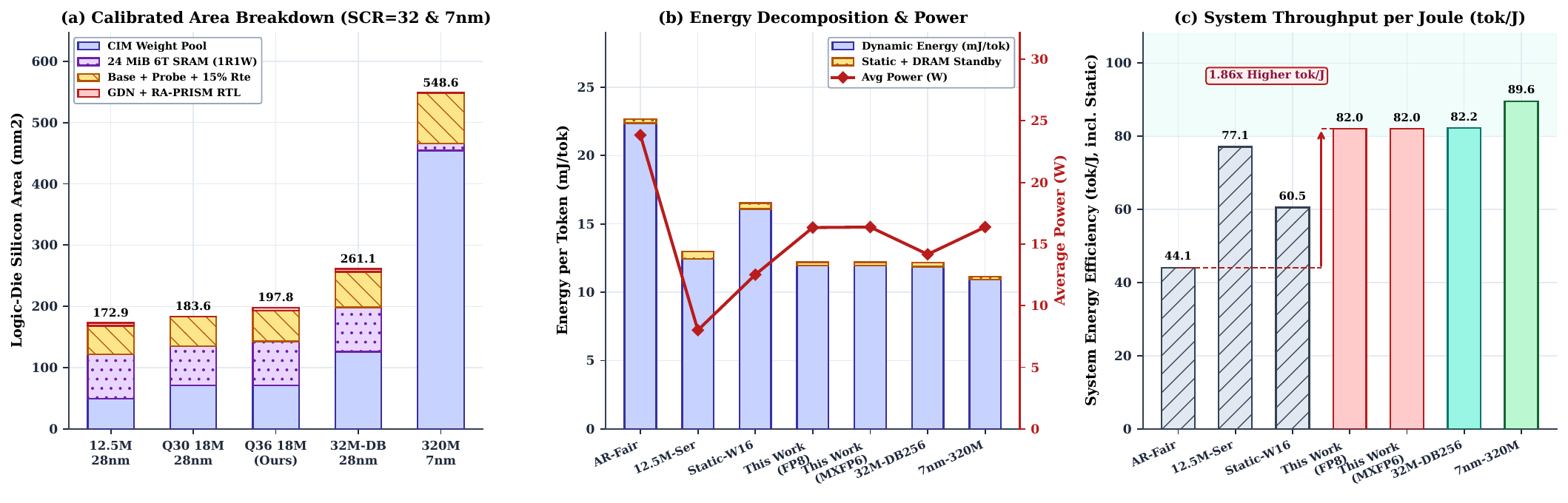}
\caption{Calibrated 28\,nm logic-die area breakdown, static-plus-dynamic energy decomposition, average power envelope, and \texttt{tok/J} efficiency across evaluated baselines.}
\label{fig:area_energy_breakdown}
\end{figure*}

\begin{table*}[!t]
\centering
\caption{100\%-Summing Closed-Loop Energy-Power Breakdown and Physical Design-Space Parameter Sweeps}
\label{tab:energy_dse}
\scriptsize
\setlength{\tabcolsep}{3.4pt}
\renewcommand{\arraystretch}{0.88}
\fittable{%
\begin{tabular}{lccccccc}
\toprule
\textbf{Energy Breakdown / DSE Sweep Axis} & \textbf{NMP Cold MoE} & \textbf{Dense + Attn} & \textbf{Draft + \texttt{lm\_head}} & \textbf{Static + DRAM Stby} & \textbf{GDN + HW Ctrl} & \textbf{Total Power / Energy} & \textbf{Sum / Throughput} \\
\midrule
\textbf{\texttt{Qwen3.6} Primary Energy (\texttt{mJ} / Share)} & \texttt{97,586.7} (\texttt{46.98\%}) & \texttt{70,757.7} (\texttt{34.06\%}) & \texttt{34,966.3} (\texttt{16.83\%}) & \texttt{4,164.4} (\texttt{2.00\%}) & \texttt{264.1} (\texttt{0.13\%}) & \texttt{16.341\,W} / \texttt{12.193\,mJ} & \textbf{\texttt{100.00\%}} (\texttt{1,340.17\,tok/s}) \\
\textbf{\texttt{Qwen3-30B} Primary Energy (\texttt{mJ} / Share)} & \texttt{152,119.5} (\texttt{66.82\%}) & \texttt{48,479.2} (\texttt{21.30\%}) & \texttt{21,782.3} (\texttt{9.57\%}) & \texttt{5,273.6} (\texttt{2.32\%}) & \texttt{0.0} (\texttt{0.00\%}) & \texttt{14.141\,W} / \texttt{13.786\,mJ} & \textbf{\texttt{100.00\%}} (\texttt{1,025.81\,tok/s}) \\
\midrule
DSE: \texttt{8/12.5/18/32/192/320\,MiB} (\texttt{NMP-Draft}) & Pool \texttt{8 $\to$ 320M} & \texttt{0 $\to$ 123M} hot MoE & \texttt{152.5 $\to$ 1,564\,mm$^2$} & \texttt{0} stream wait & \texttt{81.7 $\to$ 89.2\,tok/J} & \texttt{16.31{\normalfont--}16.35\,W} & \texttt{1,335.5/1,337.6/1,340.2/1,345.1/1,424.9/1,454.7} \\
DSE: \texttt{32/64/128/256/512\,GB/s} DB Stream (\texttt{18M}) & Wait \texttt{22.3s $\to$ 2.91s} & \texttt{204.8\,GB/s} write cap & Plateaus at \texttt{1,145.1} & vs.\ \texttt{NMP-Draft} & Bypasses write wall & \texttt{6.37 $\to$ 14.00\,W} (DB) & DB: \texttt{486.6/715.3/956.3/1,145.1/1,145.1} (\texttt{NMP}: \texttt{1,340.2}) \\
DSE: \texttt{8 / 16 / 24 NMP-Ch} @ \texttt{16\,GB/s/ch} & \texttt{128 / 256 / 384\,GB/s} & Linear MoE concurrency & \texttt{+1.2\,mm$^2$/ch} logic & Channel-scaled stby & Within thermal budget & \texttt{10.01 / 16.34 / 21.60\,W} & \texttt{788.91} / \texttt{1,340.17} / \textbf{\texttt{1,777.41\,tok/s}} \\
\bottomrule
\end{tabular}%
}
\end{table*}

\begin{figure*}[!t]
\centering
\includegraphics[width=0.69\textwidth]{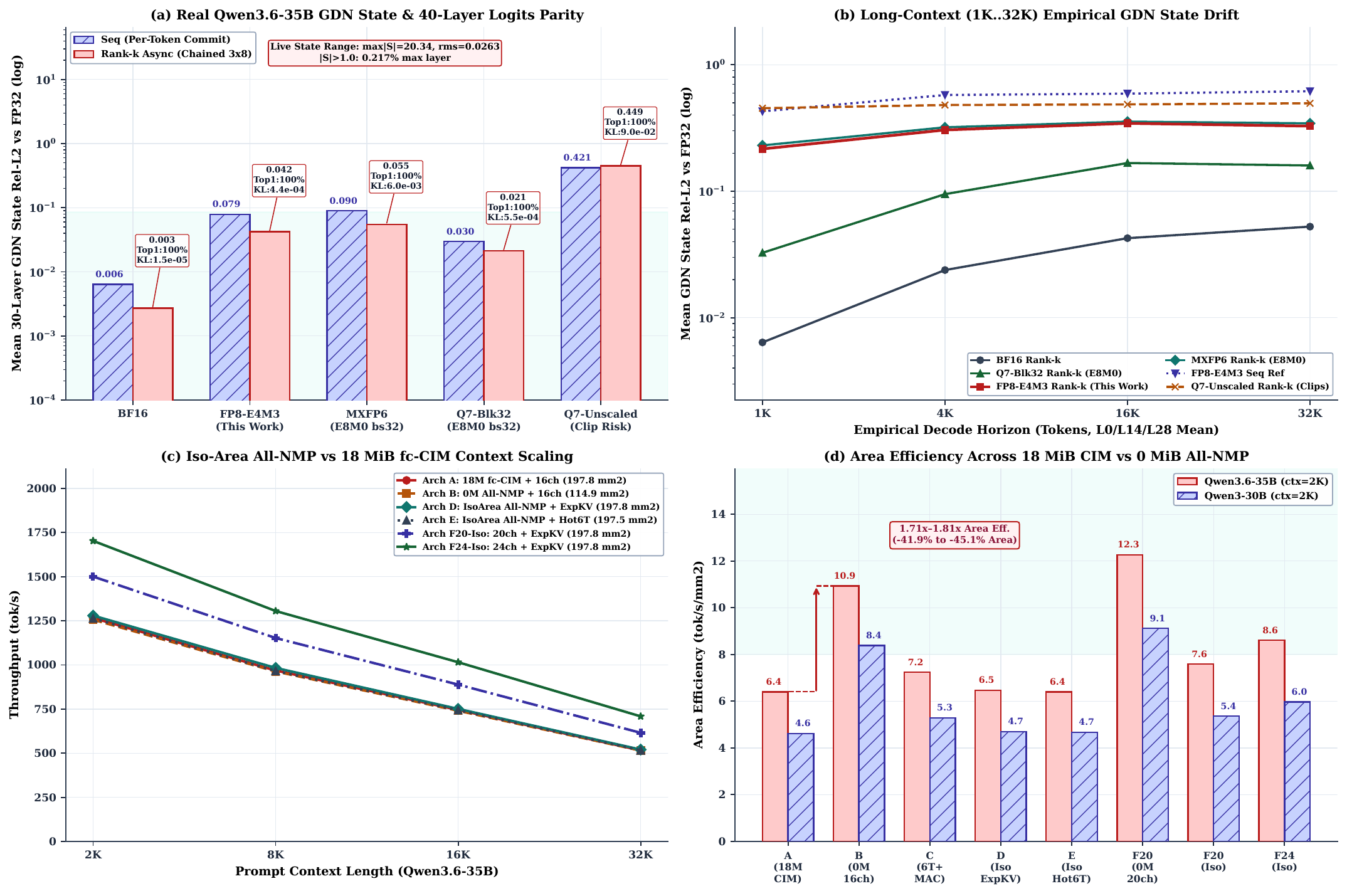}
\caption{Live 30-layer \texttt{Qwen3.6-35B} GDN fidelity, \texttt{1K..32K} drift, and iso-area comparison of \texttt{18\,MiB fc-CIM} (\texttt{Arch\_A}) vs.\ \texttt{0\,MiB All-NMP} (\texttt{Arch\_B/D/E/F20/F24}).}
\label{fig:fidelity_iso_area}
\end{figure*}

\begin{figure*}[!t]
\centering
\includegraphics[width=0.69\textwidth]{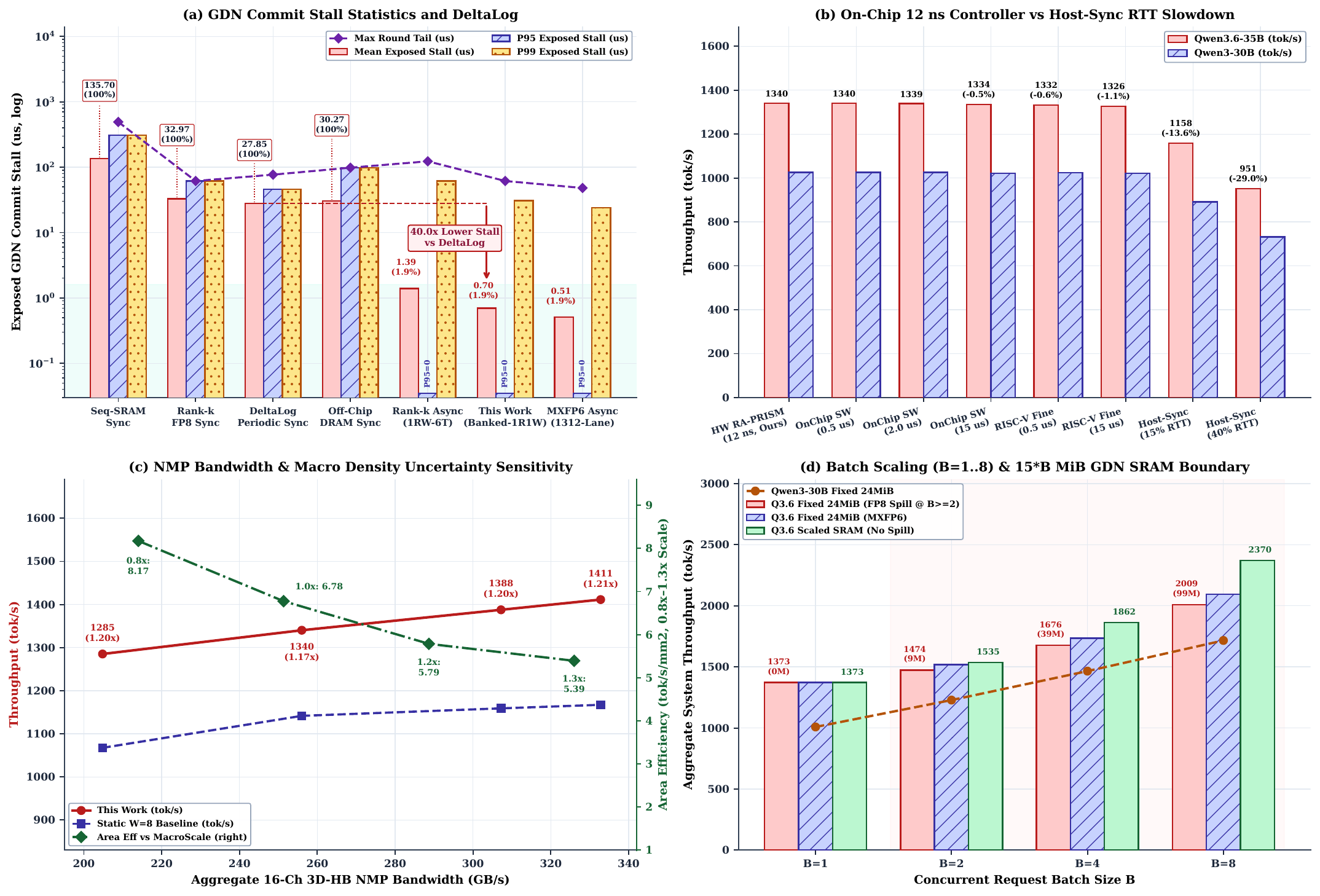}
\caption{Exposed GDN stall times (mean, P95, P99 and maximum) and fraction of stalled rounds compared with \texttt{DeltaLog}~\cite{ref59_lin2026deltalog}, controller latency vs.\ Host-PCIe sync, parameter uncertainty envelopes, and $B=1..8$ \texttt{15$\cdot$B\,MiB} GDN SRAM capacity wall.}
\label{fig:sensitivity_batch}
\end{figure*}

\begin{table*}[!t]
\centering
\caption{Iso-Area Design-Space Comparison Between \texttt{18\,MiB fc-CIM} and \texttt{0\,MiB All-NMP} Families Across \texttt{ctx = 2K / 8K / 16K / 32K}}
\label{tab:iso_area}
\scriptsize
\setlength{\tabcolsep}{3.6pt}
\renewcommand{\arraystretch}{0.88}
\fittable{%
\begin{tabular}{lcccccccc}
\toprule
\textbf{Model \& Architectural Point} & \textbf{Area (\texttt{mm$^2$})} & \textbf{NMP / SRAM (\texttt{ch}/\texttt{MiB})} & \textbf{\texttt{ctx=2K} (\texttt{tok/s} / vs.\ A)} & \textbf{\texttt{ctx=8K} (\texttt{tok/s})} & \textbf{\texttt{ctx=16K} (\texttt{tok/s})} & \textbf{\texttt{ctx=32K} (\texttt{tok/s})} & \textbf{Area Eff.\ (\texttt{2K tok/s/mm$^2$})} & \textbf{Eff.\ (\texttt{2K tok/J})} \\
\midrule
\texttt{Q36 Arch\_A}: \texttt{18M fc-CIM} & \texttt{197.78} & \texttt{16\,ch} / \texttt{24.0\,MiB} & \texttt{1,266.18} (\texttt{1.000$\times$}) & \texttt{968.47} & \texttt{745.41} & \texttt{515.73} & \texttt{6.402} & \textbf{\texttt{81.71}} \\
\textbf{\texttt{Q36 Arch\_B}: \texttt{0M All-NMP}} & \textbf{\texttt{114.91}} (\texttt{-41.9\%}) & \texttt{16\,ch} / \texttt{24.0\,MiB} & \texttt{1,256.36} (\texttt{0.992$\times$}) & \texttt{963.13} & \texttt{740.36} & \texttt{514.54} & \textbf{\texttt{10.933} (\texttt{1.71$\times$})} & \texttt{81.09} \\
\texttt{Q36 Arch\_C}: \texttt{18M 6T+MAC} & \texttt{174.27} & \texttt{16\,ch} / \texttt{24.0\,MiB} & \texttt{1,261.99} (\texttt{0.997$\times$}) & \texttt{966.67} & \texttt{743.63} & \texttt{515.01} & \texttt{7.242} & \texttt{81.38} \\
\textbf{\texttt{Q36 Arch\_D}: Iso-Area \texttt{+ExpKV}} & \texttt{197.78} & \texttt{16\,ch} / \textbf{\texttt{47.92\,MiB}} & \textbf{\texttt{1,279.58} (\texttt{1.011$\times$})} & \textbf{\texttt{983.01}} & \textbf{\texttt{750.83}} & \textbf{\texttt{520.40}} & \texttt{6.470} & \texttt{81.51} \\
\texttt{Q36 Arch\_E}: Iso-Area \texttt{+Hot6T} & \texttt{197.47} & \texttt{16\,ch} / \texttt{+25.5M} Hot & \texttt{1,263.70} (\texttt{0.998$\times$}, hit \texttt{1.67\%}) & \texttt{965.91} & \texttt{743.79} & \texttt{516.13} & \texttt{6.399} & \texttt{81.45} \\
\texttt{Q36 Arch\_F20}: \texttt{0M All-NMP 20ch} & \texttt{120.43} & \texttt{20\,ch} / \texttt{24.0\,MiB} & \texttt{1,477.66} (\texttt{1.167$\times$}) & \texttt{1,131.68} & \texttt{876.17} & \texttt{610.33} & \textbf{\texttt{12.270} (\texttt{1.92$\times$})} & \texttt{81.26} \\
\textbf{\texttt{Q36 Arch\_F24\_Iso}: Iso-Area \texttt{24ch}} & \texttt{197.78} & \textbf{\texttt{24\,ch} / \texttt{44.73\,MiB}} & \textbf{\texttt{1,703.00} (\texttt{1.345$\times$})} & \textbf{\texttt{1,305.56}} & \textbf{\texttt{1,015.32}} & \textbf{\texttt{708.55}} & \textbf{\texttt{8.611}} & \textbf{\texttt{81.78}} \\
\midrule
\texttt{Q30 Arch\_A}: \texttt{18M fc-CIM} & \texttt{183.63} & \texttt{16\,ch} / \texttt{24.0\,MiB} & \texttt{848.60} (\texttt{1.000$\times$}) & \texttt{435.68} & \texttt{271.27} & \texttt{157.39} & \texttt{4.621} & \texttt{70.20} \\
\textbf{\texttt{Q30 Arch\_B}: \texttt{0M All-NMP}} & \textbf{\texttt{100.77}} (\texttt{-45.1\%}) & \texttt{16\,ch} / \texttt{24.0\,MiB} & \texttt{844.42} (\texttt{0.995$\times$}) & \texttt{434.11} & \texttt{270.75} & \texttt{157.03} & \textbf{\texttt{8.380} (\texttt{1.81$\times$})} & \texttt{69.76} \\
\textbf{\texttt{Q30 Arch\_D}: Iso-Area \texttt{+ExpKV}} & \texttt{183.63} & \texttt{16\,ch} / \textbf{\texttt{50.79\,MiB}} & \textbf{\texttt{863.45} (\texttt{1.018$\times$})} & \textbf{\texttt{438.09}} & \textbf{\texttt{271.73}} & \textbf{\texttt{157.69}} & \texttt{4.702} & \texttt{70.55} \\
\textbf{\texttt{Q30 Arch\_F24\_Iso}: Iso-Area \texttt{24ch}} & \texttt{183.63} & \textbf{\texttt{24\,ch} / \texttt{47.22\,MiB}} & \textbf{\texttt{1,096.78} (\texttt{1.293$\times$})} & \textbf{\texttt{582.14}} & \textbf{\texttt{366.17}} & \textbf{\texttt{214.97}} & \textbf{\texttt{5.973}} & \textbf{\texttt{70.60}} \\
\bottomrule
\end{tabular}%
}
\end{table*}

Figs.~\ref{fig:dse_sweeps} and \ref{fig:area_energy_breakdown} and Table~\ref{tab:energy_dse} detail our \textbf{100\%-summing energy-power breakdown}. Across \texttt{Qwen3.6} (\texttt{207,739.13\,mJ} total, \texttt{16.3413\,W}, \texttt{12.1934\,mJ/tok}), NMP cold experts consume \textbf{\texttt{46.98\%} (\texttt{7.676\,W})}, dense/attention backbone \textbf{\texttt{34.06\%} (\texttt{5.566\,W})}, draft+\texttt{lm\_head} \textbf{\texttt{16.83\%} (\texttt{2.751\,W})}, static leakage+\texttt{300\,mW} DRAM standby \textbf{\texttt{2.00\%} (\texttt{0.328\,W})}, Rank-$k$ GDN \textbf{\texttt{0.13\%} (\texttt{0.021\,W})}, and the \texttt{RA-PRISM} controller \texttt{0.00154\,mJ} (\texttt{<0.001\%}), summing to \textbf{\texttt{100.00\%}} (\texttt{Qwen3-30B}: \texttt{66.82\% + 21.30\% + 9.57\% + 2.32\% = 100.00\%} at \texttt{14.1413\,W}).

In our \textbf{iso-area comparison} (Fig.~\ref{fig:fidelity_iso_area}(c)--(d), Table~\ref{tab:iso_area}), removing \texttt{18\,MiB fc-CIM} in favor of \textbf{\texttt{0\,MiB All-NMP} (\texttt{Arch\_B})} cuts logic die area by \textbf{\texttt{41.9\%}} (\texttt{197.78 $\to$ 114.91\,mm$^2$}) on \texttt{Qwen3.6} and \textbf{\texttt{45.1\%}} (\texttt{183.63 $\to$ 100.77\,mm$^2$}) on \texttt{Qwen3-30B} while retaining \textbf{\texttt{99.22\%{\normalfont--}99.77\%}} throughput (\texttt{1.708$\times$} and \texttt{1.813$\times$} higher \texttt{tok/s/mm$^2$}, with \texttt{6T+MAC} \texttt{Arch\_C} in between at \texttt{174.27\,mm$^2$}). Reinvesting the saved \texttt{82.9\,mm$^2$} into \texttt{25.5\,MiB} 6T hot-expert cache (\texttt{Arch\_E}) hits only \texttt{1.67\%}/\texttt{0.97\%} (\texttt{0.998$\times$}), whereas expanding State/KV SRAM to \texttt{47.92/50.79\,MiB} (\textbf{\texttt{Arch\_D}}) beats \texttt{Arch\_A} at all contexts (\texttt{+0.17\%..+1.75\%}), and funding \texttt{20{\normalfont--}24} NMP channels + \texttt{44.7{\normalfont--}47.2\,MiB} KV SRAM (\textbf{\texttt{Arch\_F20/F24\_Iso}}) reaches \textbf{\texttt{1,477.66{\normalfont--}1,703.00\,tok/s} (\texttt{1.167$\times${\normalfont--}1.374$\times$})} on \texttt{Qwen3.6} and \textbf{\texttt{1,096.78\,tok/s} (\texttt{1.293$\times${\normalfont--}1.366$\times$})} on \texttt{Qwen3-30B}. Thus, ResiSpec-CIM's core performance gain comes from co-designing in-place NMP drafting, \texttt{Po2+Spill2}, async Rank-$k$ GDN, and \texttt{RA-PRISM} control: \texttt{Arch\_D} is preferred when bonding pitch fixes 16 NMP channels, whereas \texttt{0\,MiB All-NMP} (\texttt{Arch\_B/F20/F24\_Iso}) dominates when minimizing die area or scaling vertical channels.

\subsection{\texorpdfstring{Parameter Uncertainty and Multi-Batch \texttt{15$\cdot$B\,MiB} Capacity Wall}{Parameter Uncertainty and Multi-Batch 15*B MiB Capacity Wall}}
\label{subsec:sensitivity}

\begin{table*}[!t]
\centering
\caption{Physical Parameter Sensitivity Bounds and Multi-Batch $B = 1..8$ GDN SRAM Capacity-Wall Analysis}
\label{tab:sensitivity_batch}
\scriptsize
\setlength{\tabcolsep}{3.5pt}
\renewcommand{\arraystretch}{0.88}
\fittable{%
\begin{tabular}{llcccc}
\toprule
\textbf{Sensitivity Axis / Batch Size $B$} & \textbf{Parameter Range / State Demand \& Spill} & \textbf{\texttt{Qwen3.6} Throughput (\texttt{tok/s})} & \textbf{vs.\ \texttt{W8} / Die Area (\texttt{mm$^2$})} & \textbf{Eff.\ (\texttt{tok/J}) / Per-User Metric} & \textbf{Unconstrained \texttt{Scaled SRAM} Comparison} \\
\midrule
Macro Array Density (\texttt{0.8$\times$/1.0$\times$/1.2$\times$/1.3$\times$}) & Die area \texttt{163.95 / 197.78 / 231.60 / 248.52} & \texttt{1,340.17\,tok/s} (invariant) & \texttt{8.174/6.776/5.787/5.393} (\texttt{tps/mm$^2$}) & \texttt{82.01\,tok/J} & Density scaling preserves throughput rank \\
NMP Channel BW (\texttt{12.8/16.0/19.2/20.8\,GB/s}) & Aggregate \texttt{204.8 / 256.0 / 307.2 / 332.8\,GB/s} & \texttt{1,285.1/1,340.2/1,387.6/1,411.3} & \textbf{\texttt{1.204$\times$/1.174$\times$/1.197$\times$/1.209$\times$}} & \texttt{82.19/82.01/80.66/80.54} & Sustains \texttt{+17\%{\normalfont--}21\%} gain across all BWs \\
PVT Process Corners (\texttt{SS / TT / FF}) & \texttt{187.5/250.0/312.5\,MHz} (\texttt{1.25/1.0/0.75$\times$} leak.) & \texttt{1,340.171/1,340.172/1,340.173} & \texttt{197.78\,mm$^2$} & \texttt{12.199/12.193/12.188\,mJ/tok} & Corner variation alters metrics by \texttt{<0.09\%} \\
\midrule
Batch \textbf{\texttt{B = 1}} (\texttt{Q36} / \texttt{Q30}) & \texttt{Q36}: \texttt{15.0\,MiB} (\texttt{0.00\,MiB} state spill) & \texttt{1,372.96} (\texttt{Q30}: \texttt{1,008.40}) & \texttt{197.78} (\texttt{Q30}: \texttt{183.63}) & \texttt{85.68\,tok/J} (\texttt{0.728\,ms TPOT}) & Identical to \texttt{Scaled SRAM} (\texttt{1,372.96}) \\
Batch \textbf{\texttt{B = 2}} (\texttt{Q36} / \texttt{Q30}) & \texttt{Q36} FP8 needs \texttt{30M} (\textbf{spills \texttt{8.87M}} / MX \texttt{2.31M}) & \texttt{1,473.76} (MX \texttt{1,518.9} / \texttt{Q30} \texttt{1,228.4}) & \texttt{197.78} (Scaled \texttt{239.35}) & \texttt{112.00\,tok/J} (\texttt{736.9\,tok/s/user}) & Unspilled \texttt{Scaled} hits \texttt{1,535.39} (\texttt{+4.2\%}) \\
Batch \textbf{\texttt{B = 4}} (\texttt{Q36} / \texttt{Q30}) & \texttt{Q36} FP8 needs \texttt{60M} (\textbf{spills \texttt{38.87M}} / MX \texttt{25.75M}) & \texttt{1,675.92} (MX \texttt{1,734.5} / \texttt{Q30} \texttt{1,465.3}) & \texttt{197.78} (Scaled \texttt{364.08}) & \texttt{139.28\,tok/J} (\texttt{419.0\,tok/s/user}) & Unspilled \texttt{Scaled} hits \texttt{1,862.13} (\texttt{+11.1\%}) \\
Batch \textbf{\texttt{B = 8}} (\texttt{Q36} / \texttt{Q30}) & \texttt{Q36} FP8 needs \texttt{120M} (\textbf{spills \texttt{98.87M}} / MX \texttt{72.62M}) & \texttt{2,008.94} (MX \texttt{2,093.7} / \texttt{Q30} \texttt{1,716.2}) & \texttt{197.78} (Scaled \texttt{613.53}) & \texttt{190.03\,tok/J} (\texttt{3.98\,ms TPOT}) & Unspilled \texttt{Scaled} hits \texttt{2,370.28} (\texttt{+18.0\%}) \\
\bottomrule
\end{tabular}%
}
\end{table*}

In Fig.~\ref{fig:sensitivity_batch}(c)--(d) and Table~\ref{tab:sensitivity_batch}, scaling macro densities $0.8\times..1.3\times$ shifts die area across \texttt{163.95..248.52\,mm$^2$}, sweeping NMP bandwidth across \texttt{12.8..20.8\,GB/s/ch} yields \texttt{1,285.09..1,411.32\,tok/s} while maintaining a \textbf{\texttt{1.174$\times${\normalfont--}1.209$\times$} speedup over \texttt{Static-W8}}, and \texttt{SS/TT/FF} PVT corners perturb throughput/energy by \textbf{\texttt{<0.09\%}}. Across concurrent batches $B=1..8$, each request requires \texttt{15.00\,MiB} FP8 (\texttt{11.72\,MiB} \texttt{MXFP6}) GDN state against \texttt{21.13\,MiB} usable SRAM (after Delta-Log), spilling \texttt{8.87 / 38.87 / 98.87\,MiB} at $B=2,4,8$ (\texttt{2.31 / 25.75 / 72.62\,MiB} in \texttt{MXFP6}). Shared cold-expert reuse (\texttt{34.6 $\to$ 114.6} unique experts/layer) lifts \texttt{Qwen3.6} to \textbf{\texttt{2,008.94\,tok/s}} (\texttt{190.03\,tok/J}, \texttt{3.98\,ms} TPOT) at $B=8$, yet DRAM state spill widens the deficit below unspilled \texttt{Scaled SRAM} (\texttt{2,370.28\,tok/s}, \texttt{613.53\,mm$^2$}) from \texttt{4.2\%} ($B=2$) to \textbf{\texttt{15.2\%}} ($B=8$), confirming that \texttt{24\,MiB} SRAM targets $B=1..2$ edge inference (whereas state-free \texttt{Qwen3-30B} scales spill-free from \texttt{1,008.40} to \texttt{1,716.17\,tok/s}).

\subsection{\texorpdfstring{Optional Approximate Routing Extension: \texttt{BankTieBreak}}{Optional Approximate Routing Extension: BankTieBreak}}
\label{subsec:quarantined}

\begin{figure*}[!t]
\centering
\includegraphics[width=0.70\textwidth]{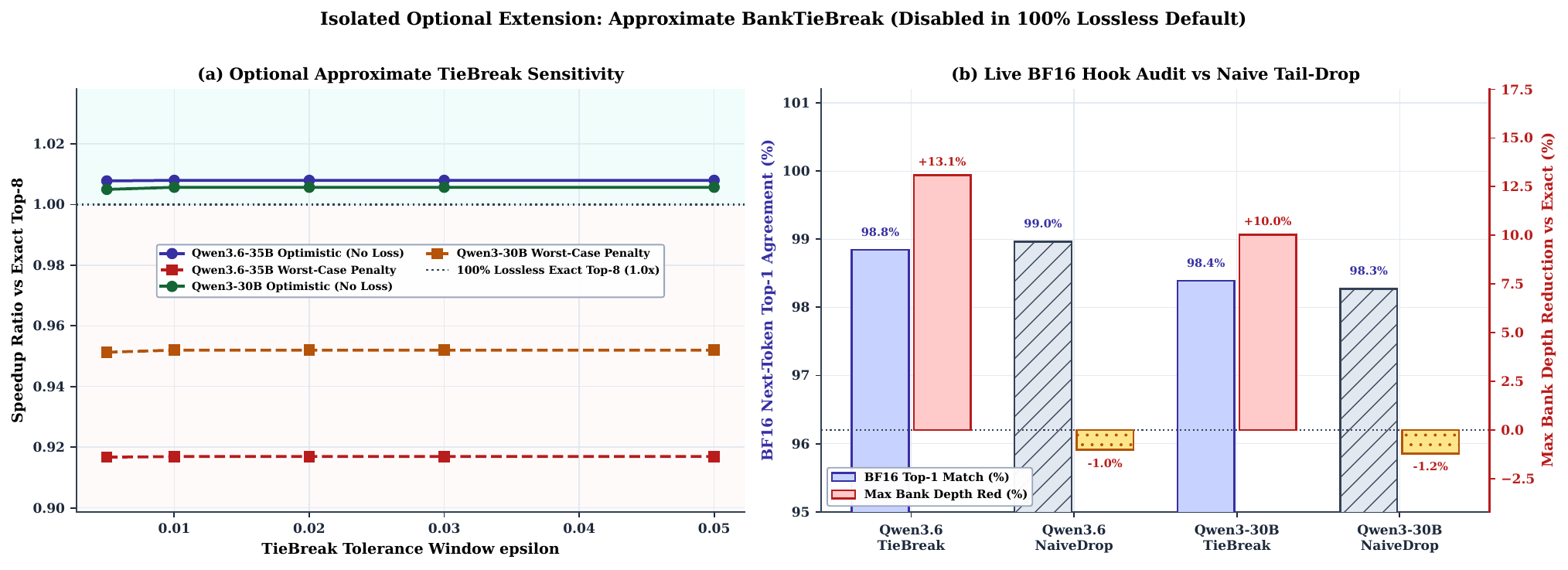}
\caption{Optional approximate \texttt{BankTieBreak} evaluation (disabled in the lossless default): \texttt{Top-12} trace optimistic/penalized dual bounds and live BF16 forward-hook comparison against \texttt{Naive-TailDrop}.}
\label{fig:quarantined}
\end{figure*}

\begin{table*}[!t]
\centering
\caption{Optional Approximate Routing Extension (\texttt{BankTieBreak}): Live BF16 Forward-Hook Evaluation vs.\ \texttt{Naive-TailDrop} Control and \texttt{Top-12} Trace Dual Bounds}
\label{tab:quarantined}
\scriptsize
\setlength{\tabcolsep}{3.8pt}
\renewcommand{\arraystretch}{0.88}
\fittable{%
\begin{tabular}{lccccc}
\toprule
\textbf{Model \& Routing Arm (Live BF16 Hook / Trace Bounds)} & \textbf{Top-1 Greedy Match (\%)} & \textbf{Mean KL / $\Delta$PPL} & \textbf{Bank Depth Cut (\%) / Swap (\%)} & \textbf{Optimistic \texttt{tok/s} (\texttt{e=0.02})} & \textbf{Penalized Lower-Bound \texttt{tok/s}} \\
\midrule
\texttt{Qwen3.6} \texttt{Exact Top-8} / \texttt{Naive-TailDrop} Control & \texttt{100.00\%} / \texttt{98.965\%} & \texttt{0.0000} / \texttt{0.00395} (\texttt{+0.0037} PPL) & \texttt{0.00\%} / \textbf{\texttt{-1.02\%}} (degrades) & \texttt{1,107.68} (\texttt{exact}) & \texttt{N/A} (negative control) \\
\textbf{\texttt{Qwen3.6} \texttt{BankTieBreak (e=0.012 / 0.025)}} & \texttt{98.805\%} / \textbf{\texttt{98.845\%}} & \texttt{0.00434} / \textbf{\texttt{0.00411}} (\texttt{+0.0031} PPL) & \textbf{\texttt{+13.03\%} / \texttt{+13.09\%}} (\texttt{3.61\%}) & \texttt{1,116.51} (\texttt{1.008$\times$}) & \texttt{1,015.63} (\texttt{0.917$\times$}) \\
\midrule
\texttt{Qwen3-30B} \texttt{Exact Top-8} / \texttt{Naive-TailDrop} Control & \texttt{100.00\%} / \texttt{98.271\%} & \texttt{0.0000} / \texttt{0.00678} (\texttt{+0.0126} PPL) & \texttt{0.00\%} / \textbf{\texttt{-1.21\%}} (degrades) & \texttt{868.29} (\texttt{exact}) & \texttt{N/A} (negative control) \\
\textbf{\texttt{Qwen3-30B} \texttt{BankTieBreak (e=0.012 / 0.025)}} & \texttt{98.673\%} / \textbf{\texttt{98.392\%}} & \texttt{0.00585} / \textbf{\texttt{0.00545}} (\texttt{-0.0177} PPL) & \textbf{\texttt{+9.93\%} / \texttt{+10.03\%}} (\texttt{2.81\%}) & \texttt{873.27} (\texttt{1.006$\times$}) & \texttt{826.62} (\texttt{0.952$\times$}) \\
\bottomrule
\end{tabular}%
}
\end{table*}

Evaluated separately in this subsection, Fig.~\ref{fig:quarantined}, and Table~\ref{tab:quarantined} ($\epsilon = 0$ everywhere else), \texttt{BankTieBreak} swaps the 8th-ranked expert for a runner-up within gating margin $\epsilon$ on a shallower bank. Live BF16 forward hooks ($\epsilon=0.025$) retain \texttt{98.845\%} Top-1 match (\texttt{0.00411} KL, \texttt{+0.0031} PPL) with a \textbf{\texttt{13.09\%}} $W=16$ bank-depth cut on \texttt{Qwen3.6} (vs.\ \texttt{-1.02\%} degradation under equal-budget \texttt{Naive-TailDrop}), and \texttt{98.392\%} Top-1 match (\texttt{10.03\%} depth cut) on \texttt{Qwen3-30B}. Yet \texttt{Top-12} trace bounds show only \texttt{+0.6\%{\normalfont--}0.8\%} optimistic gain versus a \texttt{0.917$\times${\normalfont--}0.952$\times$} slowdown once \texttt{1.15\%{\normalfont--}1.61\%} Top-1 flips truncate speculative prefixes, validating our 100\% lossless primary design.

\subsection{Four-Tier Throughput Accounting, HIL, and GDSII/FPGA Signoff}
\label{subsec:signoff}

\begin{figure*}[!t]
\centering
\includegraphics[width=0.70\textwidth]{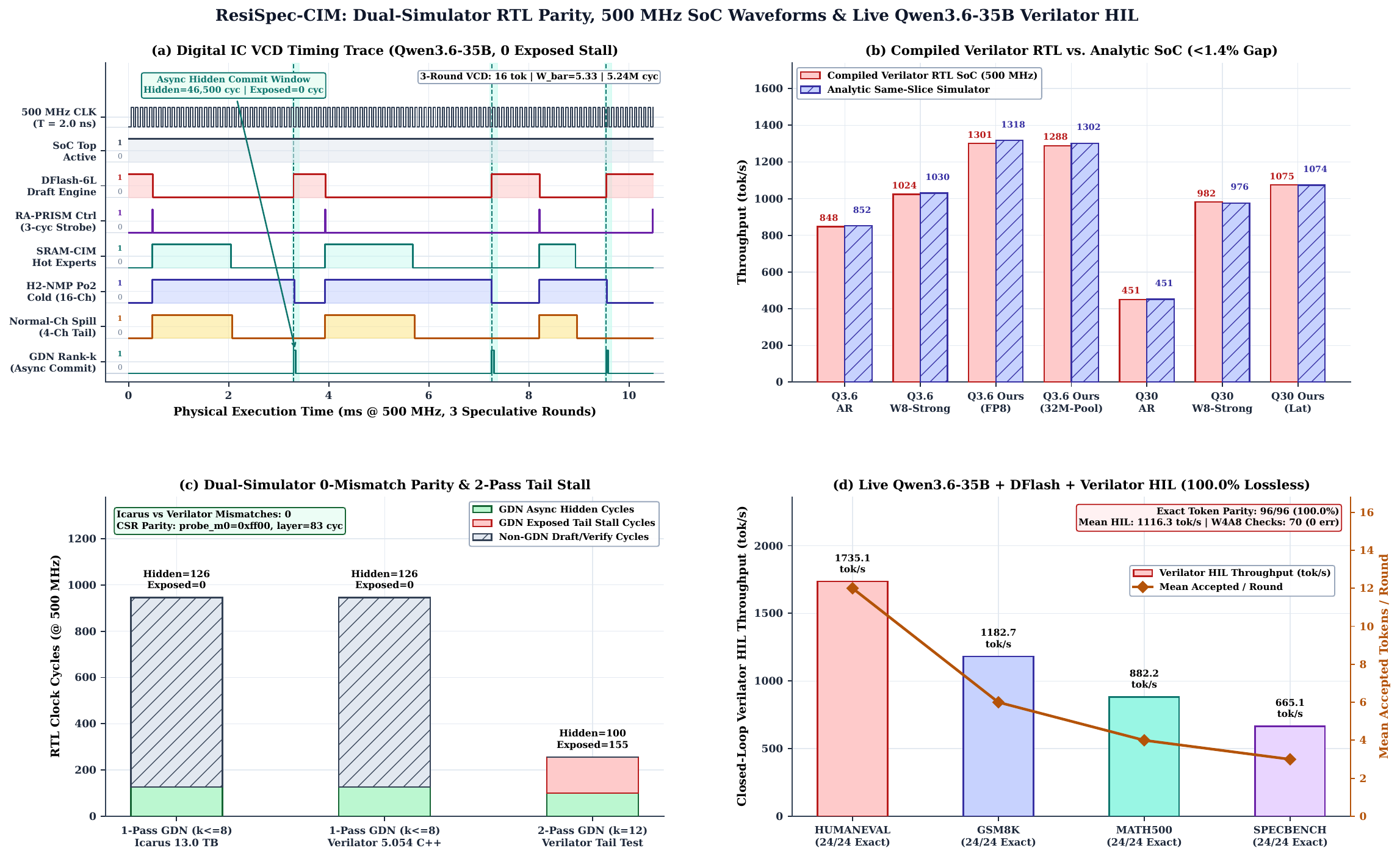}
\caption{Verilator \texttt{500\,MHz} SoC VCD waveforms, cycle-replay parity (\texttt{<1.4\%}), zero-mismatch \texttt{Icarus/Verilator} check, and live CPU BF16 \texttt{Qwen3.6-35B} HIL (\texttt{96/96 = 100.0\%}).}
\label{fig:verilator_hil}
\end{figure*}

\begin{figure*}[!t]
\centering
\includegraphics[width=0.70\textwidth]{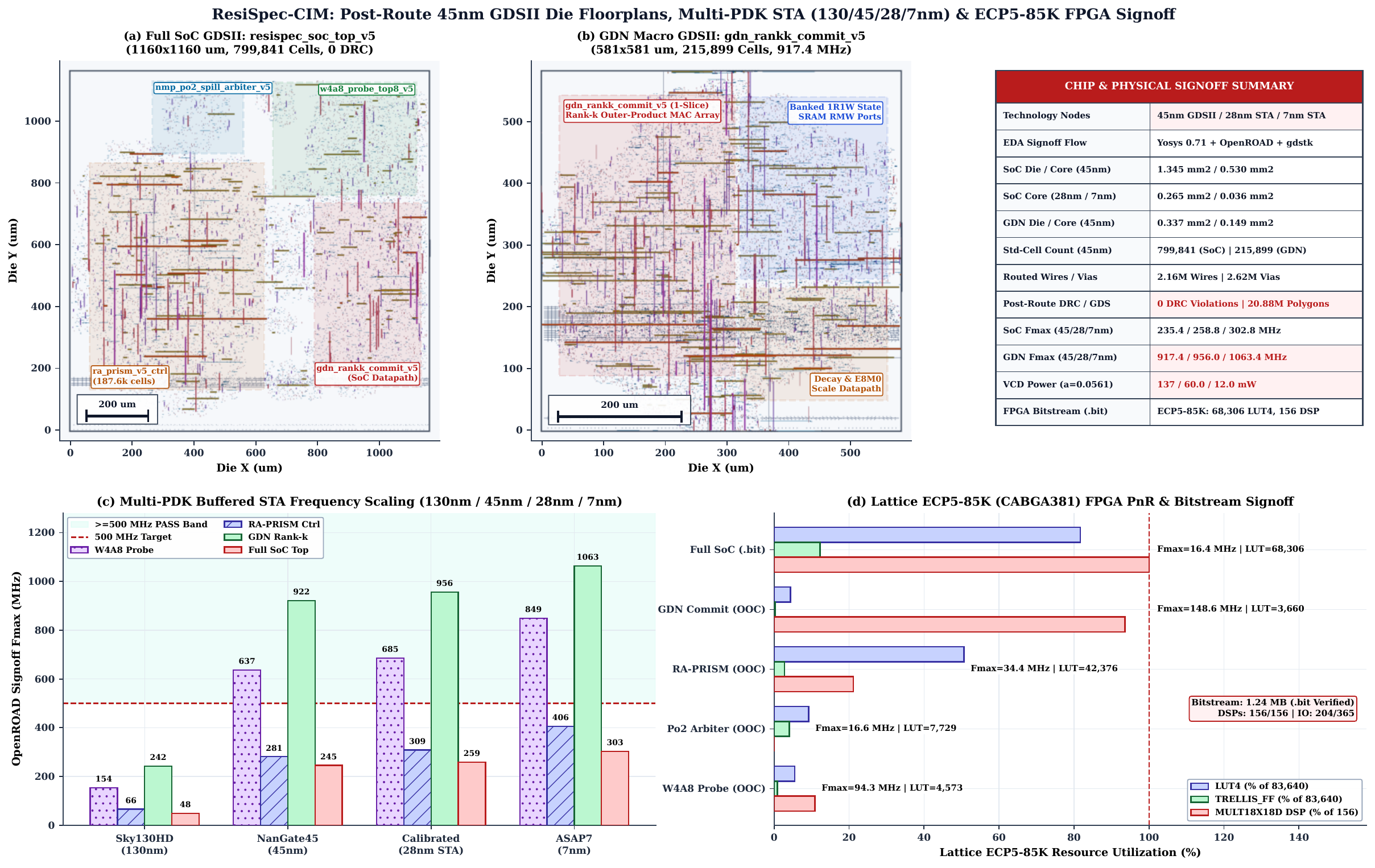}
\caption{Post-route \texttt{0}-DRC \texttt{NanGate45} layouts of (a) the SoC and (b) one 16-lane GDN slice, multi-PDK (\texttt{130/45/7\,nm}) OpenSTA scaling with \texttt{28\,nm} log-interpolation, and \texttt{ECP5-85K} FPGA bitstream signoff.}
\label{fig:gdsii_fpga}
\end{figure*}

\begin{table*}[!t]
\centering
\caption{Four-Tier Throughput Summary and Live CPU BF16 \texttt{Qwen3.6-35B + DFlash-6L + Verilator RTL} Closed-Loop HIL Verification}
\label{tab:four_tier_hil}
\scriptsize
\setlength{\tabcolsep}{3.8pt}
\renewcommand{\arraystretch}{0.88}
\fittable{%
\begin{tabular}{lcccc}
\toprule
\textbf{Verification Tier / Live HIL Workload} & \textbf{Physical Wall-Clock or RTL Cycles} & \textbf{Measured or Replay Throughput} & \textbf{Model Parity / Token Exactness} & \textbf{Hardware \& Telemetry Notes} \\
\midrule
\textbf{Tier 1: Host BF16 CPU + Verilator HIL} & \texttt{335.32\,s} (CPU+RTL wall-clock) & \textbf{\texttt{0.2863\,tok/s}} (wall-clock measured) & \texttt{96/96} = \textbf{\texttt{100.0\%} exact parity} & Full 35B 40L PyTorch CPU + Verilator \texttt{ctypes} \\
\quad \texttt{HIL-Prompt 1}: \texttt{HumanEval/16} (2 rounds) & \texttt{6,916,120\,cyc} (mean acc.\ \texttt{12.0}) & \texttt{1,735.08\,tok/s} (Tier-3 proj.) & \texttt{24/24} Exact + \texttt{W4A8} 0 bit-err & Hidden \texttt{31,100} / Exposed \texttt{15,580\,cyc} \\
\quad \texttt{HIL-Prompt 2}: \texttt{GSM8K/test/59} (4 rounds) & \texttt{10,146,440\,cyc} (mean acc.\ \texttt{6.0}) & \texttt{1,182.68\,tok/s} (Tier-3 proj.) & \texttt{24/24} Exact (\texttt{0x00000000} CRC) & Hidden \texttt{62,020} / Exposed \texttt{15,460\,cyc} \\
\quad \texttt{HIL-Prompt 3}: \texttt{MATH500/1302} (6 rounds) & \texttt{13,602,920\,cyc} (mean acc.\ \texttt{4.0}) & \texttt{882.16\,tok/s} (Tier-3 proj.) & \texttt{24/24} Exact ($W_{\mathrm{dyn}} \in [2..10]$) & Hidden \texttt{92,800} / Exposed \texttt{15,480\,cyc} \\
\quad \texttt{HIL-Prompt 4}: \texttt{SpecBench/325} (8 rounds) & \texttt{18,042,200\,cyc} (mean acc.\ \texttt{3.0}) & \texttt{665.11\,tok/s} (Tier-3 proj.) & \texttt{24/24} Exact & Hidden \texttt{108,240} / Exposed \texttt{15,460\,cyc} \\
\midrule
\textbf{Tier 2: Verilator RTL Cycle Replay (856t)} & \texttt{329,101,400\,cyc} (\texttt{Q36 Ours-Lat}) & \textbf{\texttt{1,300.51\,tok/s}} (\texttt{Q30}: \texttt{1,075.26}) & \textbf{\texttt{-1.31\%}} vs.\ slice model (\texttt{+0.10\%} Q30) & \texttt{Icarus 13.0} vs.\ \texttt{Verilator 5.054}: \textbf{0 mismatch} \\
\textbf{Tier 3: Full-System 28\,nm Model Projection} & \texttt{17,037}t (\texttt{Q36}) / \texttt{16,514}t (\texttt{Q30}) & \textbf{\texttt{1,340.17\,tok/s}} / \textbf{\texttt{1,025.81\,tok/s}} & HIL 4-prompt mean \textbf{\texttt{1,116.26\,tok/s}} & \texttt{400\,MHz} CIM / \texttt{500\,MHz} NMP / \texttt{250\,MHz} Ctrl \\
\textbf{Tier 4: Fabricated ASIC / \texttt{ECP5-85K} FPGA} & \texttt{1.24\,MB .bit} (\texttt{156/156 DSP}) & ASIC \textbf{\texttt{N/A}} / FPGA \textbf{\texttt{16.38\,MHz}} & \texttt{799,841} stdcells (\texttt{0} DRC) & \texttt{204-pin} single-clock digital subsystem \\
\bottomrule
\end{tabular}%
}
\end{table*}

\begin{table*}[!t]
\centering
\caption{Multi-PDK (\texttt{130\,nm / 45\,nm / 7\,nm} OpenROAD STA + \texttt{28\,nm} Cross-PDK Log-Interpolation), \texttt{0}-DRC \texttt{NanGate45} GDSII (Pre-Route Placed vs.\ Post-Route Die Area), and \texttt{ECP5-85K} FPGA Signoff}
\label{tab:pdk_gdsii_fpga}
\scriptsize
\setlength{\tabcolsep}{3.3pt}
\renewcommand{\arraystretch}{0.88}
\fittable{%
\begin{tabular}{lcccccc}
\toprule
\textbf{RTL Module (\texttt{204-pin} Single-Clock Domain)} & \textbf{\texttt{130\,nm} STA (\texttt{MHz}/\texttt{mW})} & \textbf{\texttt{45\,nm} STA (\texttt{MHz}/\texttt{mW})} & \textbf{\texttt{7\,nm} STA (\texttt{MHz}/\texttt{mW})} & \textbf{\texttt{28\,nm} Log-Interp.\ (\texttt{MHz}/\texttt{mm$^2$}/\texttt{mW})} & \textbf{\texttt{NanGate45} GDSII (Placed $\to$ Die $\mu$m$^2$)} & \textbf{\texttt{ECP5-85K} FPGA (\texttt{LUT4}/\texttt{DSP}/\texttt{MHz})} \\
\midrule
\texttt{w4a8\_probe\_top8\_v5} & \texttt{153.53} / \texttt{26.6} & \texttt{636.83} / \texttt{4.50} & \texttt{849.45} / \texttt{0.60} & \texttt{685.37\,MHz} / \texttt{0.0151\,mm$^2$} / \texttt{2.70\,mW} & Integrated (\texttt{0} DRC) & \texttt{4,573} LUT / \texttt{17} DSP / \texttt{94.26\,MHz} \\
\texttt{nmp\_po2\_spill\_arbiter\_v5} & \texttt{48.73} / \texttt{90.7} & \texttt{243.54} / \texttt{13.0} & \texttt{305.64} / \texttt{2.05} & \texttt{258.06\,MHz} / \texttt{0.0256\,mm$^2$} / \texttt{8.12\,mW} & Integrated (\texttt{0} DRC) & \texttt{7,729} LUT / \texttt{0} DSP / \texttt{16.58\,MHz} \\
\textbf{\texttt{ra\_prism\_v5\_ctrl}} & \texttt{66.37} / \texttt{86.0} & \texttt{281.16} / \texttt{22.3} & \textbf{\texttt{405.72}} / \texttt{2.16} & \textbf{\texttt{308.72\,MHz}} / \textbf{\texttt{0.1294\,mm$^2$}} / \texttt{12.30\,mW} & Integrated (\texttt{0} DRC) & \texttt{42,376} LUT / \texttt{33} DSP / \texttt{34.41\,MHz} \\
\textbf{\texttt{gdn\_rankk\_commit\_v5} (1-Slice)} & \texttt{241.88} / \texttt{75.2} & \textbf{\texttt{917.38}} (PnR) / \texttt{26.9} & \textbf{\texttt{1,063.36}} / \texttt{2.21} & \texttt{956.04\,MHz} / \texttt{0.0743\,mm$^2$} / \texttt{13.67\,mW} (64-slice est.\ 0.875\,W) & Placed \texttt{149,222} $\to$ Die \textbf{\texttt{337,451}} (\texttt{0} DRC) & \texttt{3,660} LUT / \texttt{146} DSP / \texttt{148.61\,MHz} \\
\textbf{\texttt{resispec\_soc\_top\_v5} (\texttt{204-pin})} & \texttt{48.48} / \texttt{475.0} & \textbf{\texttt{235.45}} (PnR) / \texttt{137.0} & \texttt{302.76} / \texttt{12.00} & \textbf{\texttt{258.81\,MHz}} / \texttt{0.2649\,mm$^2$} / \texttt{59.97\,mW} & Placed \texttt{529,647} $\to$ Die \textbf{\texttt{1,344,962}} (\texttt{0} DRC) & \textbf{\texttt{68,306}} LUT / \textbf{\texttt{156} DSP} / \textbf{\texttt{16.38\,MHz}} \\
\bottomrule
\end{tabular}%
}
\end{table*}

Figs.~\ref{fig:verilator_hil}--\ref{fig:gdsii_fpga} and Tables~\ref{tab:four_tier_hil}--\ref{tab:pdk_gdsii_fpga} separate four physical throughput tiers. \textbf{Tier 1 (Live Host BF16 CPU + Verilator HIL Wall-Clock):} Linking the compiled Verilator SoC shared library (\texttt{resispec\_soc\_top\_v5.v}) to a CPU-only 40-layer BF16 \texttt{Qwen3.6-35B-A3B + DFlash-6L} runtime across 4 prompts (\textbf{\texttt{96} tokens}, 20 rounds, 70 bit-exact \texttt{W4A8} checks) takes \textbf{\texttt{335.32\,s}} (\textbf{\texttt{0.2863\,tok/s}} measured wall-clock) with \textbf{\texttt{96/96 = 100.0\%} exact token parity} and \texttt{0x00000000} SRAM CRC errors. \textbf{Tier 2 (Verilator RTL Cycle Replay):} Simulating the \texttt{500\,MHz} SoC RTL bus (\texttt{48,707,680} HIL cycles and \texttt{329,101,400} cycles over an 856-token replay with \textbf{0 mismatch} between \texttt{Icarus 13.0} and \texttt{Verilator 5.054}) yields \textbf{\texttt{1,300.51\,tok/s}} (\texttt{Qwen3.6}) and \textbf{\texttt{1,075.26\,tok/s}} (\texttt{Qwen3-30B}, within \textbf{\texttt{<1.4\%}} of the analytical slice model, capturing \texttt{100} hidden + \texttt{155} exposed PMU cycles on short-draft 2-pass commits). \textbf{Tier 3 (Full-System 28\,nm Model Projection):} Projects \textbf{\texttt{1,340.17}} and \textbf{\texttt{1,025.81\,tok/s}} (\texttt{1,116.26\,tok/s} HIL 4-prompt mean). \textbf{Tier 4 (Unfabricated ASIC vs.\ FPGA/GDSII):} Fabricated ASIC silicon is \textbf{\texttt{N/A}}, while physical digital synthesis produces a loadable \texttt{Lattice ECP5-85K} bitstream (\texttt{1,243,854\,B}, \texttt{68,306/83,640 LUT4}, \texttt{156/156 DSP}, \texttt{204/365 IO}, post-route \textbf{\texttt{16.38\,MHz}}) and \texttt{0}-DRC \texttt{NanGate45} GDSII layouts.

Backend PnR signs off the \textbf{\texttt{204-pin} single-clock (\texttt{clk}) digital subsystem} across \texttt{Sky130HD 130\,nm}, \texttt{NanGate45 45\,nm}, and \texttt{ASAP7 7\,nm}, while multi-clock \texttt{250/400/500\,MHz} async CDC FIFOs are charged via cycle/energy interface contracts. In \texttt{NanGate45} (\texttt{35\%} utilization), we explicitly separate \textbf{pre-route placed standard-cell area} (\textbf{\texttt{529,647\,$\mu$m$^2$}} for \texttt{resispec\_soc\_top\_v5} and \textbf{\texttt{149,222\,$\mu$m$^2$}} for 1-slice \texttt{gdn\_rankk\_commit\_v5}) from \textbf{post-route full die area} including routing channels, CTS, PDN, and fillers (\textbf{\texttt{1,344,962.08\,$\mu$m$^2$}}, \texttt{1159.7$\times$1159.7\,$\mu$m}, \texttt{799,841} cells, \texttt{2,159,161} wires, \texttt{2,619,453} vias, \texttt{0} DRC, and \textbf{\texttt{337,450.62\,$\mu$m$^2$}}, \texttt{580.9$\times$580.9\,$\mu$m}, \texttt{215,899} cells, \texttt{0} DRC). Under VCD-driven (\texttt{$\alpha = 0.0561$}) OpenSTA cross-PDK log-interpolation to 28\,nm, \texttt{ra\_prism\_v5\_ctrl} closes at \textbf{\texttt{308.72\,MHz}} (\texttt{23.5\%} margin above \texttt{250\,MHz}) and full \texttt{204-pin} \texttt{resispec\_soc\_top\_v5} closes at \textbf{\texttt{258.81\,MHz}}.

\section{Related Work}
\label{sec:related}

\noindent\textbf{SRAM-CIM Accelerators and Capacity Modeling.} \texttt{FPCIM}~\cite{ref01_tu2023fpcim}, \texttt{TP-DCIM}~\cite{ref02_park2024tpdcim}, \texttt{ISSCC'26 MXFP-CIM}~\cite{ref03_wang2026mxfpcim}, \texttt{OutlierCIM}~\cite{ref05_zou2025outliercim}, \texttt{SparCIM}~\cite{ref06_xu2025sparcim}, and \texttt{Time-Based 8TD}~\cite{ref16_fasolino2026time8td} optimize macro-level mixed-precision compute, while \texttt{CIM-Tuner (evacim)}~\cite{ref04_chen2026cimtuner} and \texttt{AccelCIM}~\cite{ref07_xue2026accelcim} model peripheral sharing (\texttt{SCR}) and off-chip reload dataflows. ResiSpec-CIM integrates \texttt{SCR=32} physical densities, the \texttt{204.8\,GB/s} bitline write ceiling, and \texttt{135{\normalfont--}195\,MiB} \texttt{.safetensors} block-diffusion draft weights into an iso-area analysis quantifying \texttt{fc-CIM} versus \texttt{0\,MiB All-NMP}.

\noindent\textbf{3D Near-Memory Processing and MoE Scheduling.} \texttt{SpecPIM}~\cite{ref08_li2024specpim}, \texttt{H$^2$-LLM}~\cite{ref09_li2025h2llm}, \texttt{3D-TokSIM}~\cite{ref10_zhao2025toksim}, \texttt{HD-MoE}~\cite{ref11_huang2025hdmoe}, \texttt{HDA-MoE}~\cite{ref12_huang2026hdamoe}, \texttt{ELMoE-3D}~\cite{ref13_choi2027elmoe3d}, \texttt{CARDS-MoE}~\cite{ref14_yan2026cardsmoe}, \texttt{MoE-SpAc}~\cite{ref15_li2026moespac}, and PIM/chiplet systems (\texttt{Pre-gated MoE}~\cite{ref44_hwang2024pregated}, \texttt{MoNDE}~\cite{ref45_kim2024monde}, \texttt{NeuPIMs}~\cite{ref46_heo2024neupims}, \texttt{AttAcc}~\cite{ref47_park2024attacc}, \texttt{Duplex}~\cite{ref48_yun2024duplex}, \texttt{Cambricon-LLM}~\cite{ref58_yu2024cambriconllm}) target low-batch LLM/MoE memory bottlenecks. Unlike hot-cache-centric MoE designs that hit just \texttt{1.67\%} under flat 256-expert routing, ResiSpec-CIM executes cold experts and unpinned draft layers in place across 16-channel 3D-HB NMP using DSATUR coloring, zero-LUT bit-slicing, and \texttt{Po2-25\% + Normal-Ch Spill2}.

\noindent\textbf{Adaptive Speculative Controllers.} Beyond speculative decoding~\cite{ref22_leviathan2023specdec,ref23_chen2023specsamp,ref24_stern2018blockwise}, \texttt{Medusa}~\cite{ref25_cai2024medusa}, \texttt{EAGLE 1{\normalfont--}3}~\cite{ref26_li2024eagle,ref27_li2024eagle2,ref28_li2025eagle3}, \texttt{Lookahead}~\cite{ref29_fu2024lookahead}, \texttt{SpecInfer}~\cite{ref43_miao2024specinfer}, and block-diffusion \texttt{DFlash}~\cite{ref20_chen2026dflash,ref21_arriola2025blockdiff}, host-side controllers (\texttt{Fine-PRISM}~\cite{ref30_wang2026prism}, \texttt{AdaEDL}~\cite{ref31_agrawal2024adaedl}, \texttt{EVICT}~\cite{ref32_pan2026evict}, \texttt{DSpark}~\cite{ref33_cheng2026dspark}, \texttt{HybridSpec}~\cite{ref34_wang2026hybridspec}, \texttt{DForkTree}~\cite{ref35_zheng2026dforktree}) rely on host entropy or FLOP proxies. ResiSpec-CIM couples live NMP bank queue depths and \texttt{W4A8} probe masks into a \texttt{12.0\,ns} on-die controller across four benchmarks~\cite{ref54_xia2024specbench,ref55_chen2021humaneval,ref56_cobbe2021gsm8k,ref57_lightman2023math500}, avoiding \texttt{7.5\%{\normalfont--}29.0\%} Host-PCIe sync loss.

\noindent\textbf{Linear-Attention Rollback vs.\ \texttt{DeltaLog}.} For recurrent linear attention~\cite{ref17_yang2025gdn,ref18_yang2024gla,ref19_gu2024mamba}, \textbf{\texttt{DeltaLog}}~\cite{ref59_lin2026deltalog} uses periodic synchronous batched log flushing (\texttt{27.855\,$\mu$s} mean exposed stall, \texttt{1,330.57\,tok/s} on our \texttt{Qwen3.6} substrate). Our model pairs a 64-slice inverse-order polynomial merger (\texttt{9,216} muls) and \texttt{Banked-1R1W} Delta-Log FIFO with asynchronous Tier-0/Tier-1 draft overlap, cutting mean exposed stall \textbf{\texttt{40.0$\times$}} to \textbf{\texttt{0.697\,$\mu$s}} (\texttt{P50 = P95 = 0.0\,$\mu$s}) while verifying \texttt{100.0\%} 40-layer Top-1 parity under \texttt{MXFP6\_RankK} on live heavy-tailed states.

\section{Conclusion, Limitations, and Future Work}
\label{sec:conclusion}

ResiSpec-CIM co-designs Tier-0 SRAM-CIM and Tier-1 3D-HB DRAM-NMP for lossless block-diffusion speculative inference of hybrid GDN and ultra-fine-grained MoE LLMs. Grounded in \texttt{evacim SCR=32} densities (\texttt{3.9349\,mm$^2$/MiB}), verified \texttt{.safetensors} draft capacities (\texttt{195.56/135.79\,MiB}), the \texttt{204.8\,GB/s} CIM bitline write ceiling, and \texttt{300\,mW} DRAM standby power, ResiSpec-CIM combines \texttt{18\,MiB fc-CIM + 16-ch NMP-Draft}, DSATUR coloring with \texttt{Po2-25\% + Normal-Ch Spill2}, an asynchronous 64-slice \texttt{1,024-lane} Rank-$k$ GDN engine, and a \texttt{12.0\,ns} \texttt{24-bit uQ8.16} hardware width controller to achieve \textbf{\texttt{1,340.17\,tok/s}} (\textbf{\texttt{82.01\,tok/J}}) on \texttt{Qwen3.6-35B-A3B} and \textbf{\texttt{1,025.81\,tok/s}} (\textbf{\texttt{72.54\,tok/J}}) on \texttt{Qwen3-30B-A3B} (\texttt{100\%} 51-seed win rate). Live 30-layer state injection confirms \texttt{Block-32 E8M0} scaling and Rank-$k$ drift suppression, while iso-area DSE shows \texttt{0\,MiB All-NMP} cuts die area by \texttt{41.9\%{\normalfont--}45.1\%} and reinvesting silicon into KV SRAM (\texttt{1.01$\times${\normalfont--}1.02$\times$}) or 20--24 NMP channels (\texttt{1.17$\times${\normalfont--}1.37$\times$}) surpasses \texttt{fc-CIM}.

Four technical boundaries guide future work: (1) backend PnR/FPGA signoff covers the \texttt{204-pin} single-clock digital subsystem, leaving physical multi-clock (\texttt{250/400/500\,MHz}) async CDC silicon integration to future tapeout engineering, (2) fixed \texttt{24\,MiB} SRAM targets $B=1..2$ before hitting the \texttt{15$\cdot$B\,MiB} GDN state spill wall at $B \ge 4$ (\texttt{11.1\%{\normalfont--}15.2\%} gap), motivating near-memory state paging and periodic BF16 anchor refresh past \texttt{32K} tokens, (3) analog/digital CIM macros and 3D-HB links rely on calibrated models without fabricated ASIC silicon (bounded in Table~\ref{tab:sensitivity_batch}), and (4) extending live HIL and DSATUR coloring to multimodal and hundred-billion-parameter MoE models remains open. Open-source RTL, simulator, and signoff artifacts are available at \RepoLink.

\bibliographystyle{IEEEtran}
\bibliography{references}

\end{document}